\pdfoutput=1
\documentclass[12pt,a4paper]{article}

\usepackage{overpic} 

\usepackage{ifthen} 
\newboolean{pdflatex}
\setboolean{pdflatex}{true} 

\newboolean{articletitles}
\setboolean{articletitles}{true} 

\newboolean{uprightparticles}
\setboolean{uprightparticles}{false} 

\def\paperauthors{LHCb collaboration} 
\def\paperasciititle{Performance of the LHCb Upgrade I detector in Run 3} 
\def\papertitle{Performance of the LHCb Upgrade I detector in Run 3} 
\def\paperkeywords{{High Energy Physics}, {LHCb}} 
\def\papercopyright{\the\year\ CERN for the benefit of the LHCb collaboration} 
\def\paperlicence{CC BY 4.0 licence}
\def\paperlicenceurl{https://creativecommons.org/licenses/by/4.0/}

\newif\ifEnableSectionTOCLinks
\EnableSectionTOCLinksfalse 

\usepackage[top=1in, bottom=1.25in, left=1in, right=1in]{geometry}

\usepackage{microtype}
\usepackage{lineno}  
\usepackage{xspace} 
\usepackage{caption} 

\usepackage{graphicx}  
\usepackage{color}
\usepackage{colortbl}
\graphicspath{{./figs/}} 

\usepackage{amsmath} 
\usepackage{amssymb}
\usepackage{amsfonts}
\usepackage{upgreek} 

\newcommand*\patchAmsMathEnvironmentForLineno[1]{%
\expandafter\let\csname old#1\expandafter\endcsname\csname #1\endcsname
\expandafter\let\csname oldend#1\expandafter\endcsname\csname
end#1\endcsname
 \renewenvironment{#1}%
   {\linenomath\csname old#1\endcsname}%
   {\csname oldend#1\endcsname\endlinenomath}%
}
\newcommand*\patchBothAmsMathEnvironmentsForLineno[1]{%
  \patchAmsMathEnvironmentForLineno{#1}%
  \patchAmsMathEnvironmentForLineno{#1*}%
}
\AtBeginDocument{%
\patchBothAmsMathEnvironmentsForLineno{equation}%
\patchBothAmsMathEnvironmentsForLineno{align}%
\patchBothAmsMathEnvironmentsForLineno{flalign}%
\patchBothAmsMathEnvironmentsForLineno{alignat}%
\patchBothAmsMathEnvironmentsForLineno{gather}%
\patchBothAmsMathEnvironmentsForLineno{multline}%
\patchBothAmsMathEnvironmentsForLineno{eqnarray}%
}

\usepackage[pdftex,
            pdfauthor={\paperauthors},
            pdftitle={\paperasciititle},
            pdfkeywords={\paperkeywords},
            ]{hyperref}

\usepackage[bottom,flushmargin,hang,multiple]{footmisc}

\usepackage[all]{hypcap} 
\usepackage{bm}

\usepackage{xspace} 
\usepackage{upgreek}

\def\lhcb   {\mbox{LHCb}\xspace}

\def\lhc    {\mbox{LHC}\xspace}

\def\richone {RICH1\xspace}
\def\richtwo {RICH2\xspace}

\def\MagUp {\mbox{\em Mag\kern -0.05em Up}\xspace}

\def\hltone {HLT1\xspace}

\ifthenelse{\boolean{uprightparticles}}%
{

 \def\Pmu         {\ensuremath{\upmu}\xspace}

 \def\Ppi         {\ensuremath{\uppi}\xspace}

 \def\Ppsi        {\ensuremath{\uppsi}\xspace}

 \def\PDelta      {\ensuremath{\Delta}\xspace}                 
 \def\PXi         {\ensuremath{\Xi}\xspace}                 
 \def\PLambda     {\ensuremath{\Lambda}\xspace}                 
 \def\PSigma      {\ensuremath{\Sigma}\xspace}                 
 \def\POmega      {\ensuremath{\Omega}\xspace}                 
 \def\PUpsilon    {\ensuremath{\Upsilon}\xspace}
 \let\oldPi\Pi
 \def\PPi         {\ensuremath{\oldPi}\xspace}

 \def\PB      {\ensuremath{\mathrm{B}}\xspace}                 
 \def\PD      {\ensuremath{\mathrm{D}}\xspace}                 
 \def\PJ      {\ensuremath{\mathrm{J}}\xspace}                 
 \def\PK      {\ensuremath{\mathrm{K}}\xspace}                 
 \def\Pb      {\ensuremath{\mathrm{b}}\xspace}                 
 \def\Pc      {\ensuremath{\mathrm{c}}\xspace}

 \def\Ps      {\ensuremath{\mathrm{s}}\xspace}

 \def\thebaroffset{0.0em}
}
{

 \def\Pmu         {\ensuremath{\mu}\xspace}

 \def\Ppi         {\ensuremath{\pi}\xspace}

 \def\Ppsi        {\ensuremath{\psi}\xspace}                 
                  
 \mathchardef\PDelta="7101
 \mathchardef\PXi="7104
 \mathchardef\PLambda="7103
 \mathchardef\PSigma="7106
 \mathchardef\POmega="710A
 \mathchardef\PUpsilon="7107
 \mathchardef\PPi="7105
 \def\PB      {\ensuremath{B}\xspace}                 
 \def\PD      {\ensuremath{D}\xspace}                 
 \def\PJ      {\ensuremath{J}\xspace}                 
 \def\PK      {\ensuremath{K}\xspace}                 
 \def\Pb      {\ensuremath{b}\xspace}                 
 \def\Pc      {\ensuremath{c}\xspace}

 \def\Ps      {\ensuremath{s}\xspace}

 \def\thebaroffset{0.18em}
}
\newcommand{\offsetoverline}[2][\thebaroffset]{\kern #1\overline{\kern -#1 #2}}%

\makeatletter
\ifcase \@ptsize \relax
  \newcommand{\miniscule}{\@setfontsize\miniscule{4}{5}}
\or
  \newcommand{\miniscule}{\@setfontsize\miniscule{5}{6}}
\or
  \newcommand{\miniscule}{\@setfontsize\miniscule{5}{6}}
\fi
\makeatother

\DeclareRobustCommand{\optbar}[1]{\shortstack{{\miniscule (\rule[.5ex]{1.25em}{.18mm})}
  \\ [-.7ex] $#1$}}

\def\mup        {{\ensuremath{\Pmu^+}}\xspace}
\def\mun        {{\ensuremath{\Pmu^-}}\xspace} 

\def\mumu       {{\ensuremath{\Pmu^+\Pmu^-}}\xspace}

\def\squark    {{\ensuremath{\Ps}}\xspace}

\def\cquark    {{\ensuremath{\Pc}}\xspace}

\def\bquark    {{\ensuremath{\Pb}}\xspace}

\def\pion   {{\ensuremath{\Ppi}}\xspace}
\def\piz    {{\ensuremath{\pion^0}}\xspace}
\def\pip    {{\ensuremath{\pion^+}}\xspace}
\def\pim    {{\ensuremath{\pion^-}}\xspace}

\def\kaon    {{\ensuremath{\PK}}\xspace}

\def\KorKbar {\kern \thebaroffset\optbar{\kern -\thebaroffset \PK}{}\xspace}

\def\Kp      {{\ensuremath{\kaon^+}}\xspace}
\def\Km      {{\ensuremath{\kaon^-}}\xspace}

\def\KS      {{\ensuremath{\kaon^0_{\mathrm{S}}}}\xspace}

\def\Kstarz  {{\ensuremath{\kaon^{*0}}}\xspace}

\def\Dbar    {{\ensuremath{\offsetoverline{\PD}}}\xspace}
\def\D       {{\ensuremath{\PD}}\xspace}

\def\DorDbar {\kern \thebaroffset\optbar{\kern -\thebaroffset \PD}\xspace}

\def\Dzb     {{\ensuremath{\Dbar{}^0}}\xspace}
\def\Dp      {{\ensuremath{\D^+}}\xspace}
\def\Dm      {{\ensuremath{\D^-}}\xspace}

\def\DpDm    {\ensuremath{\Dp {\kern -0.16em \Dm}}\xspace}

\def\B       {{\ensuremath{\PB}}\xspace}

\def\BorBbar {\kern \thebaroffset\optbar{\kern -\thebaroffset \PB}\xspace}
\def\Bz      {{\ensuremath{\B^0}}\xspace}

\def\Bd      {{\ensuremath{\B^0}}\xspace}

\def\BdorBdbar {\kern \thebaroffset\optbar{\kern -\thebaroffset \Bd}\xspace}
\def\Bu      {{\ensuremath{\B^+}}\xspace}

\def\Bp      {{\ensuremath{\Bu}}\xspace}

\def\Bs      {{\ensuremath{\B^0_\squark}}\xspace}

\def\BsorBsbar {\kern \thebaroffset\optbar{\kern -\thebaroffset \Bs}\xspace}

\def\jpsi     {{\ensuremath{{\PJ\mskip -3mu/\mskip -2mu\Ppsi}}}\xspace}

\def\Upsilonres  {{\ensuremath{\PUpsilon}}\xspace}
\def\Y#1S{\ensuremath{\PUpsilon{(#1S)}}\xspace}

\def\Lz          {{\ensuremath{\PLambda}}\xspace}

\def\LorLbar     {\kern \thebaroffset\optbar{\kern -\thebaroffset \PLambda}\xspace}

\def\Lc          {{\ensuremath{\Lz^+_\cquark}}\xspace}

\def\Lb           {{\ensuremath{\Lz^0_\bquark}}\xspace}

\newcommand{\decay}[2]{\mbox{\ensuremath{#1\!\to #2}}\xspace} 

\def\to                 {\ensuremath{\rightarrow}\xspace}

\def\CP                {{\ensuremath{C\!P}}\xspace}

\def\AT#1     {\ensuremath{A_{\mathrm{T}}^{#1}}\xspace}           

\def\C#1      {\ensuremath{\mathcal{C}_{#1}}\xspace}                       
\def\Cp#1     {\ensuremath{\mathcal{C}_{#1}^{'}}\xspace}                    
\def\Ceff#1   {\ensuremath{\mathcal{C}_{#1}^{\mathrm{(eff)}}}\xspace}        
\def\Cpeff#1  {\ensuremath{\mathcal{C}_{#1}^{'\mathrm{(eff)}}}\xspace}       
\def\Ope#1    {\ensuremath{\mathcal{O}_{#1}}\xspace}                       
\def\Opep#1   {\ensuremath{\mathcal{O}_{#1}^{'}}\xspace}                    

\newcommand{\nospaceunit}[1]{\ensuremath{\text{#1}}}       
\newcommand{\aunit}[1]{\ensuremath{\text{\,#1}}}       

\newcommand{\tev}{\aunit{Te\kern -0.1em V}\xspace}
\newcommand{\gev}{\aunit{Ge\kern -0.1em V}\xspace}
\newcommand{\mev}{\aunit{Me\kern -0.1em V}\xspace}
\newcommand{\kev}{\aunit{ke\kern -0.1em V}\xspace}
\newcommand{\ev}{\aunit{e\kern -0.1em V}\xspace}
 
\newcommand{\mevc}{\ensuremath{\aunit{Me\kern -0.1em V\!/}c}\xspace}
\newcommand{\gevc}{\ensuremath{\aunit{Ge\kern -0.1em V\!/}c}\xspace}
\newcommand{\mevcc}{\ensuremath{\aunit{Me\kern -0.1em V\!/}c^2}\xspace}
\newcommand{\gevcc}{\ensuremath{\aunit{Ge\kern -0.1em V\!/}c^2}\xspace}

\def\km   {\aunit{km}\xspace}
\def\m    {\aunit{m}\xspace}

\def\cm   {\aunit{cm}\xspace}
\def\cma  {\ensuremath{\aunit{cm}^2}\xspace}
\def\invcmas {\ensuremath{\aunit{cm}^{-2}\aunit{s}^{-1}}\xspace}
\def\mm   {\aunit{mm}\xspace}

\def\mum  {\ensuremath{\,\upmu\nospaceunit{m}}\xspace}

\def\nb {\aunit{nb}\xspace}
\def\invnb {\ensuremath{\nb^{-1}}\xspace}
\def\pb {\aunit{pb}\xspace}
\def\invpb {\ensuremath{\pb^{-1}}\xspace}
\def\fb   {\ensuremath{\aunit{fb}}\xspace}
\def\invfb   {\ensuremath{\fb^{-1}}\xspace}

\def\ns   {\ensuremath{\aunit{ns}}\xspace}
\def\ps   {\ensuremath{\aunit{ps}}\xspace}

\def\mhz  {\ensuremath{\aunit{MHz}}\xspace}

\newcommand{\chisq}{\ensuremath{\chi^2}\xspace}
\newcommand{\chisqndf}{\ensuremath{\chi^2/\mathrm{ndf}}\xspace}

\def\gsim{{~\raise.15em\hbox{$>$}\kern-.85em
          \lower.35em\hbox{$\sim$}~}\xspace}
\def\lsim{{~\raise.15em\hbox{$<$}\kern-.85em
          \lower.35em\hbox{$\sim$}~}\xspace}

\def\sqs   {\ensuremath{\protect\sqrt{s}}\xspace}
\def\sqsnn {\ensuremath{\protect\sqrt{s_{\scriptscriptstyle\text{NN}}}}\xspace}
\def\pt         {\ensuremath{p_{\mathrm{T}}}\xspace}

\def\murad{\ensuremath{\,\upmu\nospaceunit{rad}}\xspace}
\def\mrad{\aunit{mrad}\xspace}

\newcommand{\lum} {\ensuremath{\mathcal{L}}\xspace}

\def\boole      {\mbox{\textsc{Boole}}\xspace}

\def\davinci    {\mbox{\textsc{DaVinci}}\xspace}
\def\dirac      {\mbox{\textsc{Dirac}}\xspace}
\def\evtgen     {\mbox{\textsc{EvtGen}}\xspace}

\def\gauss      {\mbox{\textsc{Gauss}}\xspace}
\def\geant      {\mbox{\textsc{Geant4}}\xspace}

\def\moore      {\mbox{\textsc{Moore}}\xspace}

\def\pythia     {\mbox{\textsc{Pythia}}\xspace}

\def\gbytes     {\aunit{GB}\xspace}
\def\gbyps      {\aunit{GB/s}\xspace}

\def\pbytes     {\aunit{PB}\xspace}

\def\tell1  {TELL1\xspace}
\def\ukl1   {UKL1\xspace}

\newcommand{\eg}{\mbox{\itshape e.g.}\xspace}

\newcommand{\phz}{\phantom{0}}
\newcommand{\lhcborcid}[1]{\href{https://orcid.org/#1}{\hspace*{0.1em}\raisebox{-0.45ex}{\includegraphics[width=1em]{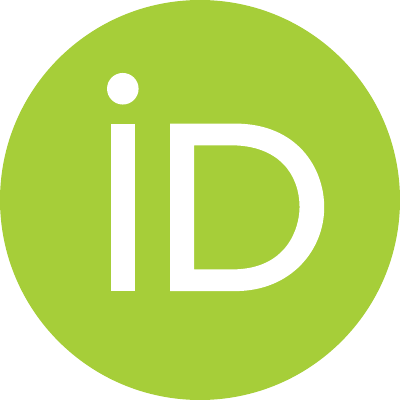}}}}

\hypersetup{
  colorlinks   = true, 
  urlcolor     = blue, 
  linkcolor    = blue, 
  citecolor    = red   
}

\ifEnableSectionTOCLinks
    \usepackage[explicit]{titlesec} 
    
    \let\oldcontentsline\contentsline
    \renewcommand

    \titleformat{\section}{\normalfont\Large\bf}{\hyperlink{tocsection.\thesection}{{\thesection} \parbox[t]{\dimexpr\textwidth-1pc}{#1}}}{1pc}{}

    \titleformat{\subsection}{\normalfont\bf}{\hyperlink{tocsubsection.\thesubsection}{{\thesubsection} \parbox[t]{\dimexpr\textwidth-1pc}{#1}}}{1pc}{}

    \titleformat{name=\section,numberless}[display]{}{}{0pt}{\normalfont\Huge\bfseries #1}
\fi

\usepackage{cite} 
\usepackage{mciteplus}

\usepackage{longtable} 
\usepackage{siunitx}
\usepackage{verbatim}

\begin{document}

\renewcommand{\thefootnote}{\fnsymbol{footnote}}
\setcounter{footnote}{1}


\begin{titlepage}
\pagenumbering{roman}

\vspace*{-1.5cm}
\centerline{\large EUROPEAN ORGANIZATION FOR NUCLEAR RESEARCH (CERN)}
\vspace*{1.5cm}
\noindent
\begin{tabular*}{\linewidth}{lc@{\extracolsep{\fill}}r@{\extracolsep{0pt}}}
\ifthenelse{\boolean{pdflatex}}
{\vspace*{-1.5cm}\mbox{\!\!\!\includegraphics[width=.14\textwidth]{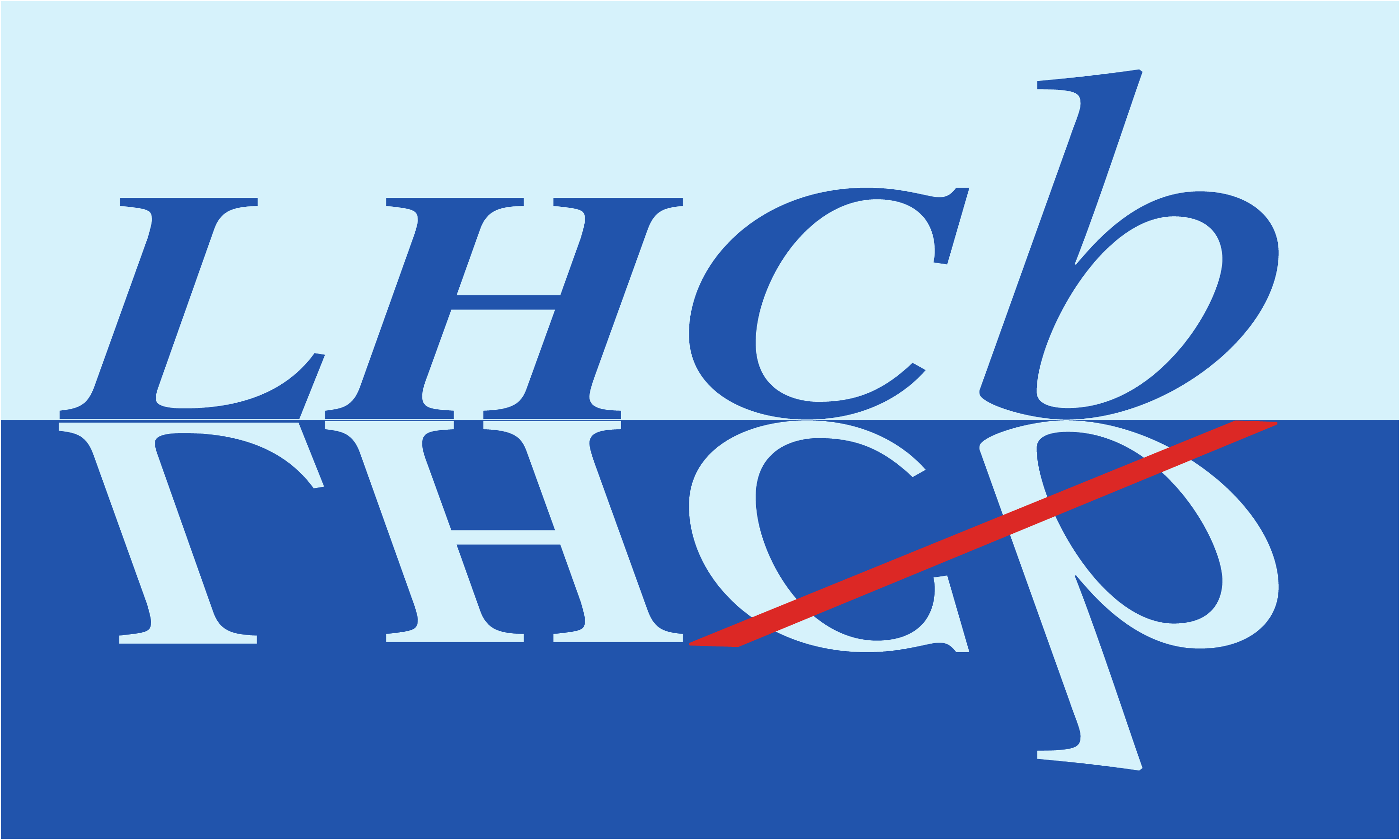}} & &}%
{\vspace*{-1.2cm}\mbox{\!\!\!\includegraphics[width=.12\textwidth]{figs/lhcb-logo.eps}} & &}%
\\
 & & CERN-EP-2026-275 \\  
 & & LHCb-DP-2026-006 \\  
 & & December 21, 2026 \\ 
 & & \\
\end{tabular*}

\vspace*{4.0cm}

{\normalfont\bfseries\boldmath\huge
\begin{center}
  \papertitle 
\end{center}
}

\vspace*{2.0cm}

\begin{center}
\paperauthors\footnote{Authors are listed at the end of this paper.}
\end{center}

\vspace{\fill}

\begin{abstract}
  \noindent
  The LHCb detector at the LHC was upgraded during the second long shutdown of the LHC between 2019 and 2021. The performance of the new detector and of the associated computing and software infrastructures is presented, as achieved in 2024
  under nominal conditions at an instantaneous luminosity of $\lum = 2\times 10^{33} \invcmas$, 
  reaching a total integrated luminosity of 28\invfb in Run 3 of the LHC.
  The new detector has surpassed its ambitious design goals, demonstrating outstanding performance and fully realising its unique potential within the LHC physics programme in the forward region. This achievement provides a strong foundation and renewed confidence for the further technological innovations envisaged for Upgrade II.
\end{abstract}

\vspace*{2.0cm}

\begin{center}
  Submitted to
  JINST
\end{center}

\vspace{\fill}

{\footnotesize 
\centerline{\copyright~\papercopyright. \href{\paperlicenceurl}{\paperlicence}.}}
\vspace*{2mm}

\end{titlepage}


\newpage
\setcounter{page}{2}
\mbox{~}
%
%
%
%


\renewcommand{\thefootnote}{\arabic{footnote}}
\setcounter{footnote}{0}

\tableofcontents

\cleardoublepage


\pagestyle{plain} 
\setcounter{page}{1}
\pagenumbering{arabic}


\section{Introduction}

\begin{figure}[b]
    \begin{center}
    \includegraphics[width=\textwidth]{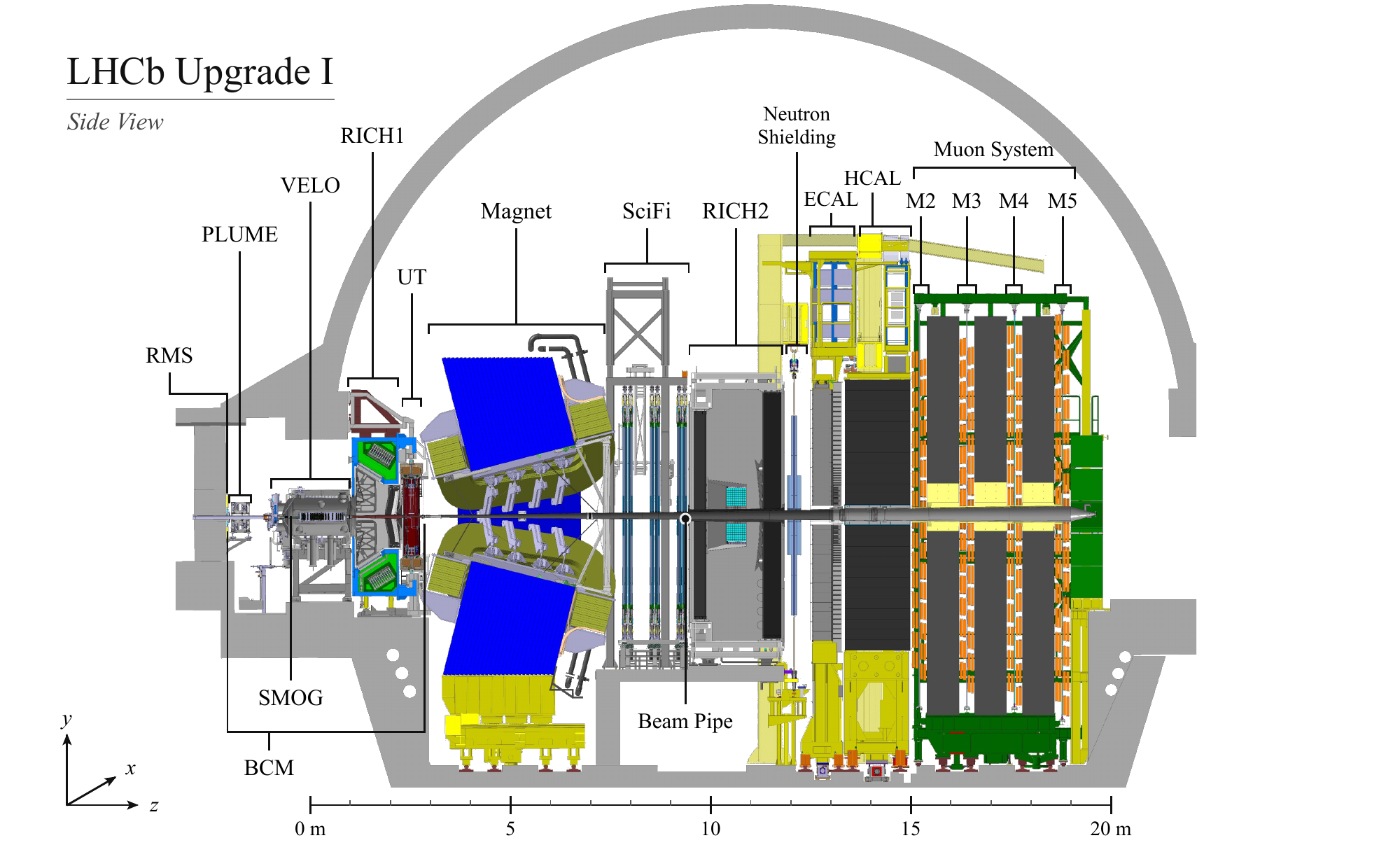} 
    \end{center}
    \caption{
    The upgraded LHCb detector~\cite{LHCb-DP-2022-002}.
    }
    \label{fig:LHCb}
\end{figure}

The \lhcb detector is a single-arm forward
spectrometer covering the pseudorapidity range $2<\eta <5$,
designed for the study of particles containing \bquark or \cquark
quarks and is shown in Fig.~\ref{fig:LHCb}.
The detector has been substantially upgraded prior to the Run~3 data-taking period, which started in 2022~\cite{LHCb-DP-2022-002}. 
The upgraded subdetectors were designed to match or surpass the performance of the Run 1--2 detector~\cite{LHCb-DP-2008-001,LHCb-DP-2014-002}.
Targeted improvements in several key performance metrics have been successfully achieved, while enabling operation at approximately five times the proton-proton ($pp$) instantaneous luminosity.
The LHCb online data acquisition system was largely redesigned in view of Run~3. Uniquely among LHC experiments, the hardware-based first-level trigger was 
removed and the entire detector is read out at the full LHC collision rate since the beginning of Run~3. 

This major upgrade was motivated by the LHCb physics programme, which
could not fully profit from an increase in instantaneous luminosity with the previously installed hardware trigger~\cite{CERN-LHCC-2011-001}.
The maximum output rate of 1\mhz of the hardware trigger used in Runs 1--2 would have required tighter transverse-momentum thresholds to accommodate the increased instantaneous luminosity, largely cancelling the gains in beauty and charm production rates (particularly for decays with hadronic or electron final states). 
This motivated a fully software-based trigger for Run~3, enabling event reconstruction and selection at the full collision rate. 
Beyond the anticipated benefits of removing the hardware-trigger limitations, the upgraded trigger has also enabled the removal of most 
occupancy-based rejection criteria (``global event cuts''), which had reduced the efficiency to select events with high detector occupancy. 
This additional improvement has led to substantial efficiency gains, including channels that were already efficiently selected by single-muon triggers in Runs 1--2, and exceeding a factor of two for many other decay modes.

The high-precision tracking system consists 
of a silicon-pixel vertex detector with two movable halves surrounding the $pp$
interaction region (VELO)~\cite{LHCb-TDR-013}, a large-area silicon-strip detector (UT)~\cite{LHCb-TDR-015} located
upstream of a dipole magnet with a horizontal bending power of about
$4{\mathrm{\,Tm}}$, and three stations of scintillating fibre detectors (SciFi)~\cite{LHCb-TDR-015} downstream of the magnet.
The dipole magnet polarity is periodically reversed to mitigate systematic uncertainties arising from charge-dependent detection asymmetries.
Particle identification~(PID)~\cite{LHCb-TDR-014} is performed by 
two ring-imaging Cherenkov detectors (RICH1 and RICH2),
a calorimeter system consisting of electromagnetic (ECAL)
and hadronic (HCAL) calorimeters 
and a muon system.

The scintillating pad detector (SPD), the preshower
detector (PS) and the first muon station (M1), all located
upstream of the ECAL, were removed after Run 1--2 following the
suppression of the hardware trigger, thereby reducing
the material budget upstream of the calorimeters.

A cell for gas injection into the primary vacuum of the LHC (SMOG2)~\cite{LHCb-TDR-020, LHCb-DP-2024-002} was installed about 40\cm upstream of the LHCb interaction point, enabling fixed-target
$p$-gas (Pb-gas) collisions to be acquired in parallel with $pp$ (PbPb) collisions. This system has introduced a new and unique physics programme, by 
providing fixed-target collisions at centre-of-mass energies never explored before. 

The instantaneous luminosity is levelled to a constant
value with a dedicated luminometer
(PLUME)~\cite{LHCb-TDR-022}, placed upstream of the VELO. 
The detector is designed for a nominal instantaneous
luminosity of ${\cal L}= 2 \times 10^{33} \invcmas$, which was reached at the end of 2024. 
All detector electronics and data-taking systems were upgraded to  allow for a triggerless readout at the LHC bunch-crossing frequency
of 40\mhz. 
The total interaction rate of $pp$ and $p$-gas fixed-target collisions depends on the specific filling scheme of the LHC and amounts to 27 MHz for about 2400 filled bunches.
Achieving the reconstruction of charged-particle trajectories at this rate, without imposing an explicit momentum threshold, represented a complex technological challenge,
setting a precedent for future experiments.

The trigger system is implemented in two stages: a first inclusive stage, HLT1, 
and a second stage, HLT2, which performs offline-quality reconstruction and exclusive
selection of specific physics signatures. 
This breakthrough was made possible by LHCb's pioneering deployment of GPUs at the first-level trigger system, marking the first use of a high-throughput GPU trigger.

Although Run~3 spans the data-taking period from 2022 until 2026, this paper focuses on the initial detector performance as achieved in 2024, unless otherwise stated. For some of the presented performance the comparison with simulation, as described in Sec.~\ref{sec:simulation}, is also shown. 
\clearpage
\section{Operating conditions}\label{sec:operations}

\subsection{Evolution from 2022 to 2024}
The detector and readout system were commissioned globally and with beam for the first time in 2022. The UT detector was installed in 2023. Data were recorded at a luminosity of $0.4\times 10^{33}\invcmas$ corresponding to an average of roughly one visible interaction per bunch crossing, $\mu=1.1$.
Both VELO halves were retracted from their nominal position by 0.5\mm
by means of dedicated
shims, inserted between the aluminium foil and the detector modules. 
The foil, known as the RF-box~\cite{RODRIGUEZ2024169469}, separates the primary beam vacuum from the secondary detector vacuum and protects the beams and detector from radiofrequency wake fields. 
These shims were introduced to verify, through detector self-imaging of hadronic interactions with the detector material, that  
the RF-box and the modules were compatible with the designed 800\mum clearance between the RF-box and the modules.
In the LHC shutdown at the end of 2024 the shims were removed and the detector halves could safely approach the foil.

The HLT1 trigger, implemented with 
one GPU in each of the 163 event builder servers~\cite{LHCb-TDR-021}, was able to process the data at an input rate
of 17\mhz out of 19.5\mhz $pp$ collision rate in 2022. 
It reconstructed charged-particle tracks using VELO and SciFi hits, performed basic calorimeter reconstruction, and selected events based on reconstructed tracks and calorimeter activity.
The HLT2 was commissioned and successfully operated in 2022. 

By the end of 2023, the experiment succeeded in operating for the first time with all Upgrade~I detectors installed~\cite{LHCb-PAPER-2024-052}. 
The VELO was operated at a fixed open position, 
with part of the data recorded with each half retracted by  24.5\mm and the other part of the data by 30\mm from its nominal position, 
due to an incident within the VELO primary and secondary vacuum, which caused a deformation of the aluminium foil of the RF-box~\cite{RODRIGUEZ2024169469}.

Since the LHCb performance was degraded in 2023 by the large distance of the VELO modules to the interaction point, the experiment
operated for the majority of the year at the modest instantaneous luminosity of
$0.4\times 10^{33}\invcmas$, to limit the radiation dose received by the detectors. An additional 
GPU per-event builder node was installed and used in HLT1, as planned~\cite{LHCb-TDR-021}, which could then operate with looser selections and track reconstruction at an input rate of 20.5\mhz, the maximum achieved by LHC for 2023. 
The UT was not included in the regular data taking in 2022 and 2023 and the track reconstruction was adapted at the two software-trigger levels to use only VELO and SciFi information. 

In 2024, the LHCb experiment succeeded to operate for the first time under the nominal 
conditions for Upgrade~I, with the VELO fully closed (albeit with the sensors displaced by 0.5\mm due to the shims), the UT included in the 
regular data taking, and optimised bandwidth divisions for the trigger~\cite{Evans:2025jiw}. 
Data for physics were collected at instantaneous luminosities of 
$\lum=1.2\times 10^{33} \invcmas$, $\lum=1.7\times 10^{33} \invcmas$ and
$\lum=2\times 10^{33} \invcmas$, corresponding to 
an average number of visible interactions per bunch crossing of $\mu=3.3$, $\mu=4.4$ and $\mu=5.3$.
The increase of instantaneous luminosity up to the 
design value of $\lum = 2\times 10^{33} \invcmas$ followed the improvements 
in the track reconstruction performance and the integration of the UT information 
in the trigger. 

A mechanical drift of one half of the VELO within the RF-box has been observed since the first closure with beam, 
causing the position to evolve gradually over the course of each LHC fill. While this behaviour has been traced to a 
possible issue in the mechanical link between the RF-box and one VELO half, attempts to resolve it have been 
unsuccessful. The limited accessibility of the region, constrained by tight space, vacuum conditions, low 
temperatures, and radiation, precluded further investigation until the long shutdown. 
To mitigate this effect, a procedure was implemented in July 2024 during which one half of the VELO was closed by an additional 500\mum before being set to its nominal position to accelerate the damping of the drift, thereby significantly reducing its impact.
In addition, to achieve the accuracy needed for the physics analyses, the spatial alignment of the two VELO
halves was evaluated automatically after closing and then every 10 minutes, and updated when the observed variation was large enough to negatively impact the performance.

LHCb demonstrated operation at a 27\mhz event rate in early 2024, during the commissioning and luminosity ramp-up phase, and
owing to the installation of a third GPU per event-builder
node in August 2024, \hltone was able to process the data with looser track requirements. 
The rate is composed both of beam-beam bunch crossings and beam-empty bunch crossings for the fixed-target physics programme. 
The physics output was enhanced with two different track reconstruction algorithms using information from all the tracking detectors and, additionally, by reconstructing tracks from long-lived particles decaying only downstream of the VELO~\cite{Kholoimov:2025cqe}.  
The second-level trigger CPU farm was reinforced with additional servers. This enhancement, together with several framework improvements, allowed the HLT1 output rate to be further increased from  1\mhz to 1.2\mhz in October 2024. 

The performance shown in this article is obtained
with data recorded at an instantaneous luminosity of $\lum = 2\times 10^{33} \invcmas$ during 
the last part of 2024, unless explicitly mentioned otherwise. 
This corresponds to the nominal value intended
for the operation at LHCb during the Runs~3 and 4 of the LHC. 
The data-taking efficiency was approximately 95\% during this period. 

\subsection{Fixed-target and heavy-ion collisions}
\begin{figure}[!t]
	\centering
	\includegraphics[width=1.0\linewidth]{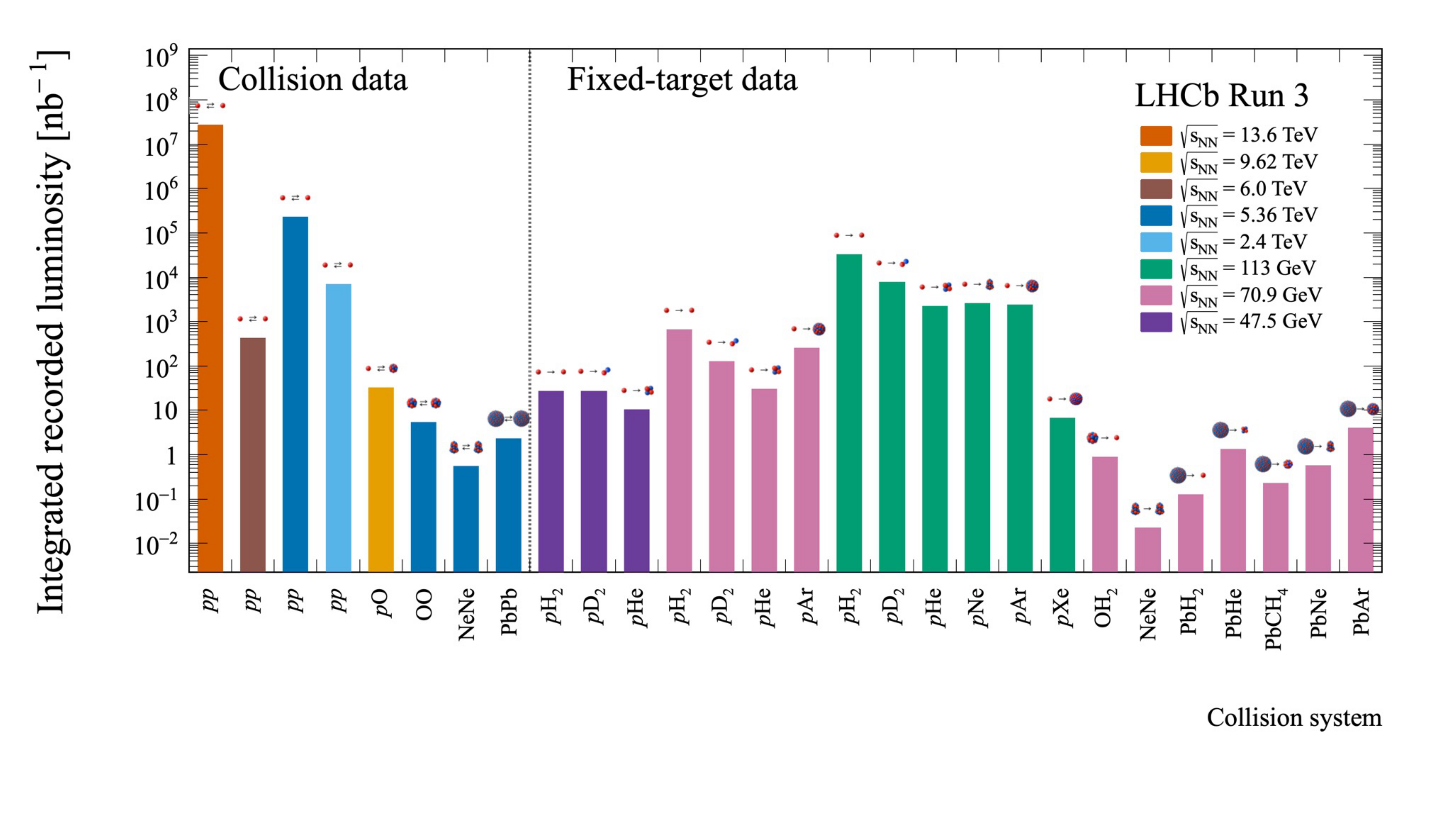}
    \vspace{-1.5cm}
	\caption{
    Size of the data samples recorded by LHCb in Run~3 from 2024 to 2026, for the various collision systems.
    The separation between the collider and fixed-target data is indicated by the vertical line.
    In 2025 LHCb also recorded OAr fixed-target collisions, however the
    circulating oxygen beam was in the backward direction.
    }
	\label{fig:SMOG2_lumi}
\end{figure}

An important part of the LHCb physics programme comprises the analysis of heavy-nuclei interactions, both in fixed-target and in collision mode. The data size from a large variety of collision systems collected in Run~3 from 2024 to 2026, ranging from $pp$ to PbPb, are shown in Fig.~\ref{fig:SMOG2_lumi}.

The increased detector granularity and improved flexibility of the trigger system have opened new possibilities thanks to enhanced tracking capabilities. In particular, in Run~2 the tracking detectors were reaching saturation at high multiplicities, thus failing to reconstruct events with centralities lower than 65\%. 
The Run-3 detector was capable of
reconstructing events in the centrality range~\cite{LHCb-DP-2021-002}  down to $40\%$
thanks to the high granularity of the SciFi tracker. 

\begin{figure}[!b]
	\centering
    \includegraphics[width = 0.47\linewidth]{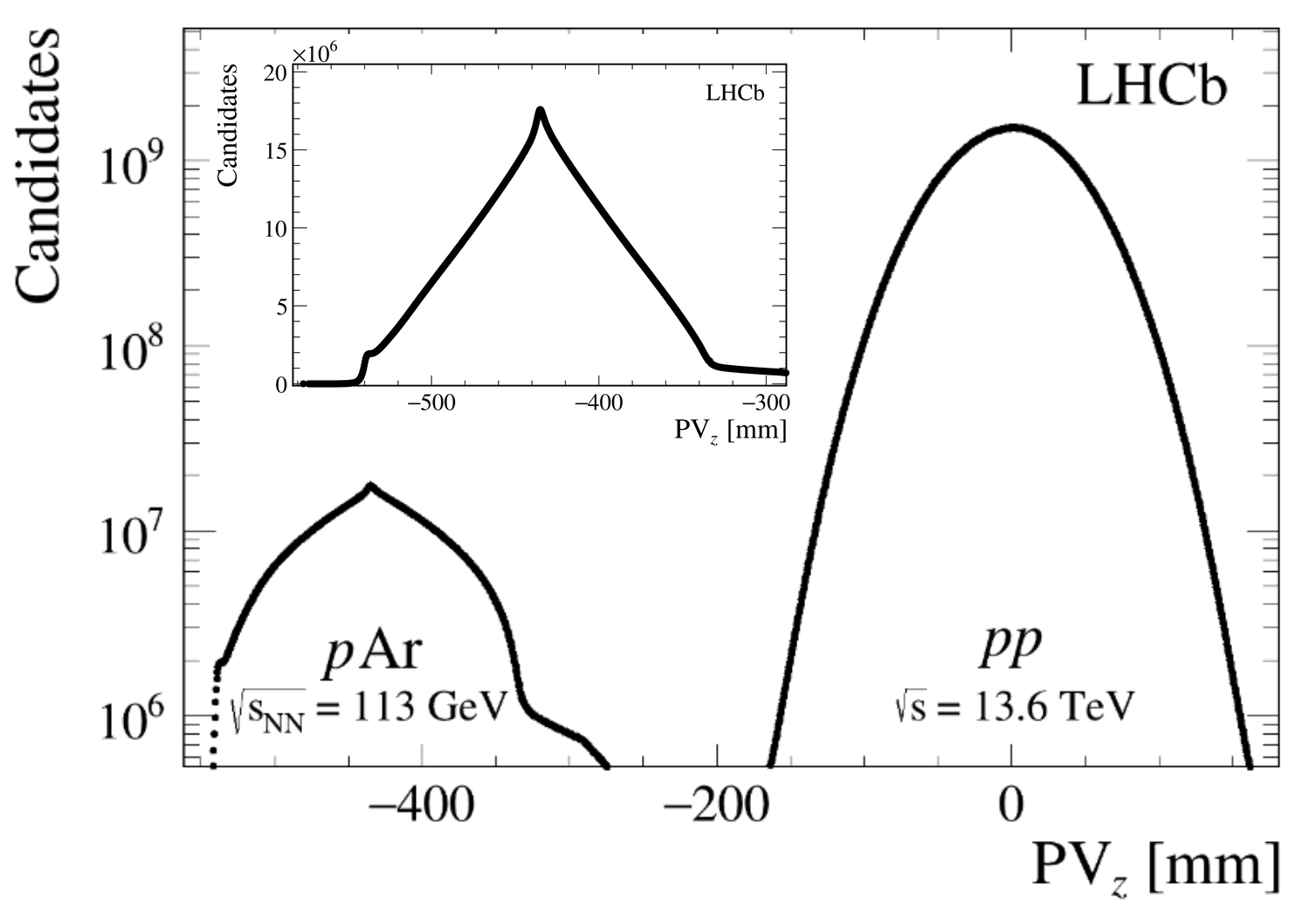}
    \includegraphics[width=0.49\linewidth]{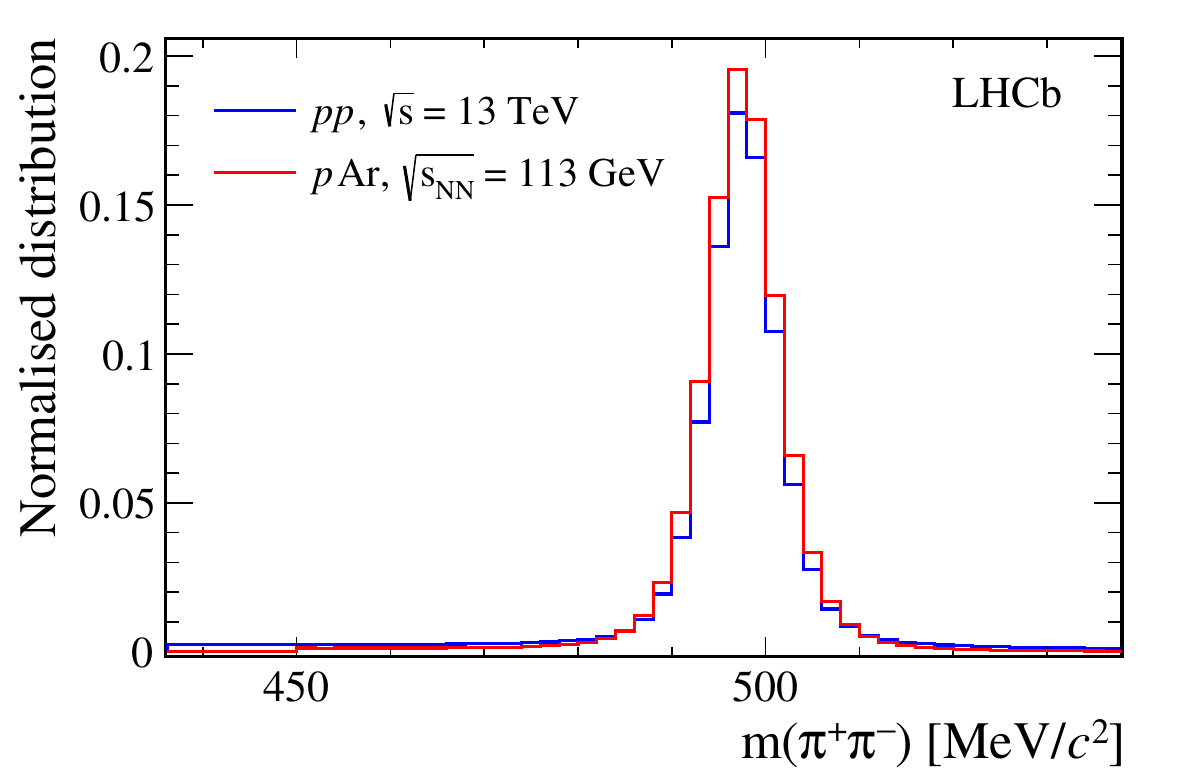}
	\caption{
    (Left) Distributions of the \textit{z} coordinate for PVs reconstructed in the first trigger level under data-taking conditions with overlapping $pp$ and $p$Ar collisions. 
    The inset shows the $p$Ar region on a linear scale, illustrating the gas density distribution. (Right) Invariant-mass distributions for $\KS \to \pip\pim$ decays reconstructed in HLT1 from $pp$ and $p$Ar collisions. The \KS invariant-mass distributions for $p$Ar and $pp$ have comparable widths.
}
	\label{fig:SMOG2}
\end{figure}

Owing to the flexibility of the data acquisition and first-level trigger system, the concurrent reconstruction of beam-beam and beam-gas collisions is successfully achieved by tuning the reconstruction algorithms to cope with these different collision configurations and energies.
The collision vertex reconstruction~\cite{Dziurda:2024xpw} is illustrated in Fig.~\ref{fig:SMOG2}, where the distribution of the $z$ coordinate of $pp$ and $p$Ar vertices is shown, as reconstructed in HLT1. Two distinct peaks are observed, corresponding to beam-gas and beam-beam collisions. The performance is found to be comparable for the two collision types and
no loss in vertex finding efficiency is observed for beam-beam collisions due to gas injection.

The invariant-mass distribution for $\decay{\KS}{\pip \pim}$ decays reconstructed at the HLT1 level is shown in the right of Fig.~\ref{fig:SMOG2}. The distributions are shown separately for \KS-mesons originating from $pp$ and $p$Ar collision systems in 2022. The widths of the mass peaks are found to be comparable, demonstrating that the detector momentum resolution is only weakly dependent on primary vertex~(PV) position $z$.

Reconstructed events from fixed-target collisions are then filtered according to a set of dedicated selection algorithms.
The LHCb detector can therefore be considered as having two distinct and independent interaction regions, allowing the study of collisions in two different systems and at two energy scales.

\subsection{Online}
The removal of the hardware trigger has drastically increased the 
requirements for the data acquisition system in Run~3. The 
detector electronics had to be redesigned to cope with a 
readout mode without hardware trigger, implying new architectural choices of the data acquisition 
system~\cite{refTriggerless}. This is reflected in the choices made for the central 
readout control system, both in terms of technology choices and system-level 
architecture. The system is able to provide the front-end electronics, with a 
clock of a frequency of 40\mhz with a variation of the clock phase 
better than 5\ps and an absolute control of the clock phase of about 0.2\ns, 
satisfying the LHCb Upgrade~I requirements~\cite{refTFC}. The
LHCb experiment leveraged the generic capabilities of the PCIe40 common back-end readout card~\cite{refPCIe40} by using the same hardware for different functionalities and adapting its firmware and software for the different use cases, such as 
slow control to the front-end boards~\cite{refGBT} and data decoding and processing at the back-end level.
\begin{figure}[b]
    \centering
    \begin{picture}(450,145)(0,0)
        \put(0,0){ \includegraphics[width=0.49\linewidth]{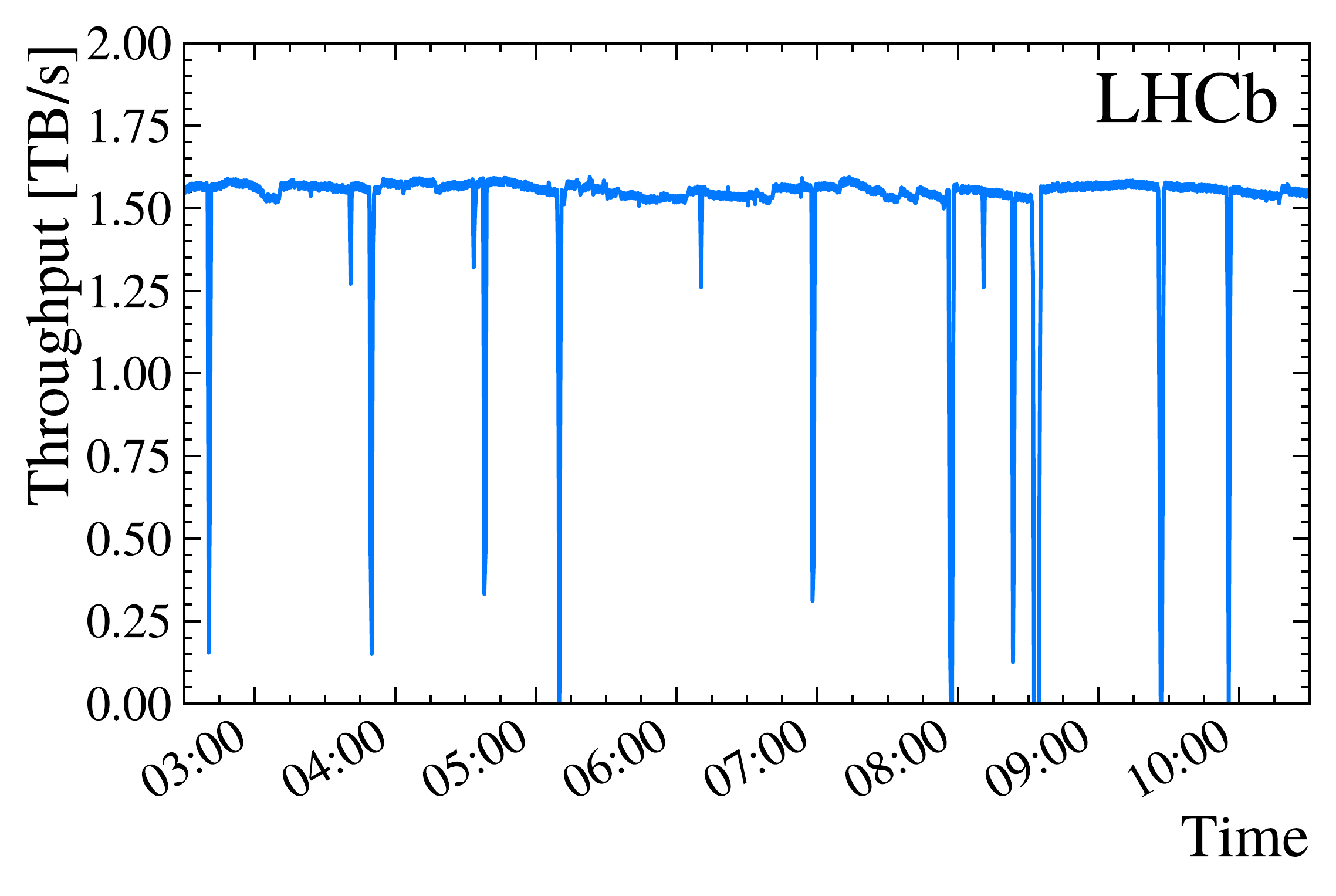}}
   \put(240,9){\includegraphics[width=0.45\linewidth]{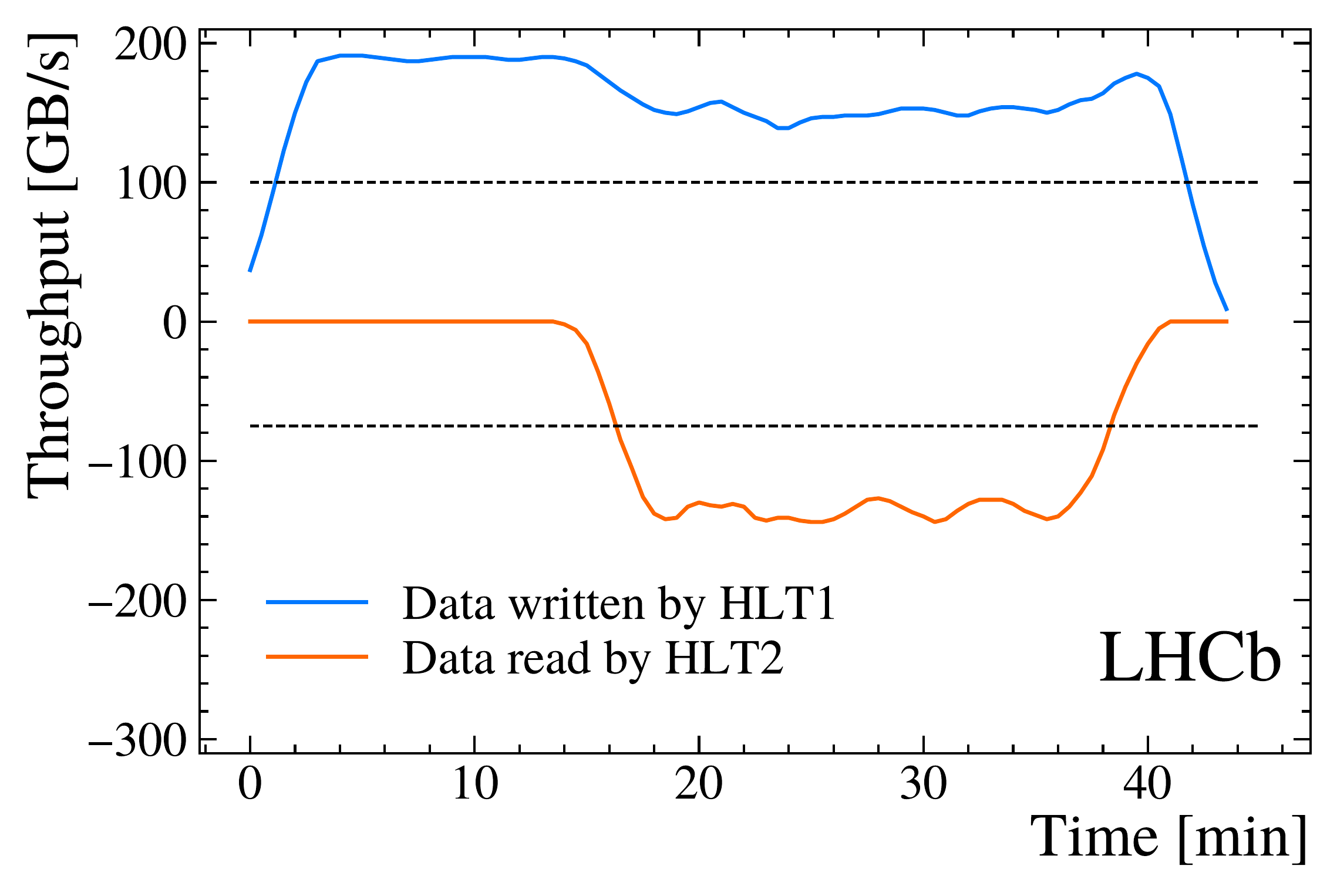}}
   \end{picture}
\caption{
(Left) Aggregate event-builder network throughput rate as a function of time for a $pp$ collision data run period acquired in 2024. (Right) Total aggregated I/O sustained by the LHCb HLT1 storage during an example run in 2024. The black dotted lines indicate the design performances. The HLT2 stage reads the data from HLT1 storage and therefore reduces the data size, as reflected by the negative values.
    }
    \label{fig:online}
\end{figure}

The event-builder servers assemble data fragments originating in the same bunch crossing from  13\,000 individual detector data sources corresponding to
a total of about 1 million detector channels on top of 41 million VELO pixels.
This represents an unprecedented data rate 
and forms the biggest data acquisition system for any scientific instrument built today, for a maximal bandwidth of 4\,\unit{TB/s}. 

A compact system for the event builder has been designed to minimise the cost,
resulting in a complex and challenging data flow in the server computers, the main building blocks of the event builder~\cite{LHCb-TDR-016}. The data flows between the various components of these computers exceed 50\,\unit{GB/s}. 
An optimised data distribution and synchronisation algorithm, combined with buffering at the end nodes, prevents network congestion.
In \textit{pp} runs, at nominal luminosity, a throughput of about 1.5\,\unit{TB/s}  is measured, see  Fig.~\ref{fig:online}, whereas in synthetic tests, up to 5\,\unit{TB/s}  is achieved in the aggregate.

\begin{figure}
    \centering
    \includegraphics[width=0.60\linewidth]{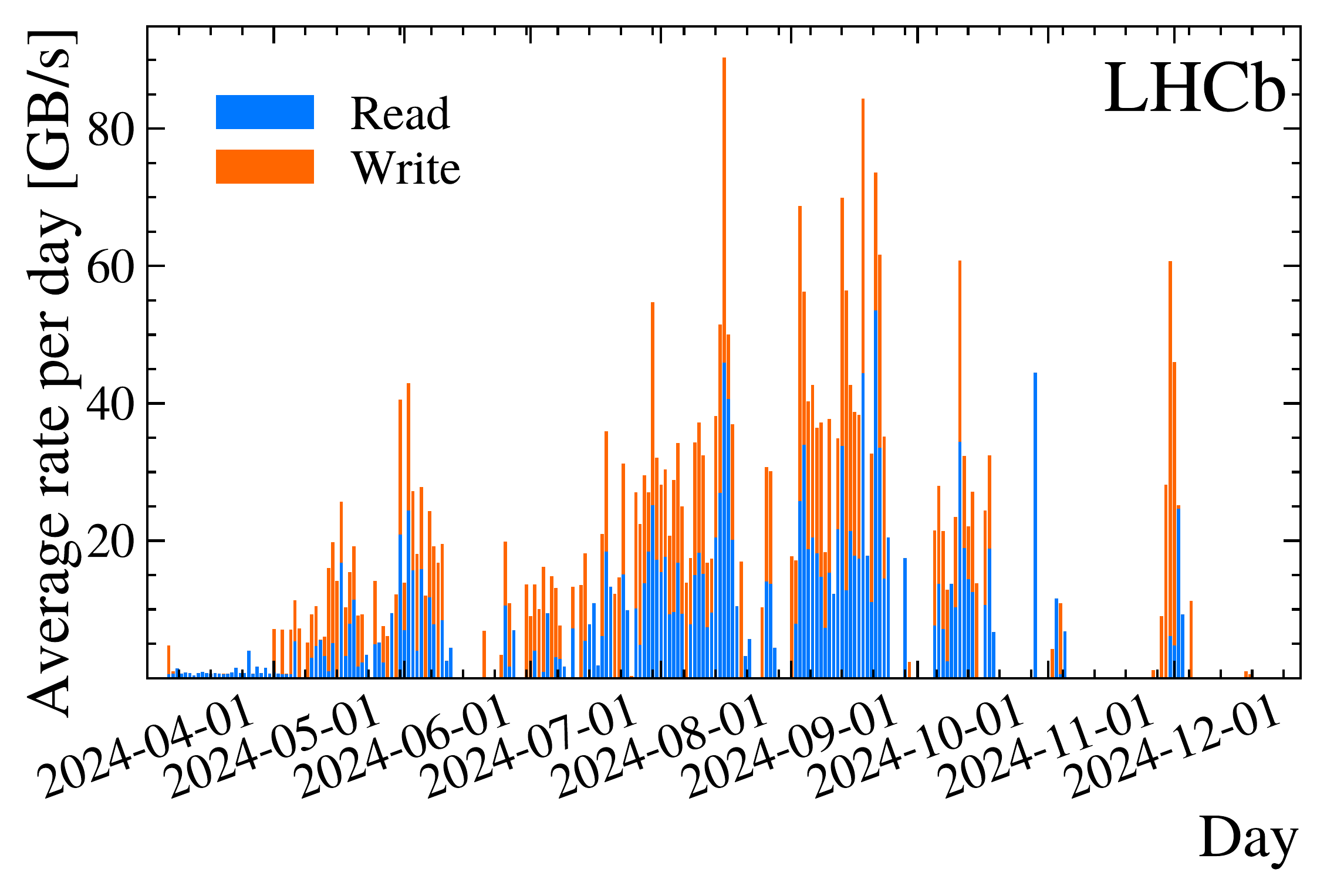}
    \caption{
    Performance in I/O of the HLT2 storage system~\cite{10.5555/1298455.1298485} during the 2024 \textit{pp} data acquisition.}
    \label{fig:l2-storage-2024}
\end{figure}

There are two large storage systems in the LHCb online infrastructure. The HLT1 buffer disk separates the HLT1 and HLT2 trigger stages, and provides high bandwidth with a continuous read and write traffic. The total sustained Input/Output (I/O) rate to the system is shown in Fig.~\ref{fig:online}. 
The second large storage system stores data~\cite{10.5555/1298455.1298485} from HLT2, after applying compression algorithms.
Finally, the data is sent to final storage on tape at the Tier-0 centre.
The performance of the HLT2 storage system for the full 2024 $pp$ data acquisition is shown in Fig.~\ref{fig:l2-storage-2024}.

The experiment control system~\cite{Gaspar:2004bq} provides the interface to the operator, and the overall automation of the experiment's routine operations and error recovery procedures, ensuring efficient data taking.
It is a distributed system, with 117 supervision control and data acquisition applications and is responsible for the control and monitoring of more than 25\,000 components. It handles the configuration of the data acquisition and the archiving of
operational values in the online system, which amounts to approximately 60\gbytes per day.

The online system operated stably and at peak performance since the beginning of Run~3. No significant failure has been observed, and recent work has focused mainly on improving the automation of operations and on performance optimization. In particular, the HLT2 input processsing throughput is performing at twice its design value.

\subsection{Background and luminosity measurements}\label{sec:plume}

The dedicated detectors PLUME, Beam Conditions Monitor (BCM) and 
Radiation Monitoring System (RMS) monitor the LHC performance in terms of
beam-induced background and luminosity. These background sources can originate
from beam-gas interactions occurring upstream of the interaction point, from interactions with collimators, or from the beam halo.
In addition to the dedicated PLUME detector, 
which primarily monitors the online luminosity, 
the other LHCb subdetectors are used for the determination of the integrated luminosity of the acquired data sample for physics analyses. 

The LHCb experiment mainly operates at a constant instantaneous luminosity maintaining stable detector occupancies throughout an LHC fill. 
This is achieved via luminosity levelling, where the beams are transversely displaced in the $x$–$y$ plane to keep the luminosity constant~\cite{Alemany-Fernandez:2013bya}. 
This levelling is continuously monitored and adjusted during a fill, compensating for the decrease in beam intensity over time. 
For heavy-ion collisions, where beam intensities drop more rapidly, levelling is typically only applied at the beginning of the fill.
The levelling procedure is performed by the LHC operators, with continuous feedback from the LHCb detectors, primarily PLUME, with RMS as backup system.

\begin{figure}[!b]
    \centering
    \includegraphics[width=0.85\linewidth]{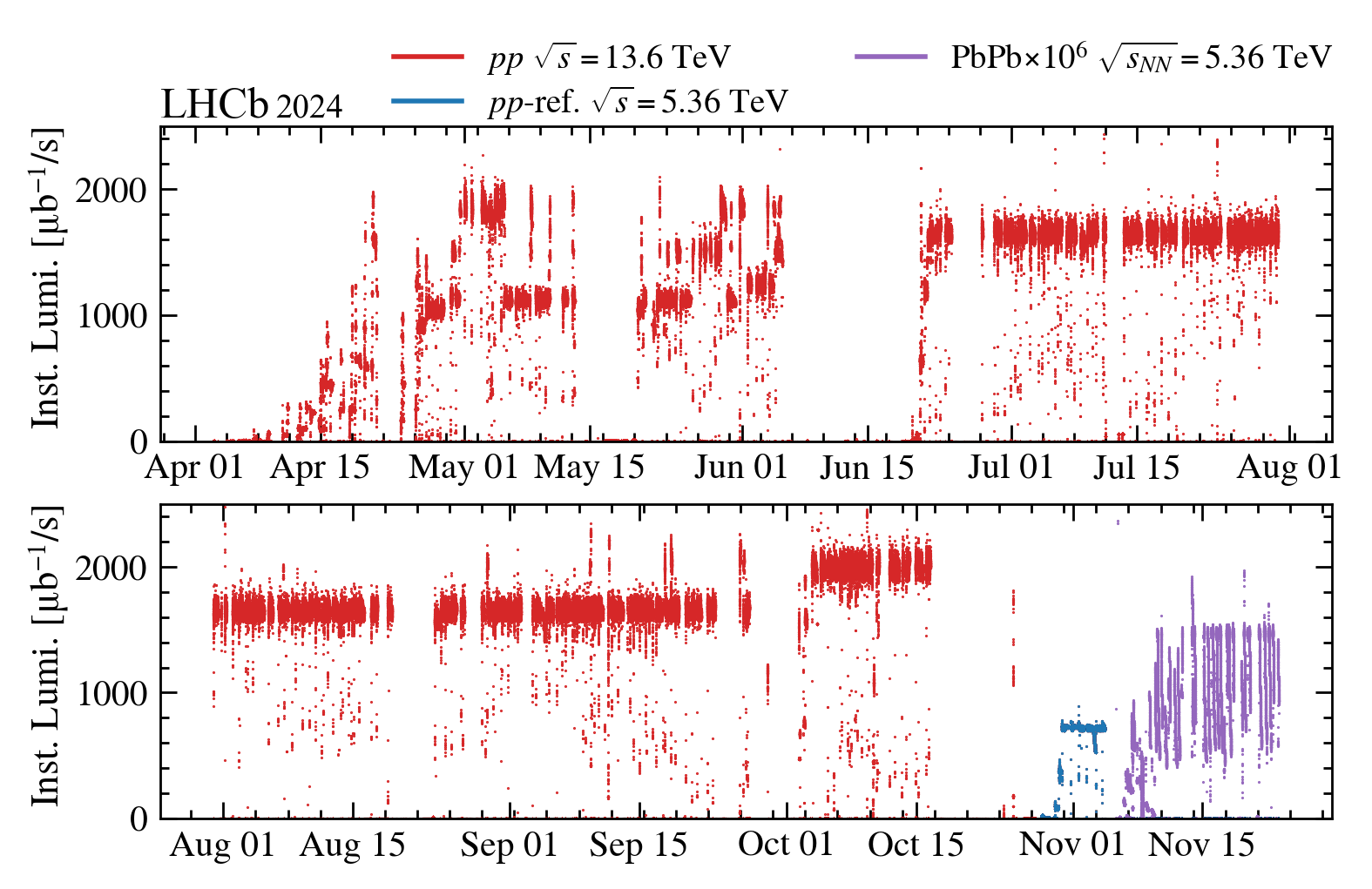}
    \caption{
    Instantaneous luminosity measured by PLUME as a function of time during 2024. The red, blue and purple points correspond to the nominal $pp$ run, $pp$ run at $\sqrt{s}=5.36\tev$ 
    and to the heavy ion run, respectively.
    The different values of the pile-up correspond to a mix of commissioning and physics runs.}
    \label{fig:PLUME}
\end{figure}

The PLUME detector is a hodoscope consisting of 
48 photomultiplier tubes (PMTs). 
Its primary function is to measure the instantaneous luminosity delivered to the LHCb experiment and provide real-time information to the LHC. 
The data collected by 
PLUME are processed by the HLT and stored to enable a 
more precise offline luminosity determination. Figure~\ref{fig:PLUME} presents the 
instantaneous luminosity measured online by PLUME throughout 2024, with an efficiency of about 99\% during stable beams.

The gain of the PLUME PMTs is adjusted before each physics fill, and then continuously monitored, to maintain a stable response within 3\%.
To evaluate the impact of the gain variations on the luminosity measurement, 
the offline ADC spectra are shifted according to the observed gain variations, and the integrated luminosity  recomputed. The resulting impact on the online estimate of the integrated luminosity is found to be 0.4\%.

The absolute luminosity is determined using a process with known cross-section~\cite{LHCb-PAPER-2014-047}.
The cross-section of a visible $pp$ interaction is determined by measuring the beam profiles 
with the variation of the beam overlap during van der Meer scans~\cite{Balagura:2011yw}. The cross-section is determined through systematic beam separation measurements in both horizontal and vertical planes.
During the van der Meer calibration campaigns, multiple consecutive scans are performed, leading to variations in the extracted visible cross-sections. 
Additionally, emittance scans using physics beams are routinely performed to monitor the stability of cross-section calibrations over time, where the beams are moved
in the horizontal and vertical planes. Emittance scans are shorter and less precise than a full van der Meer scan and generally performed at the very beginning of a
fill and towards the end, in 9 or 15 steps. It can also provide an indirect measurement of the transverse emittance of the beams, as a result of their
convoluted beam-sizes.
Spurious protons in nominally empty bunches can affect the luminosity determination and are quantified with the aid of beam-gas interactions~\cite{LHCb-PAPER-2026-025}.

The total integrated luminosity recorded by the LHCb experiment and measured online 
by the PLUME detector is $9.6 \pm 0.4$\invfb for $pp$ collisions in 2024 at 
$\sqs=13.6\tev$, $233 \pm 11$\invpb for the 2024 $pp$ collision at 
$\sqs=5.36\tev$ (corresponding to the nucleon-nucleon centre-of-mass energy in PbPb collisions) and $0.46 \pm 0.02$\invnb for the 2024 PbPb runs at 
$\sqsnn=5.36\tev$~\cite{LHCb-DP-2026-001}. 
\begin{figure}[b] 
\centering 
    \begin{picture}(450,185)(0,0)
        \put(50,-3){\includegraphics[width=0.77\linewidth]{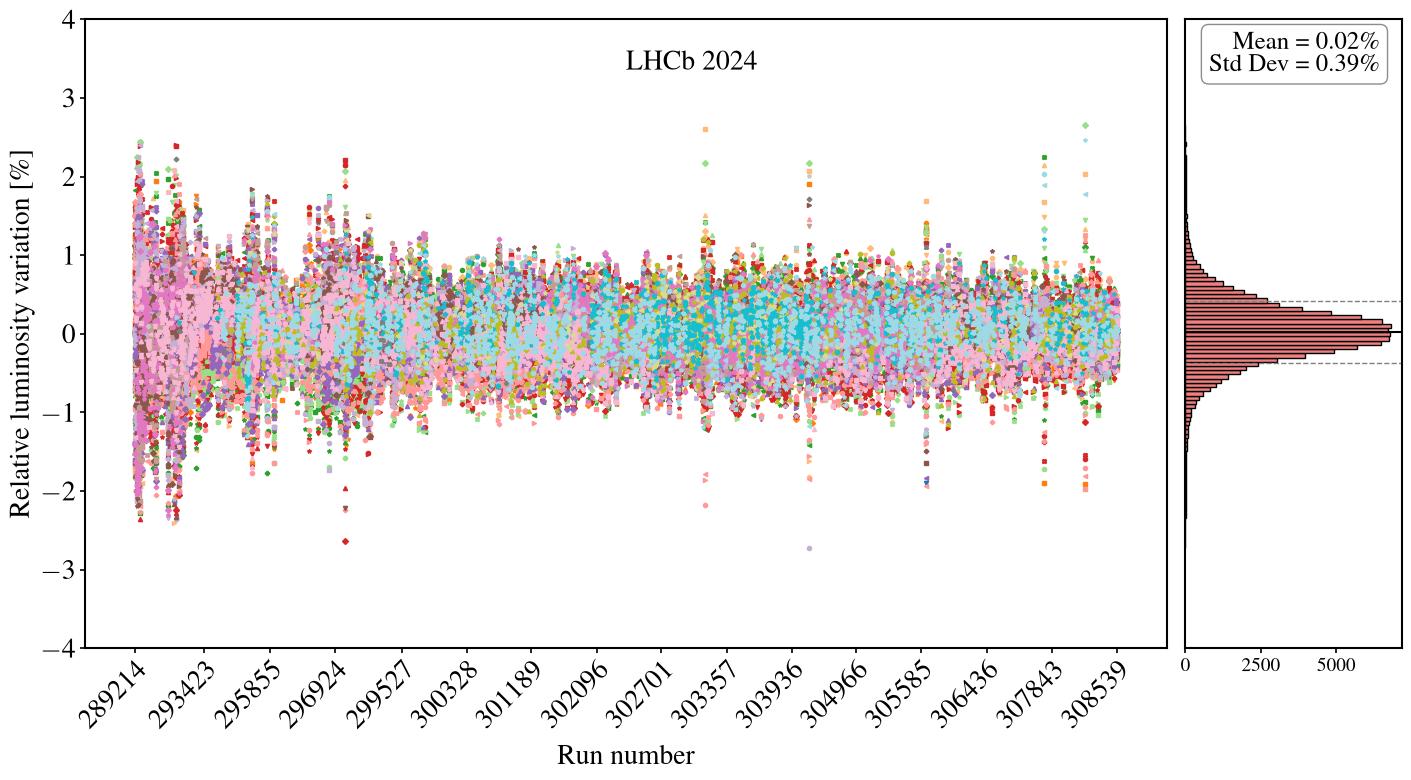}}
        \put(360,10){\scriptsize Counters}
        \end{picture}
         
\caption{
Relative luminosity variation across the 2024 $pp$ data acquisition for all available LHCb luminosity counters, shown with respect to the PLUME measurement. Values are reported per run number, with a maximum run duration of one hour.  Different colours represent different counters. 
The overall standard deviation is 0.39$\%$.} \label{fig:thefigurewe_did_not_do_yet} 
\end{figure}

In order to minimise systematic uncertainties for physics analysis,
the offline luminosity determination considers
several complementary measurements
across a range of detector information, from low-level quantities such as hit counts and cluster rates, to higher-level observables like track multiplicities. 
In total, ten types of luminosity proxies have been implemented for Run~3, including: number of VELO~\cite{LHCb-DP-2025-006} vertices, clusters, and tracks; SciFi clusters; total and transverse energy measured by the calorimeter; and muon station hits.
These measurements are recorded at the HLT1 level in a dedicated luminosity data stream. 

At the HLT2 stage, further counters are added, including information not available at the HLT1 stage, such as the number of RICH detector hits~\cite{LHCb-DP-2024-003}. 
To ensure that the exact amount of luminosity processed in physics analyses can be determined, so-called luminosity events are duplicated in the physics stream. 
The luminosity measurements for the counters under consideration are used for the final luminosity determination and 
agree within a standard deviation below 1$\%$, confirming the robustness of the luminosity measurement, and is shown in Fig.~\ref{fig:thefigurewe_did_not_do_yet}.

\begin{table}[b]
\centering
\caption{
Origin of the beam dumps triggered by BCM during 2022 to 2024 operation. The injection of the beam from SPS into LHC close to LHCb is particularly delicate and led to backgrounds
and subsequent beam dumps in four occasions between 2022 and 2024. In one case, the beam interaction with a microscopic particle detached from the inside of the beam pipe (UFO) caused a beam dump.}
\begin{tabular}{ll}
\hline
Date and time &  Beam dump details\\
\hline
2024-09-27 12:44:14 &  Injection  \\
2023-08-31 14:27:33 &  Injection  \\
2023-08-31 14:02:38 &  Injection  \\
2023-06-24 22:51:46 &  LHC instrumentation validation \\
2023-04-11 22:31:23 &  Injection  \\
2022-10-22 16:46:10 &  UFO  \\
\hline
\end{tabular}
\label{tab:dumps}
\vspace{0.5cm}
\end{table}

\begin{figure}[!b]
\centering
\includegraphics[width=0.4\linewidth]{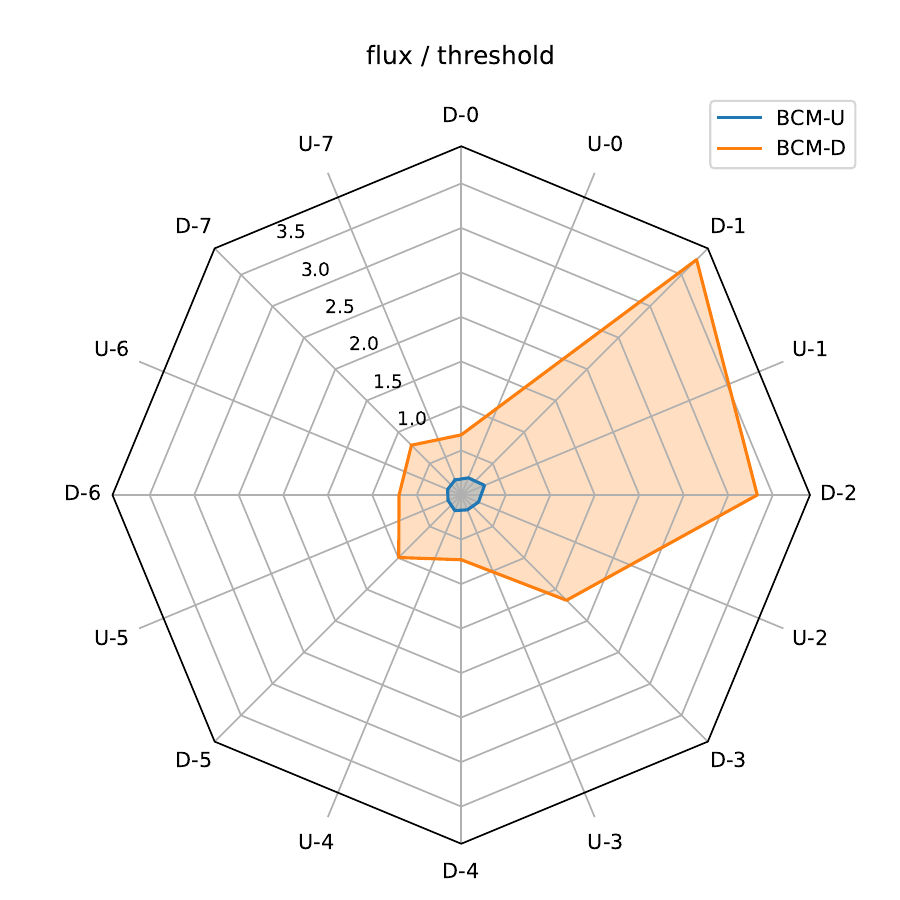}
\includegraphics[width=0.58\linewidth]{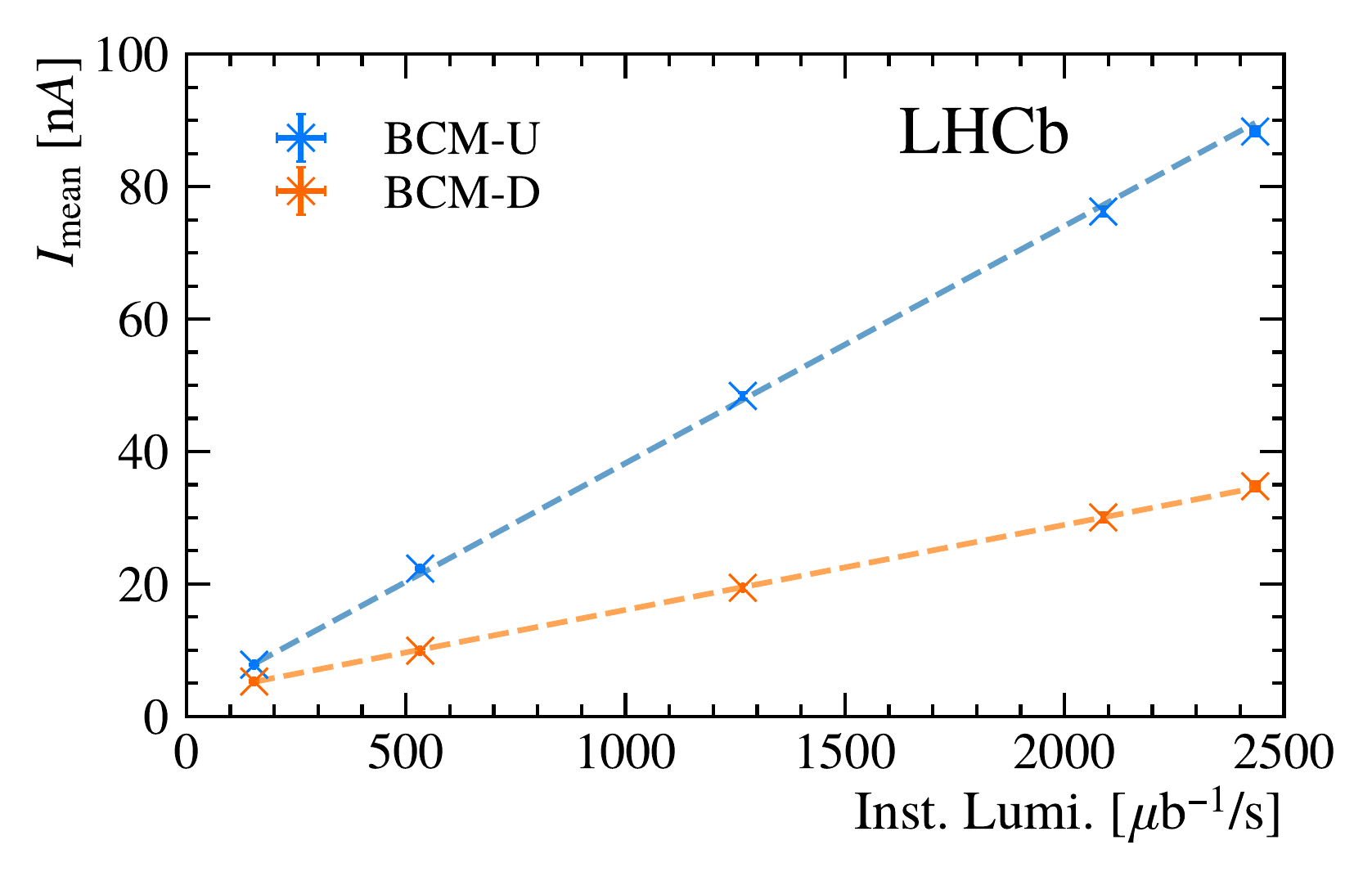}
\caption{
(Left) Diamond currents for all BCM stations, normalised to dump threshold as measured during the beam dump of 27 Sep 2024.
(Right) Average BCM-U and BCM-D currents as a function of the instantaneous luminosity measured by the PLUME detector. The current is corrected for background contributions.
}
\label{fig:bcm}
\end{figure}

The BCM is built of $2\times 8$ polycrystalline 
diamond sensors that are mounted radially around the beam pipe in two stations, upstream (BCM-U) and downstream (BCM-D) of the interaction point. 
By measuring beam-induced currents, the BCM detects unsafe beam conditions, aiming to minimise damage to sensitive LHCb components, such as the VELO detector. 
The BCM is integrated into the LHC beam interlock system~\cite{BIS} and can withdraw beam permissions leading to beam extractions or preventing beam injections into the LHC.
These beam dumps are triggered if currents measured at the diamond sensors exceed dedicated threshold values~\cite{MIBAD}. 
During 2022 to 2024 operation, the BCM dumped the beam six times in total. All dump incidents, listed in Table~\ref{tab:dumps}, were triggered by the downstream station 
and were verified as justified by the LHC operators. 
The maximal current at each diamond sensor, normalised to its dump threshold, for the last dump in Table~\ref{tab:dumps}, is visualised in Fig.~\ref{fig:bcm} (left). The average current measured by each BCM station is proportional to the value of the instantaneous luminosity.

The upgraded RMS for Run~3~\cite{LHCb-DP-2025-005} provides redundancy to \lhcb's beam and background monitoring infrastructure.
It measures currents and provides together with PLUME and BCM real-time monitoring of beam-induced background and instantaneous luminosity measurements.

The RMS detector consists of four metal-foil detector modules positioned crosswise around the beam pipe at a distance of $2.2\m$ upstream of the nominal interaction point on the  concrete wall separating the \lhcb cavern from the \lhc tunnel.
The modules are arranged in a symmetric configuration with respect to the beam pipe, featuring both top-bottom and left-right orientations, thus providing comprehensive spatial coverage.
The central sensing element consists of a $9\!\times\!9\cma$, $50\mum$-thick copper foil, surrounded by collecting foils and shielding metal foil layers.
The detector exploits the secondary electron emission~\cite{Sternglass:1957, Bruining:2016} from metal surfaces when traversed by charged particles.
The electrical current charges an integrating capacitor which then generates pulses at a certain frequency. 

The signals from RMS are read by  an autonomous data acquisition system, which operates independently of the central \lhcb one. The RMS luminosity is regularly normalised to the PLUME value, which allows the system to provide coverage during any PLUME downtime periods, thereby ensuring uninterrupted feedback to the LHC operator.
\begin{figure}[!b]
  \begin{center}
    \includegraphics[width=0.6\linewidth]{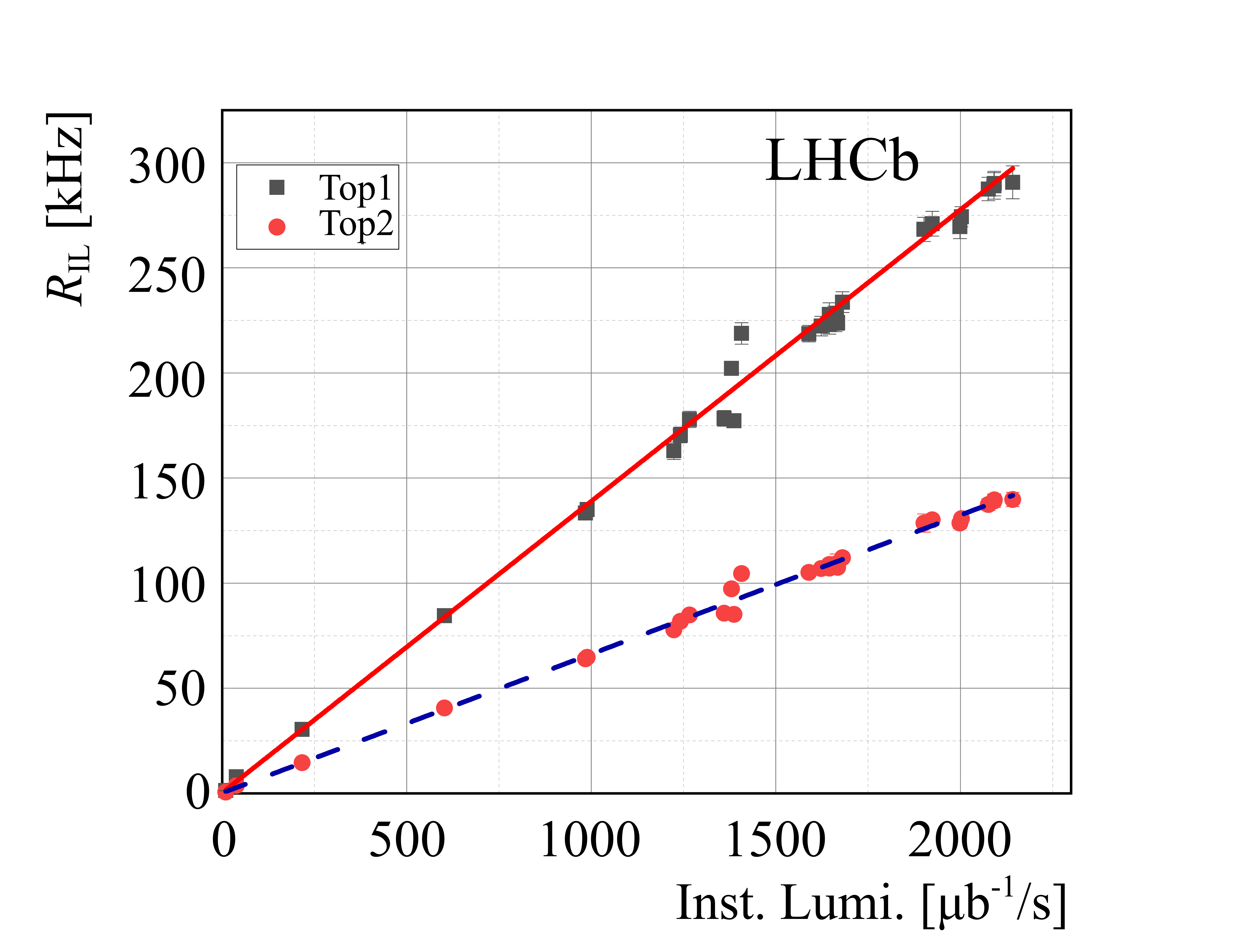}
  \end{center}
  \caption{
    RMS frequency for the sensor closer to the beam (Top 1) and farther from the beam (Top 2), as a function of the instantaneous luminosity measured by PLUME, adapted from Ref.~\cite{LHCb-DP-2025-005}.}
  \label{fig:rms:plume}
\end{figure}
The correlation between RMS and PLUME measurements provides crucial validation of the performance of both systems.
Figure~\ref{fig:rms:plume} demonstrates the linear relationship between RMS sensor frequencies and PLUME luminosity measurements during 2024 \textit{pp} collision data taking, with correlation coefficients exceeding 0.99 across the entire operational range.

\clearpage
\section{Tracking detectors}

The tracking system has been completely replaced for the upgraded LHCb detector. 
The new system includes the VELO, the UT and the SciFi detector. 

The VELO detector~\cite{LHCb-DP-2024-001} is positioned around the beam interaction region, playing a key role in reconstructing PVs from the collisions and secondary vertices (SVs) from the decays of beauty and charm particles. 
It is composed of 26 modules in each detector half on either side of the beamline, with the first sensitive pixel sensor positioned just 5.1\mm from the beamline, when the shims are removed.

The UT~\cite{LHCb-DP-2026-003} is located at the entrance of the LHCb dipole 
magnet. It is composed of four planes of silicon-strip detectors, each $1.34\,{\rm m}$ high, and $1.53\,(1.72)$\m wide for the two stations closer (farther) from the interaction point.

The SciFi tracker\cite{LHCb-DP-2026-004} is the downstream tracking detector, 
replacing the previous Inner and Outer Trackers\cite{LHCb-DP-2008-001}. Spanning an area of about $6\times 5\,\rm{m^2}$ for each of its 12 layers, it employs an innovative technology utilizing over 10\,000\km of 250\mum-diameter blue-light emitting scintillating fibers. The scintillation light is detected by silicon photomultipliers (SiPMs) positioned at the edge of the acceptance. The 20-fold increased granularity compared to the Outer Tracker in Run 1--2 enables the detector to handle higher detector occupancies and thus higher instantaneous luminosities. 

\subsection{Vertex locator}

Comprised of 52 modules employing hybrid silicon pixel technology, the upgraded VELO significantly enhances track reconstruction precision, even under the demanding conditions of high particle occupancy. 
This improvement with respect to the Run~2 detector is largely due to its optimised pixel geometry (avoiding the need for combining hits from strips to form space points), to the reduced thickness of the RF-foil (from 300\mum to 250\mum), and to the closer proximity to the interaction point (from 8.2\mm to 5.1\mm). 
Each sensor is a 200\mum thick n-in-p planar silicon sensor. 
The detector contains in total 41 million 
$55\mum \times 55\mum$ pixels, read out by the custom-designed VeloPix ASIC~\cite{Poikela_2017}. 

\begin{figure}[t]
\centering
       \includegraphics[width=0.75\textwidth]{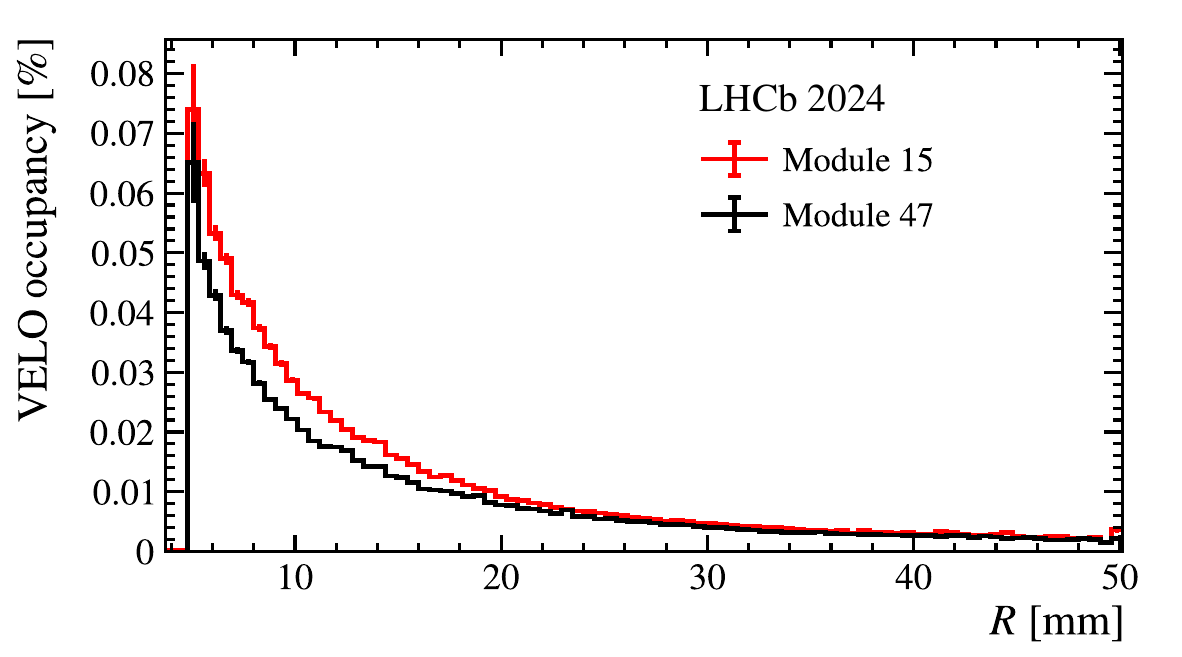} 
\caption{
Average occupancy in a central (15) and a forward (47) VELO module as a function of the radial distance $R$ to the beamline.}
\label{fig:Velo_Occ}
\end{figure}

\begin{figure}[t]
\centering
\includegraphics[width=0.45\textwidth]{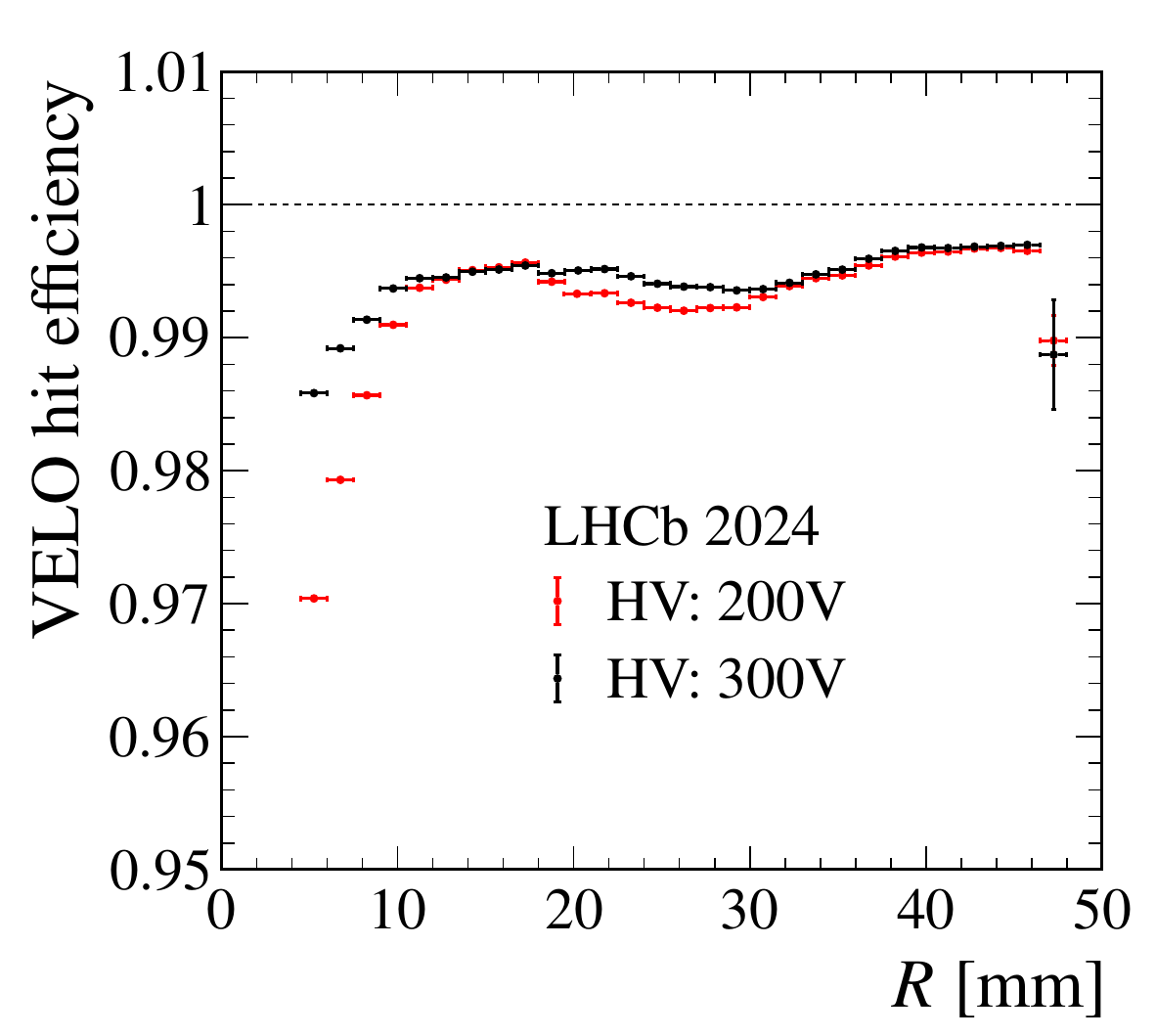}
\includegraphics[width=0.45\textwidth]{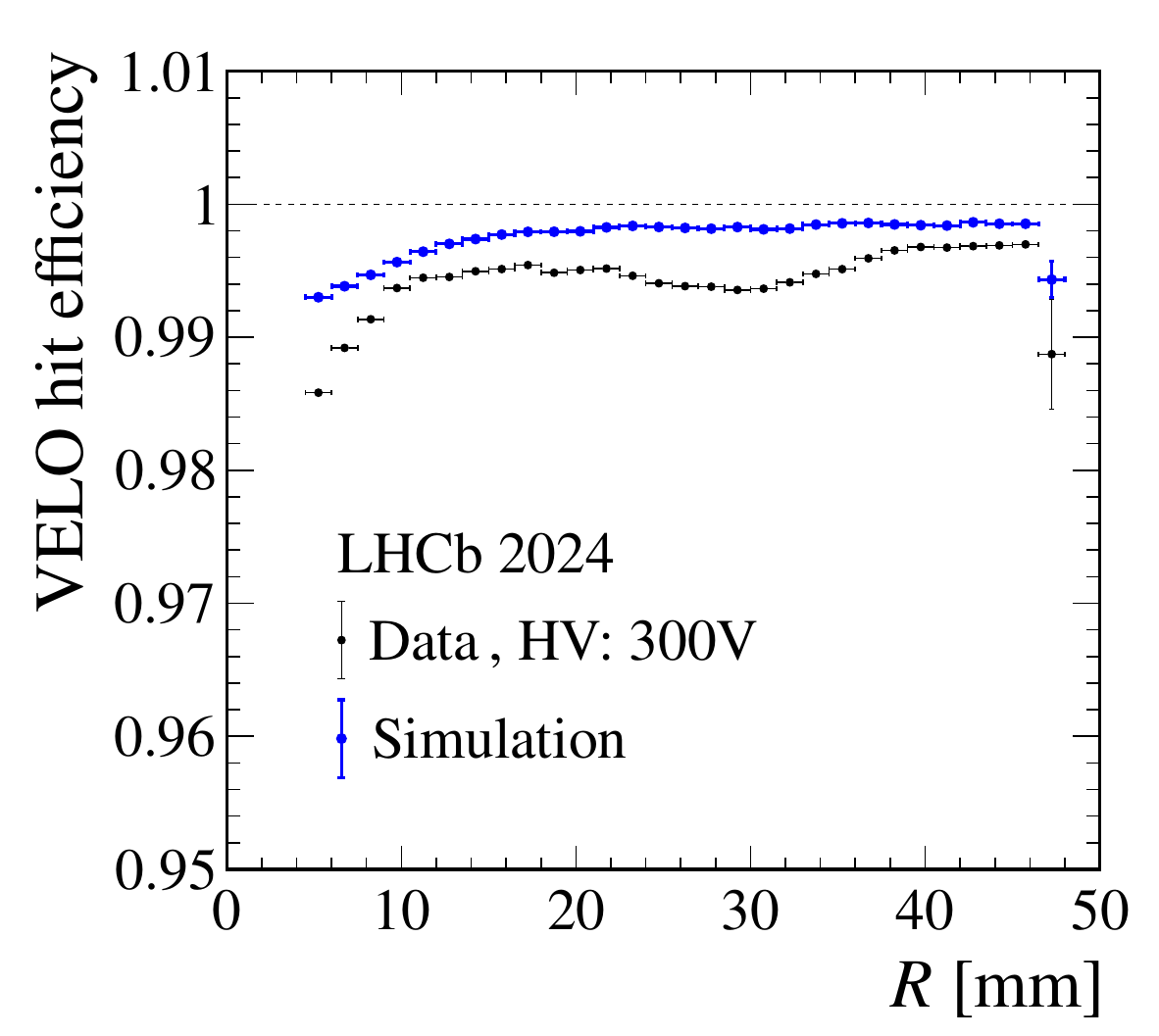}
\caption{
(Left) Hit efficiency for the VELO module 35, with two different high voltages (HV) applied. 
(Right) Efficiencies measured in   data compared to those obtained in  simulation using the same method. 
Their difference is due to occasional operational ASIC instabilities.
}
\label{fig:Velo_Eff}
\end{figure}

The VELO is moved close to the beam at the start of each fill
and provides the first position measurement of charged particles. 
The average occupancies in $pp$ collisions for a central and a forward VELO module are 
shown in Fig.~\ref{fig:Velo_Occ}. The occupancy is defined as the fraction of pixels that register a signal above a predefined threshold in a single event. 
The hits are processed by the VeloPix and read out, time ordered and combined into clusters at 40\mhz in the back-end readout FPGA~\cite{Bassi_2023}. 
The combined sensor and ASIC hit efficiency is shown in Fig.~\ref{fig:Velo_Eff}. 

It is computed by finding tracks excluding the module under study and verifying if a cluster is present at the intercept between the track and the module plane. 
The efficiencies are on average above 99\%. The hit efficiencies at small radial distances rise after increasing the high voltage from $200\,{\rm V}$ to $300\,{\rm V}$ which indicates that losses from sensor underdepletion due to radiation damage can be properly compensated by applying a higher bias.

\begin{figure}[t]
\centering
    \includegraphics[width=0.85\textwidth]{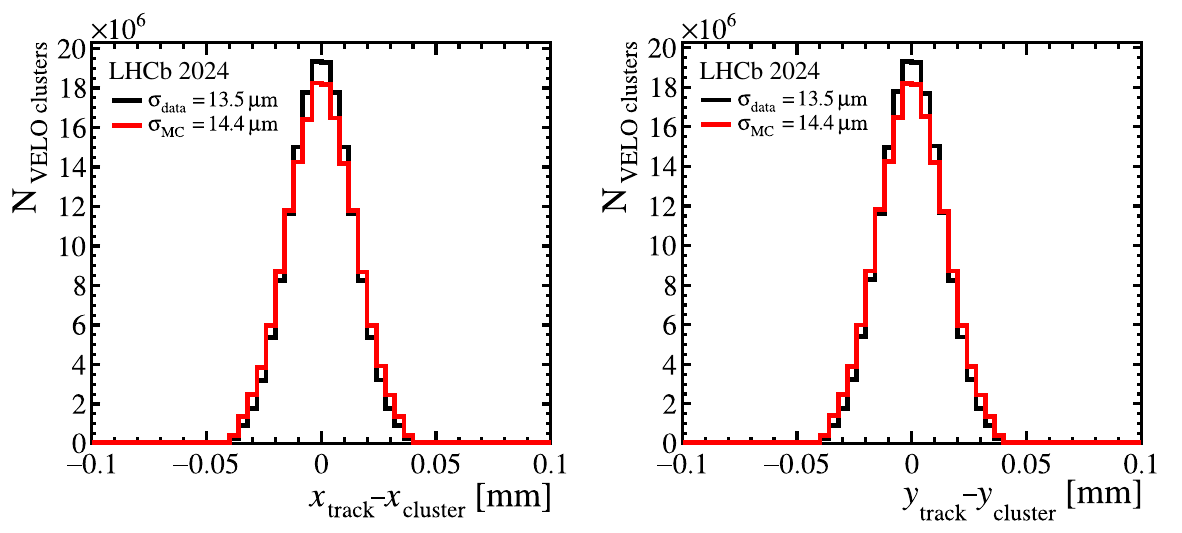}
\caption{
Unbiased residual in (left) $x$ and (right) $y$, for data  and simulation.
}
\label{fig:Velo_Res.png}
\end{figure}

Figure~\ref{fig:Velo_Res.png} shows that 
the average (unbiased) residual between the track intercept and the measured cluster position is approximately 13.5\mum. This is consistent with the expected average hit resolution of around 13\mum based on the geometry and clustering~\cite{LHCb-TDR-013}.
The residual is defined as the distance between a fitted track and one of its associated hits. 
An unbiased residual is calculated by refitting the track without including the hit under consideration.
The distribution of unbiased residuals provides access to both the resolution and any potential shift.

\begin{figure}[b]
\centering
    \includegraphics[width=0.9\textwidth]{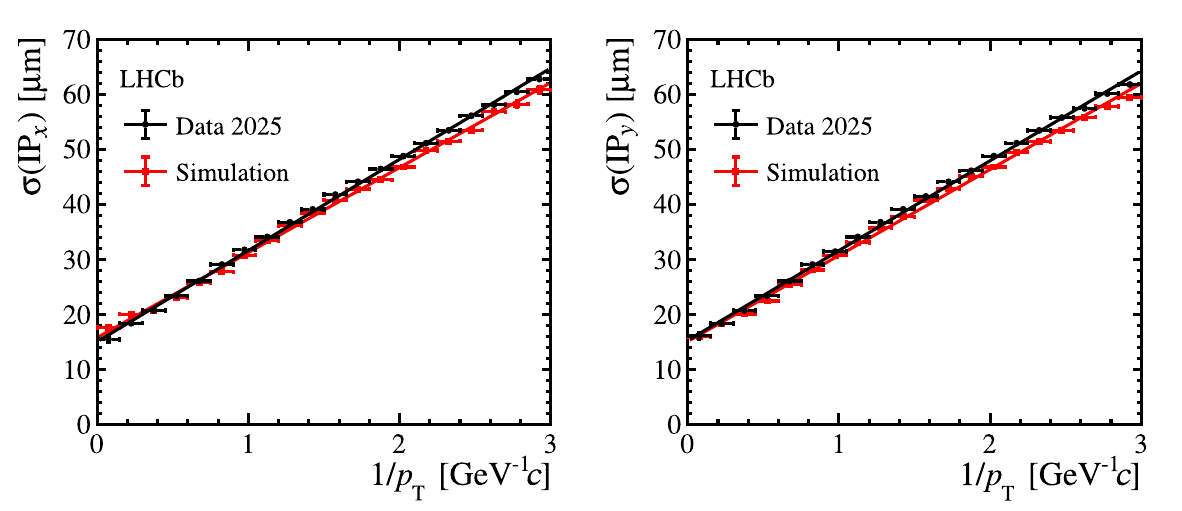}
\caption{
IP resolution as a function of ${1}/\pt$, in (left) $x$ and (right) $y$, for data obtained in 2025 and simulation.
}
\label{fig:Velo_IP}
\end{figure}

The track pointing resolution, and thus the vertexing capabilities of the VELO, are driven by the combined effects of multiple scattering, the hit resolution and the detector geometry. Optimising each of these contributions was a fundamental design goal and the main driver of the VELO R\&D programme.
The impact parameter (IP), defined as the distance of closest approach between a track and its associated PV, and its resolution provides a sensitive probe of the interplay between these contributions. 
The IP is used to discriminate between prompt tracks, produced directly at the PV, and tracks that may come from beauty or charm particle decays, and optimal performance is therefore critical early in the triggering sequence.
In 2024, the resolution was approximately 10\% worse due to the temporary shims that retracted the sensors from their nominal position by 0.5\mm. 
The IP resolution measured in 2025, with the shims removed and the sensors located closer to the interaction point, is presented in Fig.~\ref{fig:Velo_IP} and shows good agreement between data and simulation.

The charged particles used in this measurement were selected inclusively from randomly selected events. While the sample is dominated by tracks originating from PVs, it also contains tracks with false combinations of VELO and SciFi track segments and tracks from long-lived particles, which tend to degrade the measured resolution.

\begin{figure}[t]
\centering
\includegraphics[width=0.49\textwidth]{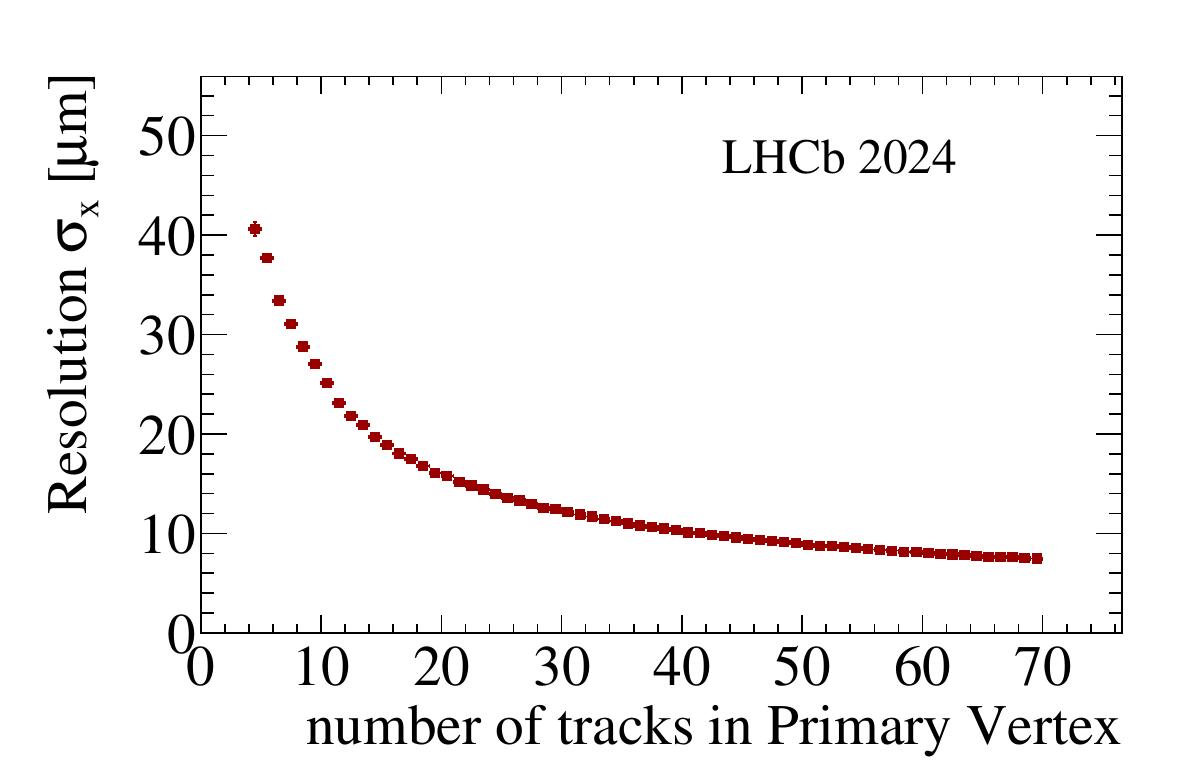}
\includegraphics[width=0.49\textwidth]{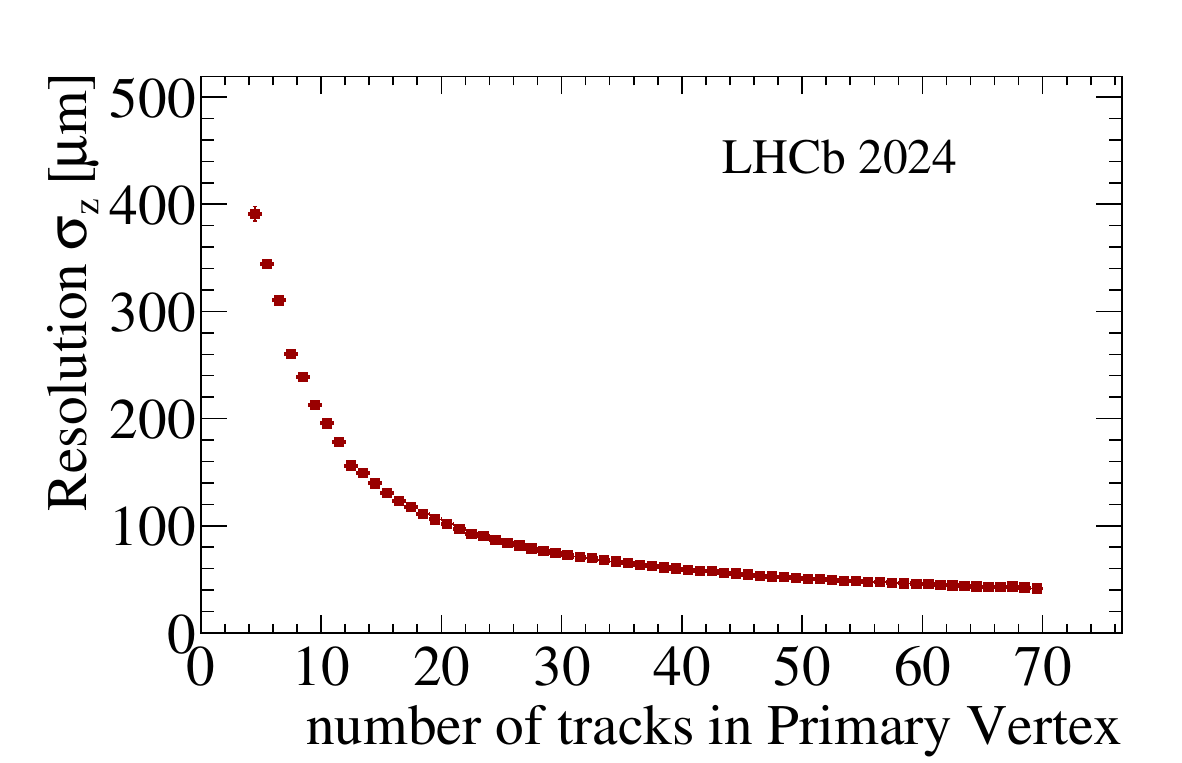}
\caption{
Resolution of the reconstructed PV $x$ and $z$ position as a function of the number of tracks associated with the PV, adapted from Ref.~\cite{LHCb-DP-2026-007}.}
\label{fig:Z_vtx}
\end{figure}

The IP resolution at high momentum is in good agreement with expectations.
This is obtained from  the intercept at $1/\pt=0$ of the linear fit to the IP resolution, and by using the true origin vertex, following the definition adopted in Ref.~\cite{LHCb-TDR-005}.
This parameter is governed by the hit resolution, the alignment quality and the detector geometry. The slope of the linear fit to the IP resolution curve on the other hand, characterises the material contribution to the resolution. 
The asymptotic value at high \pt is 30\% larger than in Run~1--2, as the larger pitch of the pixel in Run~3 compared to the strip pitch in Run~1--2 strips is not entirely compensated by the closer proximity to the interaction point. 
Since the slope of the IP against $1/\pt$  is 40\% better, the performance in 2025 surpasses the Run~1--2 IP resolution for $\pt<2\gev$.
The precise track extrapolation contributes to the accurate reconstruction of PVs, as illustrated in Fig.~\ref{fig:Z_vtx}.

\subsection{Upstream tracker}

The UT detector provides precise position measurements immediately upstream of the dipole magnet.
The planes are tiled with four types of sensors, with properties as listed in Table~\ref{tab:modules}. 
Types B, C and D cover the region close to the beampipe ($|x,y|\lesssim20\cm$) where the track density is the highest, while the Type A sensors cover the rest of the area of the UT where the track density is significantly lower.

\begin{table}[b]
    \centering
    \caption{
    Sensor characteristics for the 4 types of UT sensors. The type D 
    sensors are closest to the beampipe and have a 1/4-circle cutout that follows the beampipe contour.}
    \begin{tabular}{c|c c c c c c}
        \hline
        Sensor &  Silicon  & pitch     & Number  & Number & Size  & thickness  \\
           type  &   type   & [$\!\mum$] & of strips & of sensors & [$\!\cm^2$] &  [$\!\mum$] \\
        \hline
         A  & p-in-n & 187.5  & \phz512  & 888 & 9.950  $\times$ 9.735  & 320\\
         B  & n-in-p & \phz93.5 & 1024 & \phz48  & 9.950  $\times$ 9.735  & 320\\
         C  & n-in-p & \phz93.5 & 1024 & \phz16  & 5.145 $\times$ 9.735  & 250\\
         D  & n-in-p & \phz93.5 & 1024 & \phz16  & 5.145 $\times$ 9.735  & 250 \\
         \hline
    \end{tabular}
    \label{tab:modules}
\end{table}

\begin{figure}[t]
\centering
\includegraphics[width=0.8\textwidth]{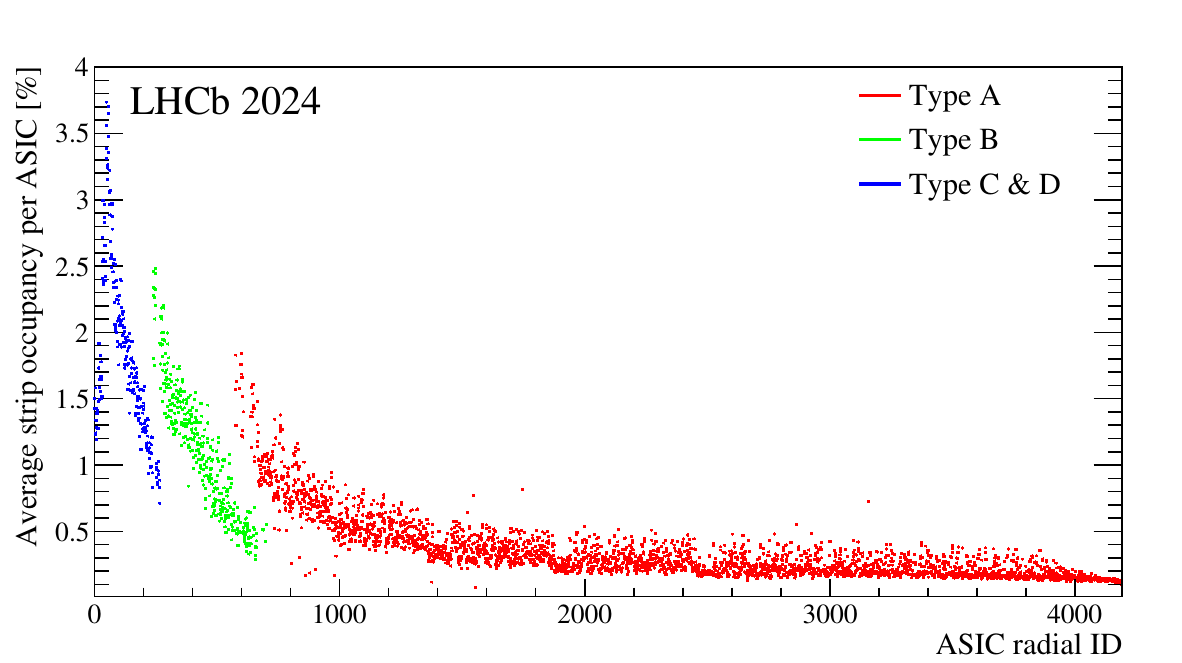}
\caption{
Average occupancy per UT strip as a function of the radial distance of the ASIC from the beamline, corresponding to HLT1-selected events at a luminosity of $\lum = 2\times 10^{33} \invcmas$. }
\label{fig:AverageStripOcc}
\end{figure}

The segmentation of the UT detector ensures that the per-strip occupancy is low, which is important for good performance in the track reconstruction. Figure~\ref{fig:AverageStripOcc} shows the average strip occupancy as a function of the ASIC~\cite{SaltAsic} readout chip number ordered by increasing radius from the $z$-axis, at the nominal LHCb operating luminosity. The innermost sensors (Types C\&D)  have the largest average strip occupancy of $\sim$2.5\%, whereas most of the Type A sensors have occupancies well below 1\%.
\begin{figure}[b]
\centering
\includegraphics[width=0.49\linewidth]{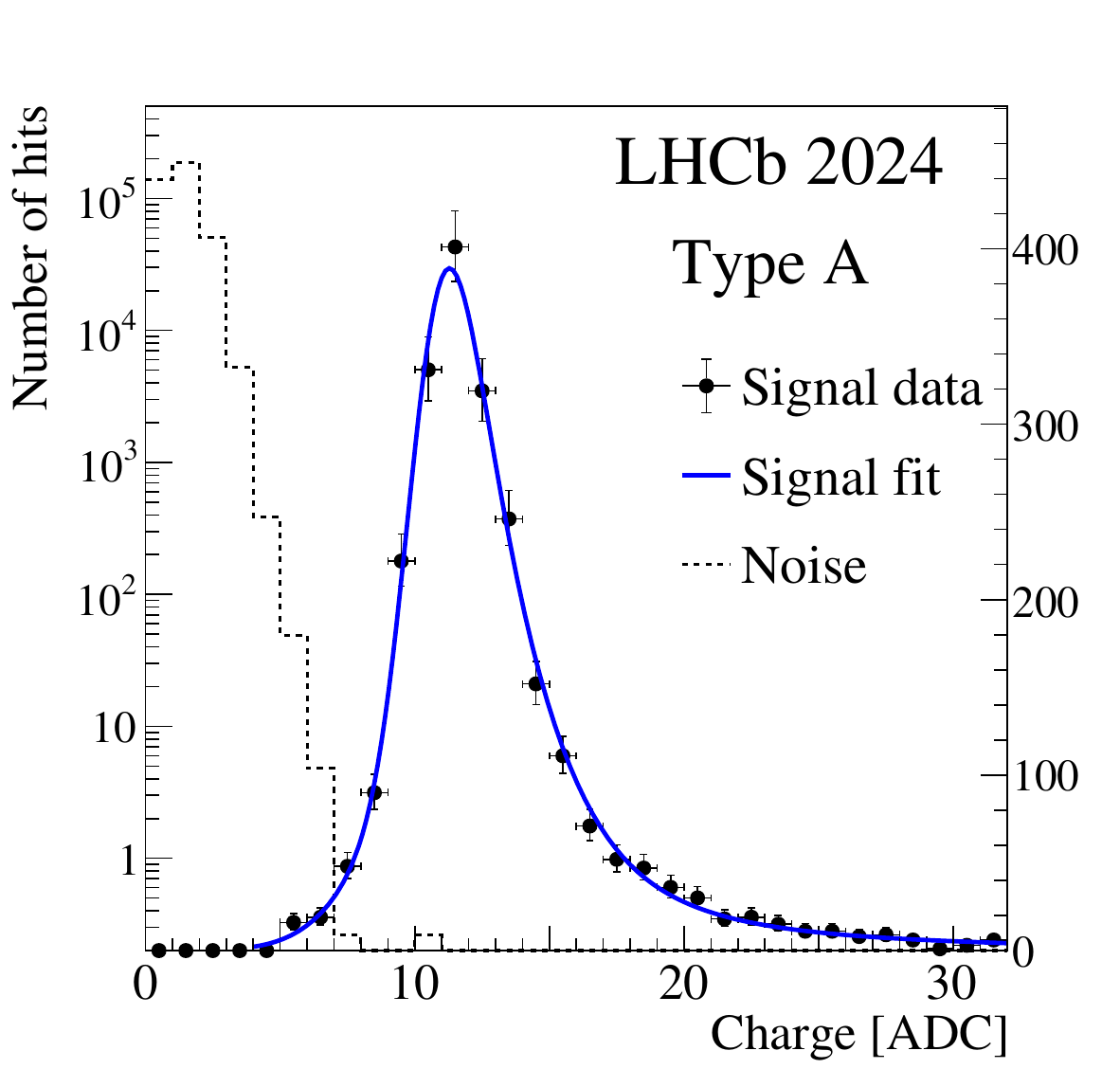}
\includegraphics[width=0.49\linewidth]{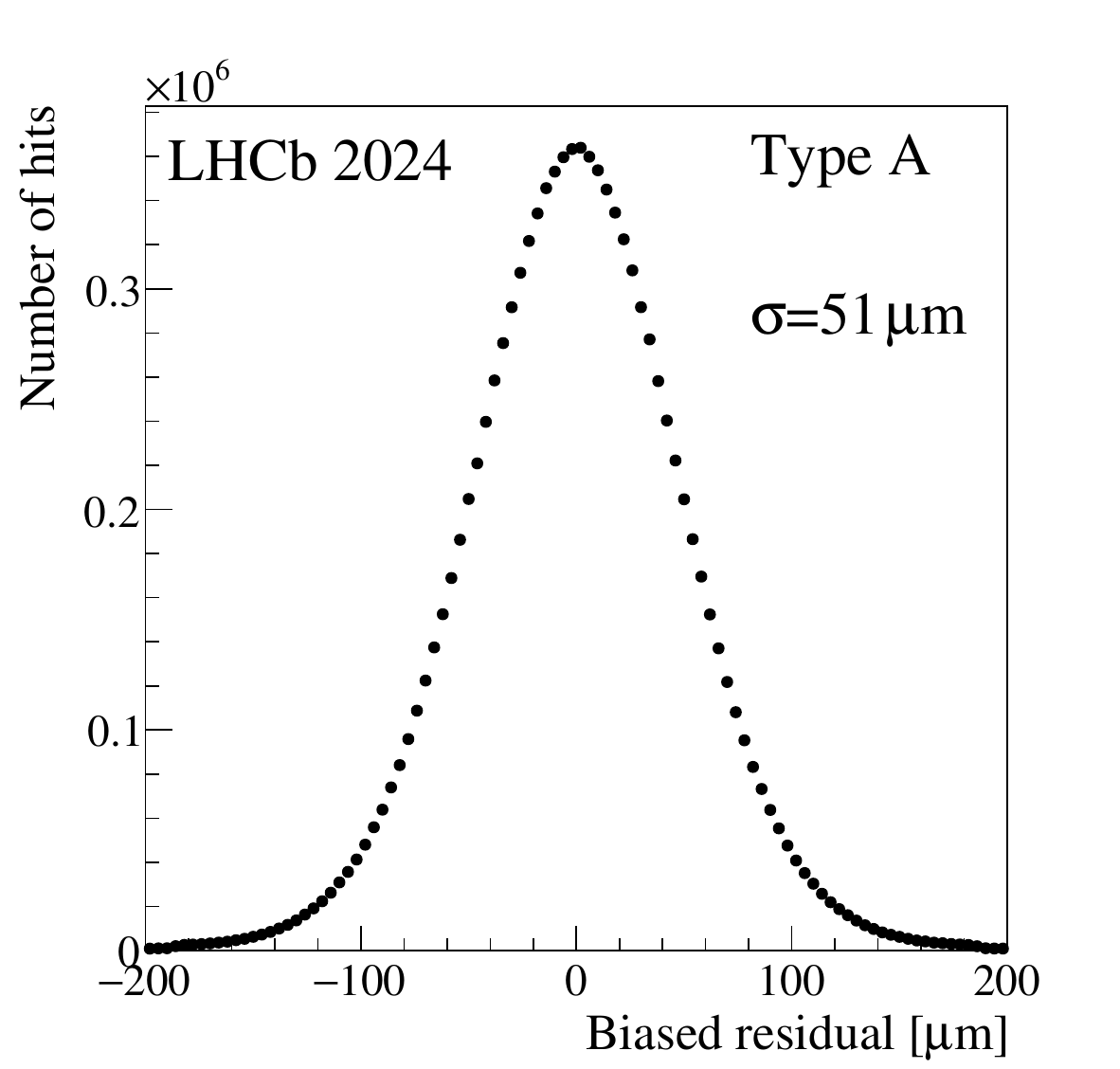}
\caption{
(Left) Distribution of the collected charge for hits on tracks passing through one ASIC in a Type A sensor fitted with a Landau distribution, superimposed with the expected noise distribution from non-zero-suppressed data. 
(Right) Biased residual distribution for all Type A sensors.}
\label{fig:s2bres}
\end{figure}

A good signal-to-noise ratio was achieved, reaching 
11--12 (14--18) for the Types A\&B (C\&D) sensors. Figure~\ref{fig:s2bres} (left) shows the collected charge on hits associated with a track for a typical Type A sensor (1 ASIC in the sensor), where the signal threshold in the ASIC is set to require more than 4 ADC counts. A fit with a Landau distribution convolved with a Gaussian function gives a peak charge of about 11 ADC counts. 
The magnitude of the expected noise, based upon a separate data sample collected without zero suppression, is superimposed.
The noise per channel amounts to about 0.9 ADC counts, after subtraction of the common-mode noise. A typical threshold of 4 ADC counts therefore results in high efficiency and low noise rate.
The biased residual distribution for Type A sensors gives a resolution of about 50\mum,  see Fig.~\ref{fig:s2bres} (right), which is close to the value expected from simulation.

\begin{figure}[!t]
\centering
\includegraphics[width=0.42\textwidth]{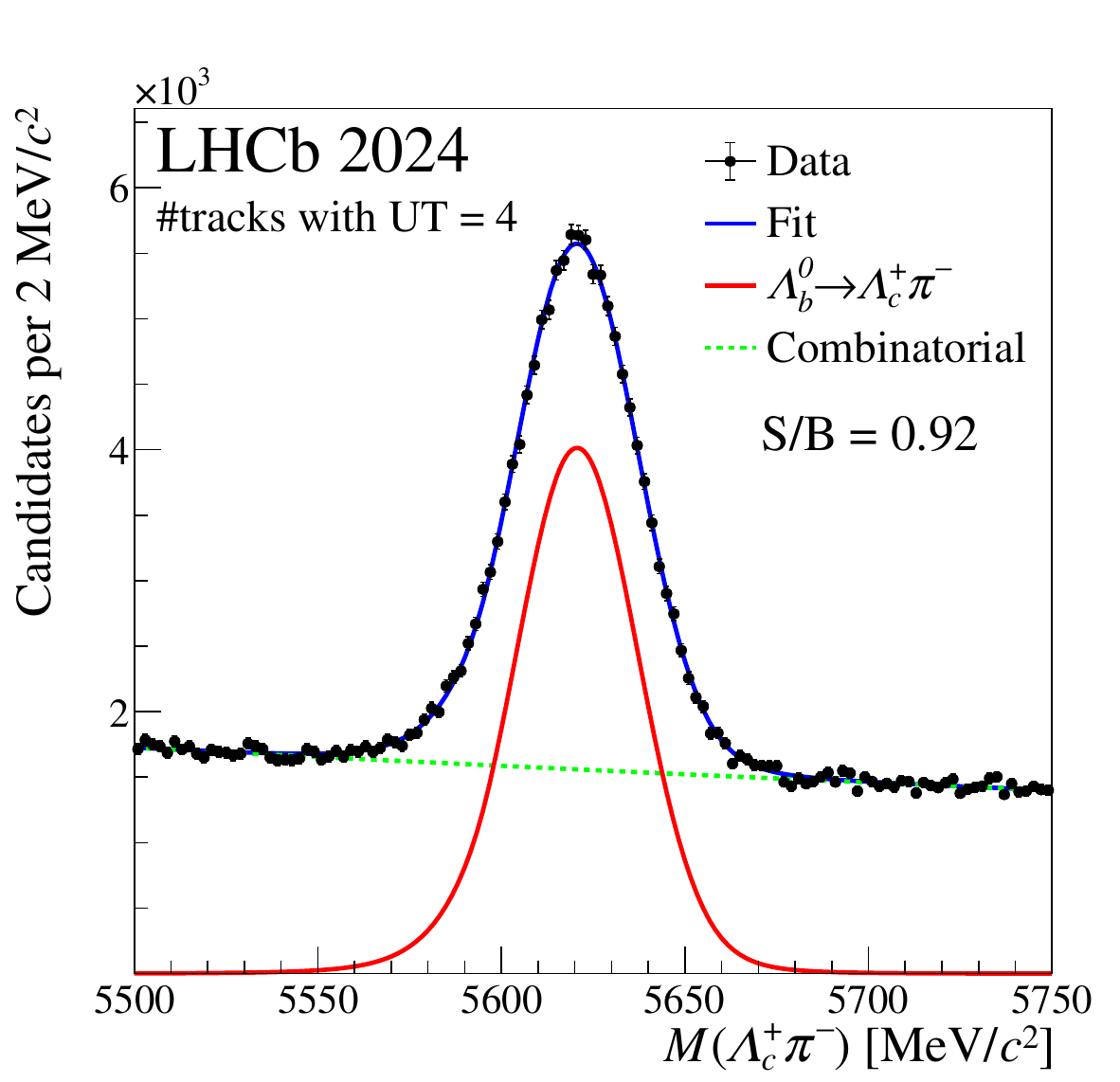}
\includegraphics[width=0.42\textwidth]{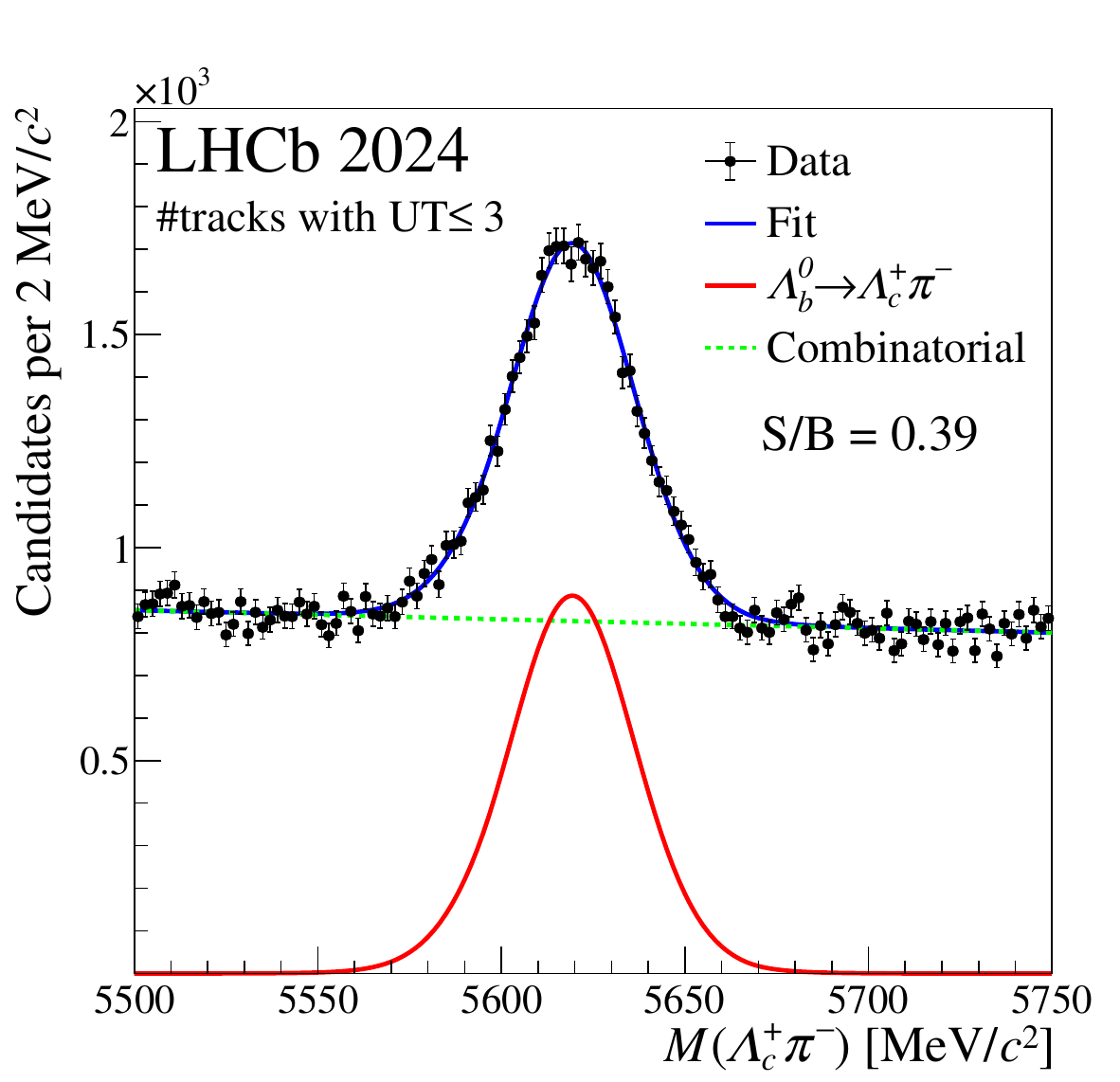}
\caption{
Invariant-mass spectra of $\Lb\to\Lc\pim$ candidates, with $\Lc\to p\Km\pip$, where (left) all four long tracks have UT hits, and (right) at least one long track does not have UT hits. The signal-over-background ratio S/B is calculated over the mass range within 60\mevcc of the \Lb mass.}
\label{fig:Lb2LcPi}
\end{figure}

Due to the large distance between the VELO and the SciFi stations, 
and the large number of tracks produced in the forward region, the pattern recognition may combine the wrong VELO and SciFi track segments in forming a so-called long track. 
Hits from the UT are added to the long track if at least 3 UT layers have hits compatible with the track. 
Because of the low occupancy in the UT detector, misreconstructed tracks will frequently fail to have 3 such hits, and therefore no UT hits are added. 
The requirement of UT hits thus 
suppresses backgrounds from misreconstructed tracks, as is seen from the signal-over-background ratio for $\Lb\to\Lc\pim$ decays, where the  \Lc baryon decays
to $p\Km\pip$. Figure~\ref{fig:Lb2LcPi} shows $\Lb$ signal candidates when all four final state particles have UT hits assigned, and at least one final-state particle does not have UT hits. 
The signal-over-background ratio is more than a factor of two higher when all four tracks have UT hits, compared to three or fewer of the tracks having UT hits, showing the importance and discriminating power of the UT. 

\subsection{Scintillating-fiber tracker}

The SciFi tracker reconstructs the trajectories of charged particles downstream of the dipole magnet
and provides precise momentum measurements. For full track reconstruction, the SciFi 
information is combined with information from the UT and the VELO. The detector 
consists of three stations, each containing four layers arranged in an $x-u-v-x$ 
geometry, where the $u$ and $v$ layers are tilted by $\pm$ 5$^{\circ}$ relative to the vertical. These stereo layers play a crucial role in 
determining the $y$-position of hits. 
The layers in the first two stations consist of 10 modules, whereas the layers in the
third station consist of 12 modules, covering an area of $6\times 5\,{\rm m^2}$. 
Each module is made up of 
$2\times 4$ fiber mats, with four 128-channel SiPMs positioned 
at one end of each mat for signal readout. 
A fiber mat consists of six layers of scintillating fibers, each with a diameter of 250\mum, and light is reflected by a mirror glued to the other end of the fiber mat. 

\begin{figure}[!t]
  \begin{center}
    \includegraphics[scale=1.0]{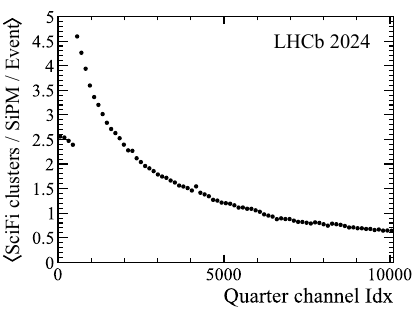}
    \includegraphics[scale=0.41]{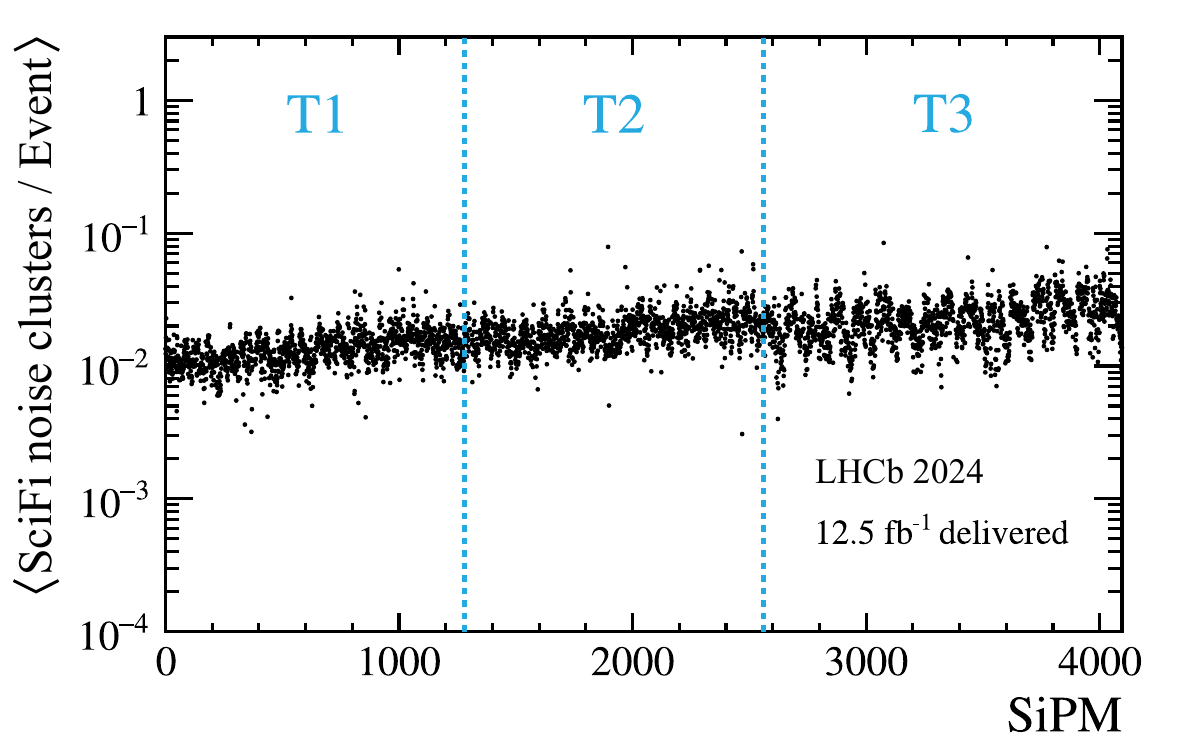}
  \end{center}
  \caption{
    (Left) Average number of clusters per SiPM per event in one half of the SciFi as a function of the SiPM channel, which follows the $x$ coordinate.
    One SiPM contains 128 readout channels. 
    The number of clusters in the first channels is lower because the fiber mats are shorter to accomodate the beampipe.
    (Right) Noise rate across the entire SciFi detector as a function of the SiPM number,
    which follows the $z$ coordinate. The radiation dose received corresponds to a delivered luminosity of 12.5 \invfb.
    }
  \label{fig:scifi_occ}
\end{figure}

The number of clusters per SiPM per event decreases exponentially from 4.6 to 0.6 as the distance from the beam increases.
The noise level increases slightly closer to the calorimeter due to enhanced radiation from backsplash from the calorimeter, as shown in Fig.~\ref{fig:scifi_occ}.

\begin{figure}[b]
  \begin{center}
    \includegraphics[width=0.49\linewidth]{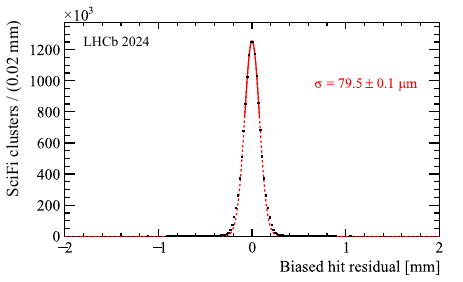}
    \includegraphics[width=0.45\linewidth]{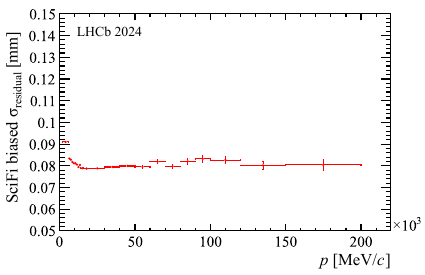}
  \end{center}
  \caption{
    (Left) Biased hit residual distribution and (right) dependence of its width as a function of track momentum. The core of the biased hit residual distribution (within $\pm 1\sigma$) is fitted with a Gaussian function and the result is indicated in the figure.}
  \label{fig:SciFi_hit_resolution}
\end{figure}
The SciFi biased hit residual is determined using high-quality tracks reconstructed from  
2024 data with a well-calibrated alignment. 
The tracks used for the residual determination are required to have a momentum $p> 10\gevc$, a transverse momentum $\pt> 400\mevc$, 12 SciFi hits, and a \chisqndf of the track fit smaller than 2. 
The biased hit residual 
is shown in Fig.~\ref{fig:SciFi_hit_resolution}, where a Gaussian function is used to fit the distribution. 
To study the dependence of the biased hit residual on the track momentum, the dataset is divided into momentum intervals, and in each one the biased hit residual is calculated, shown in Fig.~\ref{fig:SciFi_hit_resolution} (right).

\begin{figure}[!t]
  \centering
    \includegraphics[scale=0.25]{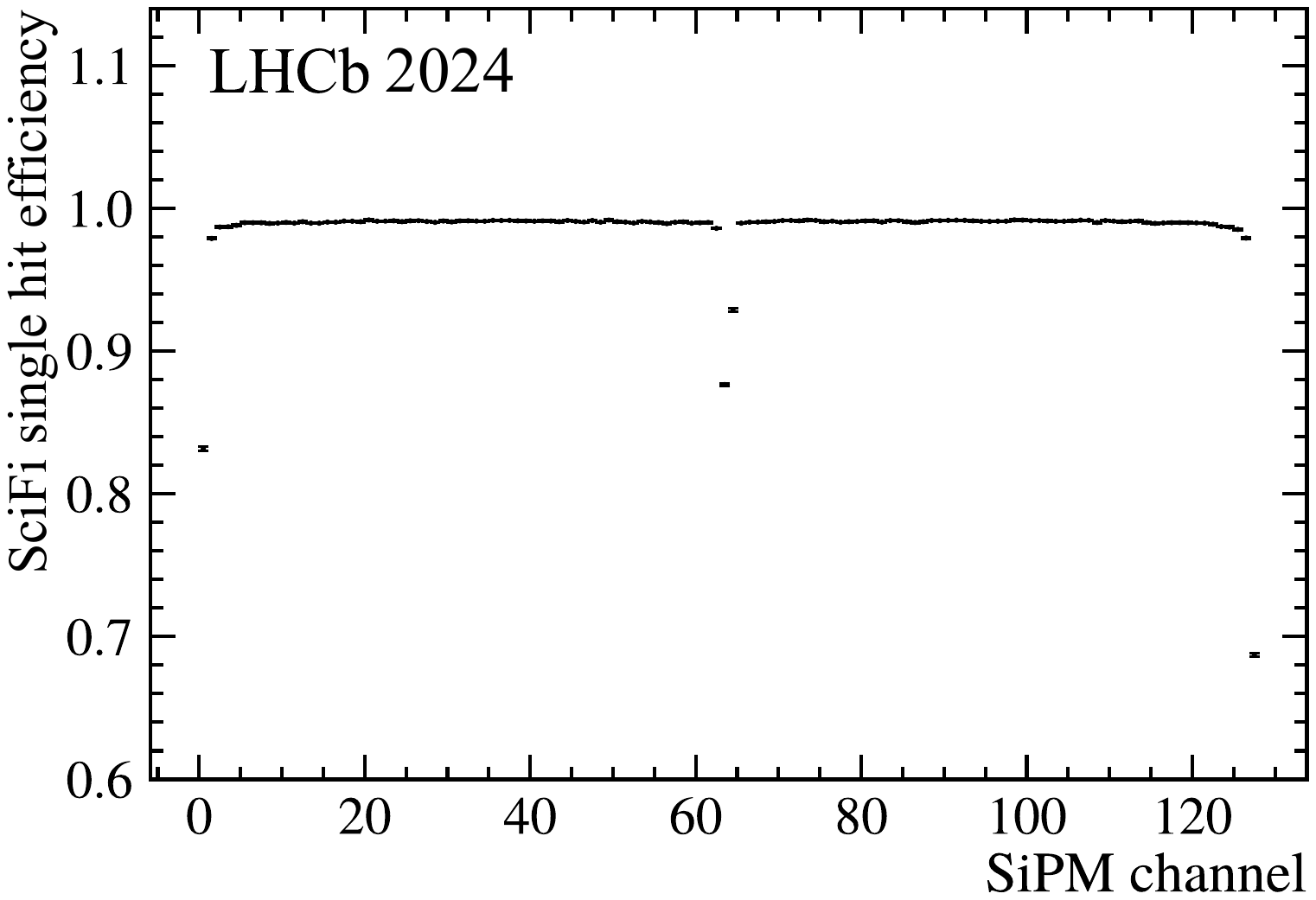}
    \includegraphics[scale=0.25]{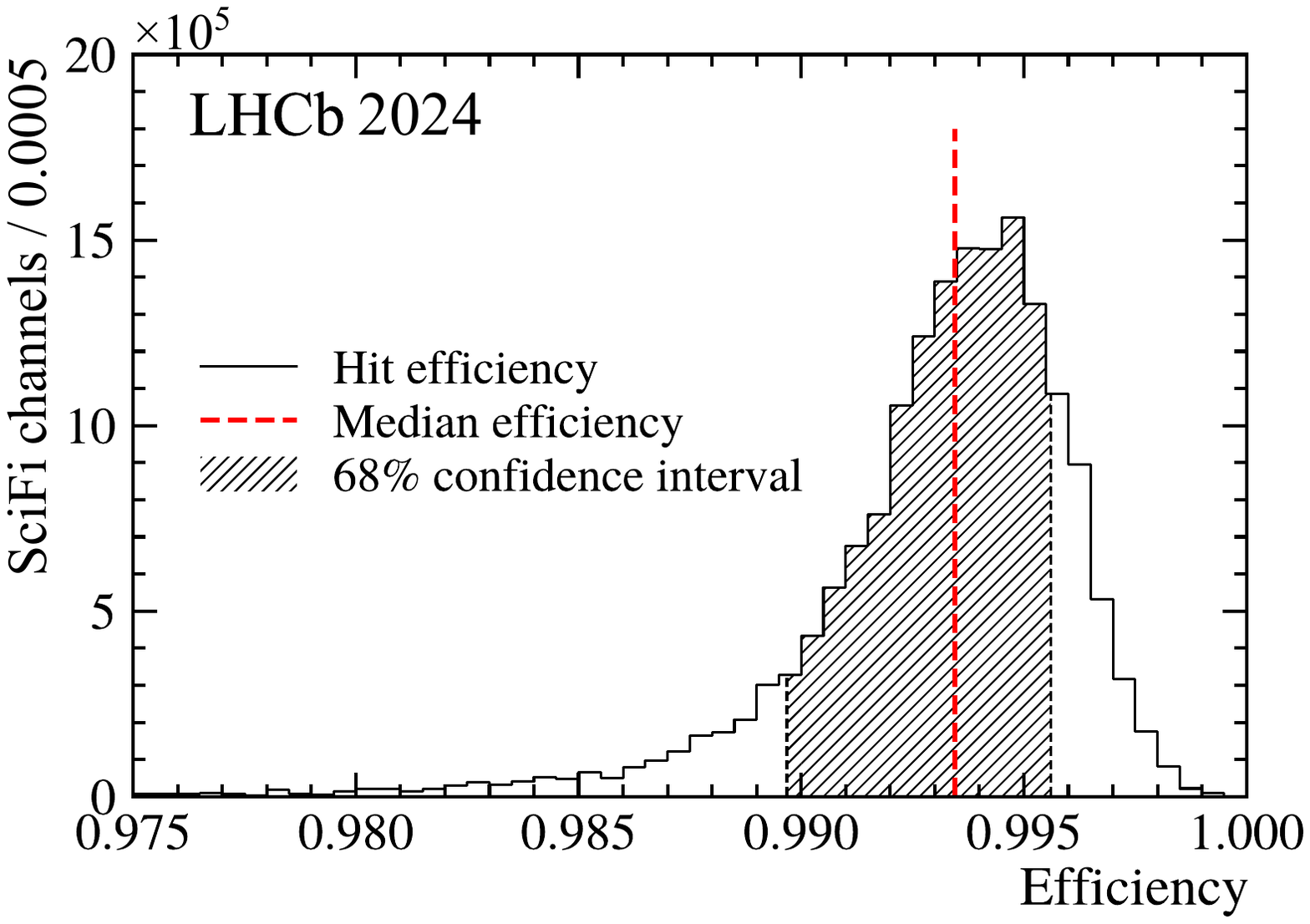}
  \caption{ 
  (Left) Average hit detection efficiency of all SiPMs in the layer under study as a function of the channel within the SiPM. The reduced efficiency in the middle and edges is due to the gap between neighbouring silicon dies. 
    (Right) Overall unbiased hit efficiency for the modules closest to the beam, taken from Ref.~\cite{LHCb-DP-2026-004}.
    }
  \label{fig:SciFi_hit_efficiency}
\end{figure}

The hit detection efficiency is defined as the ratio of the number of observed hits in a specific region of the SciFi to the number of hits as expected from extrapolated tracks. 
The average hit efficiency across SiPMs is shown in
Fig.~\ref{fig:SciFi_hit_efficiency} (left), where the data is averaged over all SiPMs in 
a single layer.
The overall unbiased hit efficiency is shown in Fig.~\ref{fig:SciFi_hit_efficiency} (right). 
The measurement considers only long tracks passing through the modules closest to the beam, with track positions at least two channels away from the SiPM sensor edges.
Tracks are required to have $p > 10\gevc$, $\pt > 400\mevc$, 
11 SciFi hits and the 4 hits in the UT detector.
The efficiency is defined as the 
probability of finding a cluster within 2.5\mm of the interpolated track position on 
the layer under study.
For channels in these modules away from the SiPM edges, the median hit efficiency is measured to be $(99.3^{\:+\:0.3}_{\:-\:0.4})\%$.

\section{Particle identification}\label{sec:pid}

The LHCb experiment uses multiple subsystems for PID. 
Charged-hadron identification is performed with the Ring Imaging Cherenkov~(RICH)  system, the calorimeters 
identify electrons, photons and neutral hadrons, while muons are identified in the 
muon system.

\subsection{RICH system} 

Hadron identification is performed with two 
detectors, \richone  and \richtwo~\cite{LHCb-DP-2026-005}. 
The former is located downstream of the VELO, covers the full \lhcb acceptance and uses C$_{4}$F$_{10}$ as radiator. The latter is located downstream of the 
SciFi detector, covers the inner half of the acceptance and uses CF$_{4}$ as radiator. 
The use of two distinct radiators in two detectors enables hadron PID across a momentum range of 2 to 100\gevc.
In both detectors, spherical mirrors focus the Cherenkov light to a ring, while planar mirrors allow the positioning of the photon detectors outside the 300\mrad acceptance. 
For Upgrade I, the hybrid photon detectors of the RICH system were replaced with multianode photomultiplier tubes (MaPMTs), and the photon detector planes and associated optics were redesigned to accommodate the increased particle multiplicities at higher luminosities. In particular, the optical system of RICH1 was modified to reduce the photon occupancy. The front-end and readout electronics were also upgraded to enable data acquisition at the LHC bunch-crossing frequency of 40 MHz.
Two types of MaPMTs, with pixel sizes of $2.9\times 2.9\,{\rm mm^2}$ and 
$6\times 6 \,{\rm mm^2}$, coupled to a radiation-hard custom ASIC and FPGA-based front-end electronics, detect the Cherenkov photons. The front-end electronics are capable of digitising and transmitting data from every LHC collision. The information from the RICH detectors is processed during the HLT2 reconstruction with a log-likelihood method that uses the full event to assign mass hypotheses to all charged particles that create Cherenkov rings. Alignment and calibration take place automatically before the start of the HLT2 processing, producing offline-quality results for HLT2.

\begin{figure}[t]
  \begin{center}
    \includegraphics[width=0.49\linewidth]{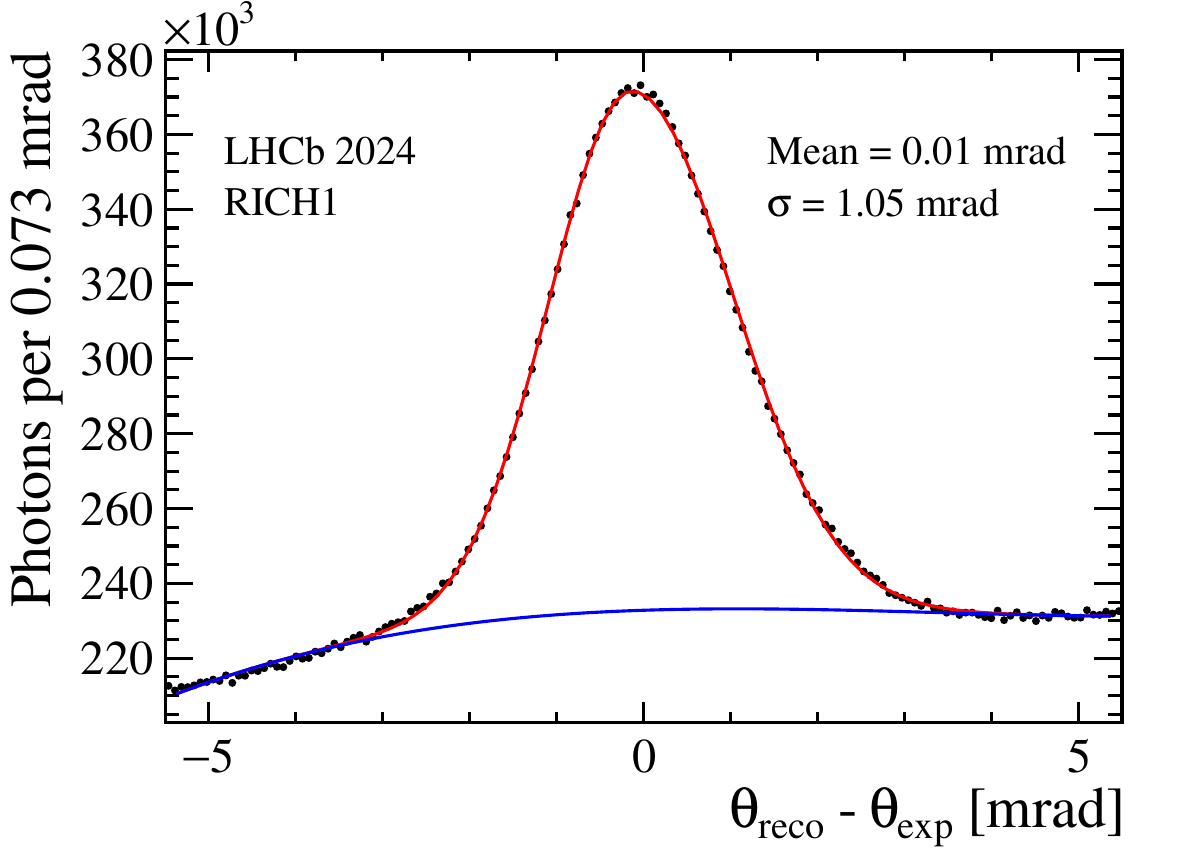}
    \includegraphics[width=0.49\linewidth]{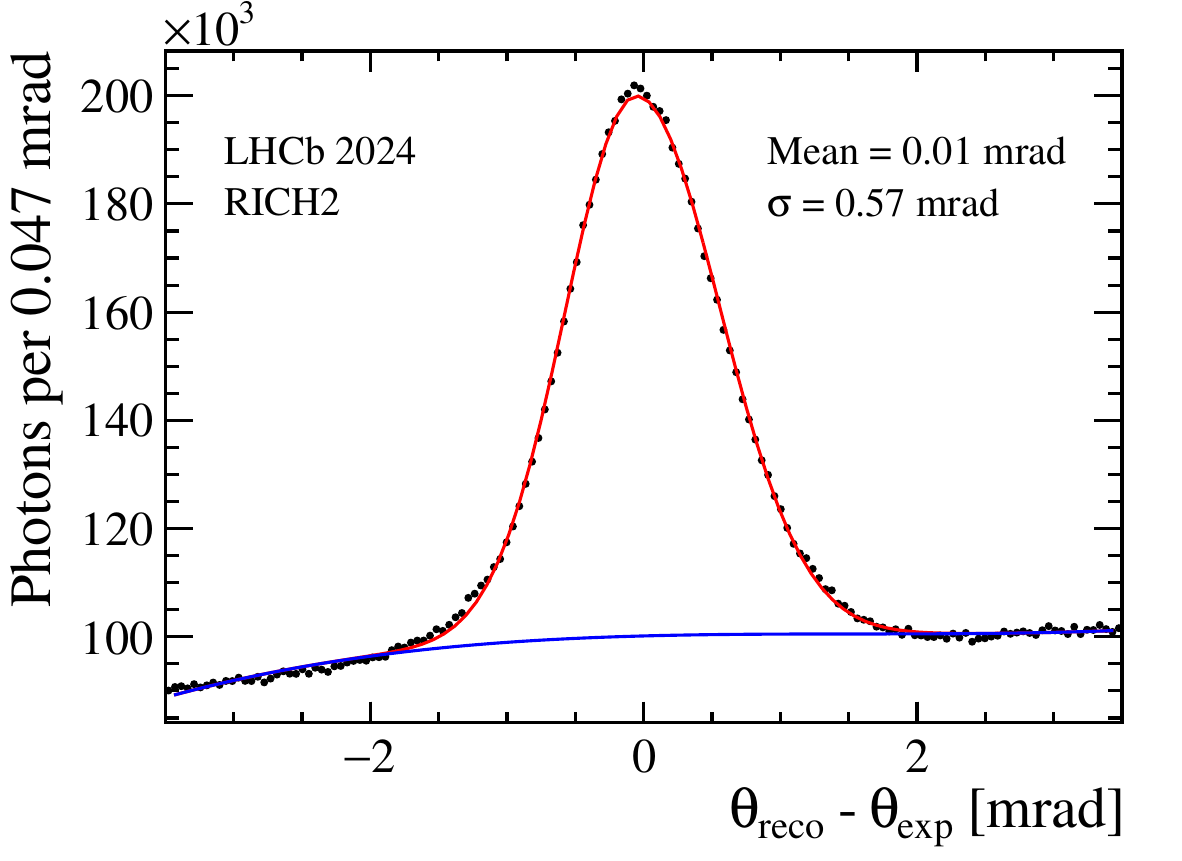}
  \end{center}
  \caption{
  Single-photon Cherenkov angle resolution for (left) \richone and (right) \richtwo. 
    The expected Cherenkov angle is obtained assuming the correct particle hypothesis using a sample of $D^{*+} \rightarrow D^{0} \pi^{+}$ (with $D^{0}\to K^{-} \pi^{+}$)  and 
$\Lz \rightarrow p \pi^{-}$ decays.}
  \label{fig:RICHres}
\end{figure}

The key performance indicator of a RICH detector is the accuracy of the reconstructed Cherenkov angle. Figure~\ref{fig:RICHres} shows the Cherenkov angle resolution for the two RICH detectors, with \richtwo requiring better resolution to identify high-momentum particles. 
This is partially achieved by the significantly longer photon path, which allows more accurate angle reconstruction for the same detector pixel size as \richone.

\begin{figure}[t]
  \begin{center}
    \includegraphics[width=0.49\linewidth]{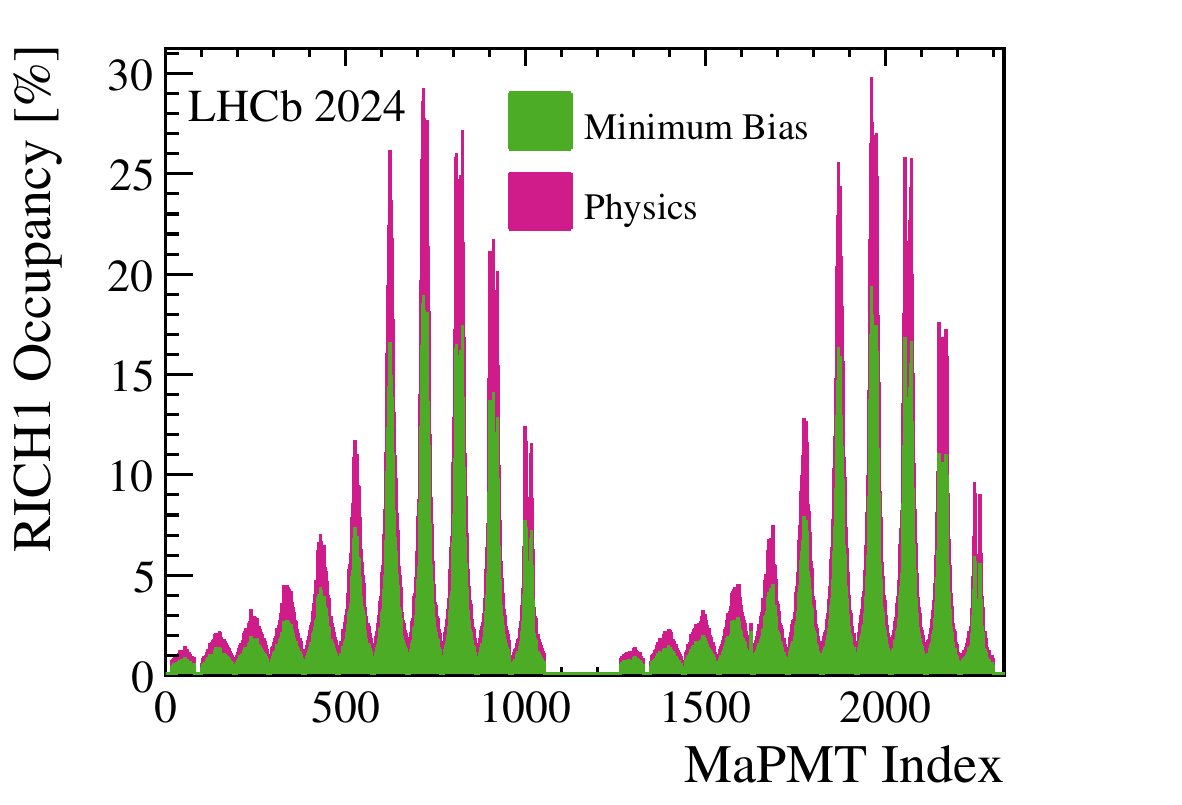} 
    \includegraphics[width=0.49\linewidth]{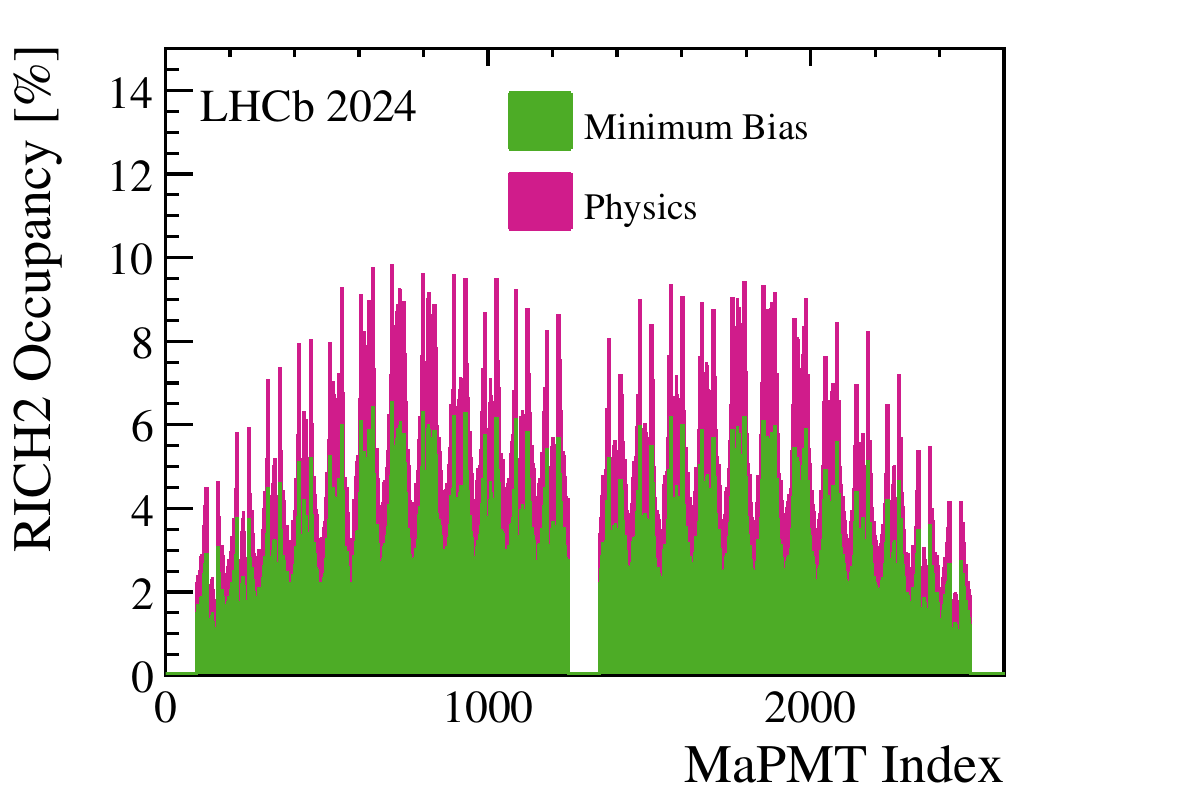}
  \end{center}
  \caption{ 
    Average occupancy per MaPMT (64 channels) per event for (left) \richone and (right) \richtwo. A few MaPMTs in the central region of \richone reach occupancy of 30\% for physics triggered events,
    and just below 20\% for randomly selected events (``minimum bias'').    
    There is less variation in occupancy in \richtwo as the low-occupancy outer areas have larger pixels. The MaPMT numbering scheme runs along a column, with the middle columns having the highest occupancy. The left and right halves for each detector correspond to opposite sides of the beam. 
    Figure taken from Ref.~\cite{LHCb-DP-2026-005}. }
  \label{fig:RICH_occupancy}
\end{figure}

The Cherenkov photon occupancy varies significantly over the detector planes, creating
a challenge for pattern recognition and for the data bandwidth division. It requires careful balancing of the data links to ensure a uniform distribution of data rates across the backend Tell40 cards.
The variation in occupancy across different MaPMTs is shown in Fig.~\ref{fig:RICH_occupancy}. 
In \richtwo, the variation in occupancy is smaller as the low-occupancy areas have MaPMTs with larger pixels.

\begin{figure}[t]
  \begin{center}
    \includegraphics[width=0.49\linewidth]{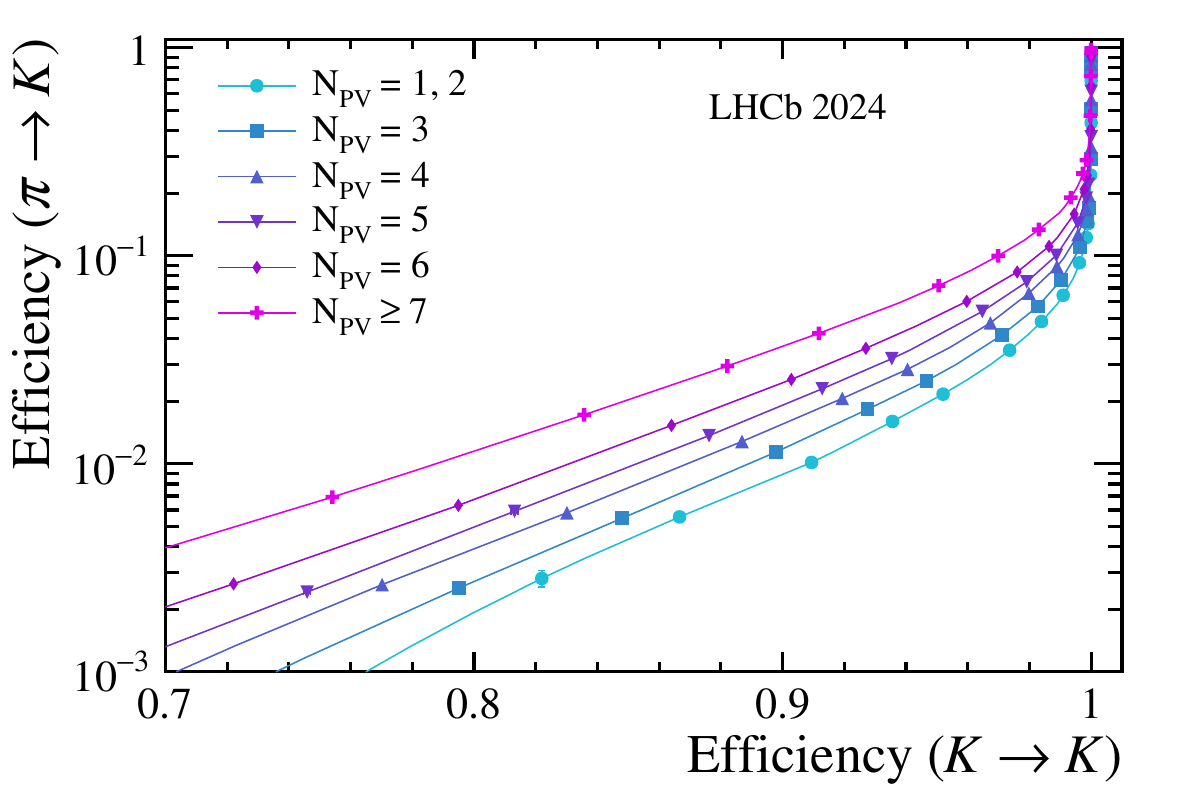}
    \includegraphics[width=0.49\linewidth]{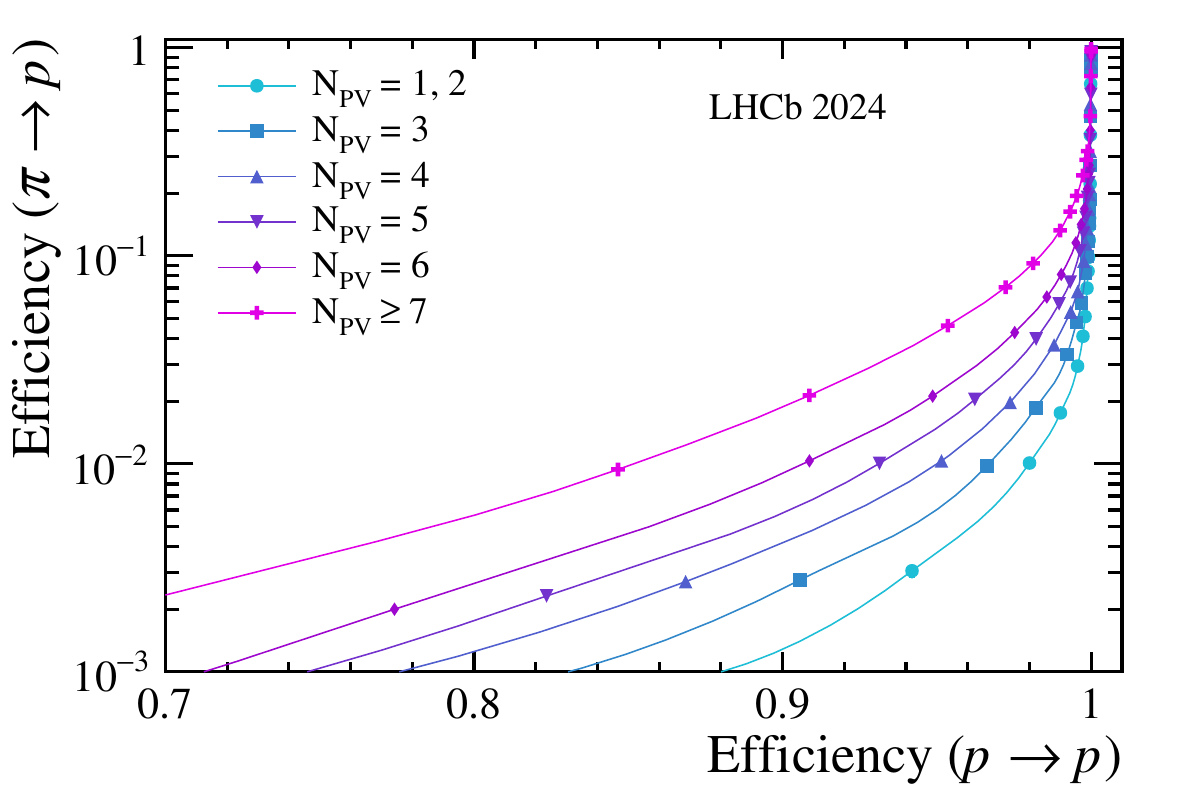}
    \vspace*{-0.5cm}
  \end{center}
  \caption{
    RICH PID performance showing (left) the identification efficiency of kaons and the misidentification probability of pions as kaons, and (right) the identification efficiency of protons and the misidentification probability of pions as protons. Points on the same curve correspond to a different selection criterion in the log-likelihood method and different curves correspond to different number of PVs in the event. Figure adapted from Ref.~\cite{LHCb-DP-2026-005}.  }
  \label{fig:RICHperf}
\end{figure}

The PID performance of the RICH system is evaluated using data where the particle is identified without the RICH information, exploiting decays with particular signatures identified by the tracking system such as the 
$D^{*+} \rightarrow D^{0} \pi^{+}$ 
(with $D^{0}\to K^{-} \pi^{+}$) and 
$\Lz \rightarrow p \pi^{-}$ decays. The results can be seen in 
Fig.~\ref{fig:RICHperf}, where efficiency curves are shown for different number of 
PVs in the event. As expected, the ability of the detectors to identify particles 
decreases with more vertices as events with more particles are more complex. At 
nominal luminosity, the performance of the RICH detectors is similar to the 
performance in Runs~1--2~\cite{Calabrese_2022}, even though the instantaneous 
luminosity has increased by a factor of five.

\subsection{Calorimeters}\label{sec:calo}
The scintillating pad detector (SPD) and preshower detector (PS) were removed from the calorimeter system for Upgrade I, while the electromagnetic (ECAL) and hadronic (HCAL) calorimeters were retained. 
The photomultiplier tube gains were reduced to limit ageing effects under the higher luminosity conditions, and the front-end electronics were redesigned to compensate for the reduced gains while maintaining the detector performance. 
While the primary purpose of the HCAL was to provide high transverse energy clusters for the hardware trigger in Runs~1--2, its information is used in Run~3 for particle identification and jet reconstruction.
Photons and electrons are identified and reconstructed in the ECAL, which is a shashlik-type calorimeter with scintillator and 
lead absorber~\cite{LHCb-TDR-002}. 
It consists of 6016 cells read out by PMTs. The ECAL 
is divided into three areas with different cell sizes depending on the distance
to the beam. The inner area, closest to the 
beamline, has cells of $4\times4\cm^2$, the middle area cells of $6\times 6\cm^2$
and the outer area of $12\times 12\cm^2$.
The ECAL response was tuned with the use of LED signals between each LHC fill, 
and a fine calibration, evaluated each three weeks, is based on an iterative fitting method
to the $\piz$ invariant mass from $\piz\to\gamma\gamma$ decays~\cite{Belyaev:2014zga,LHCb-DP-2020-001}. 
The PMTs high voltage was adjusted accordingly.
This ensures a good resolution of the ECAL detector 
compatible with the design value of $\sigma(E)/E = 10\%/\sqrt{E/\gev}$.
\begin{figure}[t]
  \begin{center}
    \includegraphics[width = 0.6\textwidth]{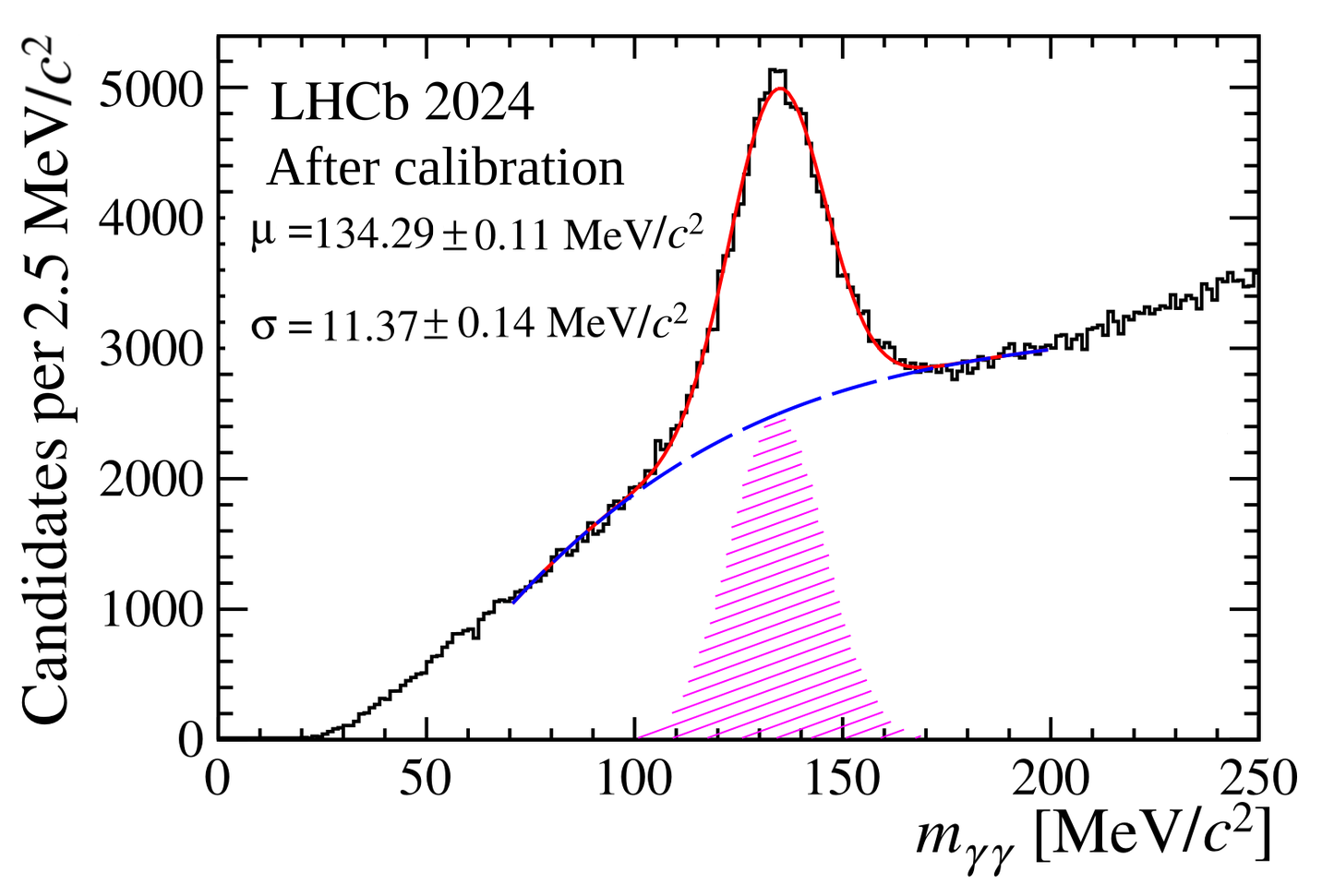}  
  \end{center}
  \vspace{-0.5cm}
  \caption{ 
  Invariant-mass distribution of $\piz\to\gamma\gamma$ candidates, taken from Ref.~\cite{LHCb-DP-2026-007}.}
  \label{fig:piz}
\end{figure} 
\begin{figure}[t]
  \centering
    \includegraphics[scale=0.65]{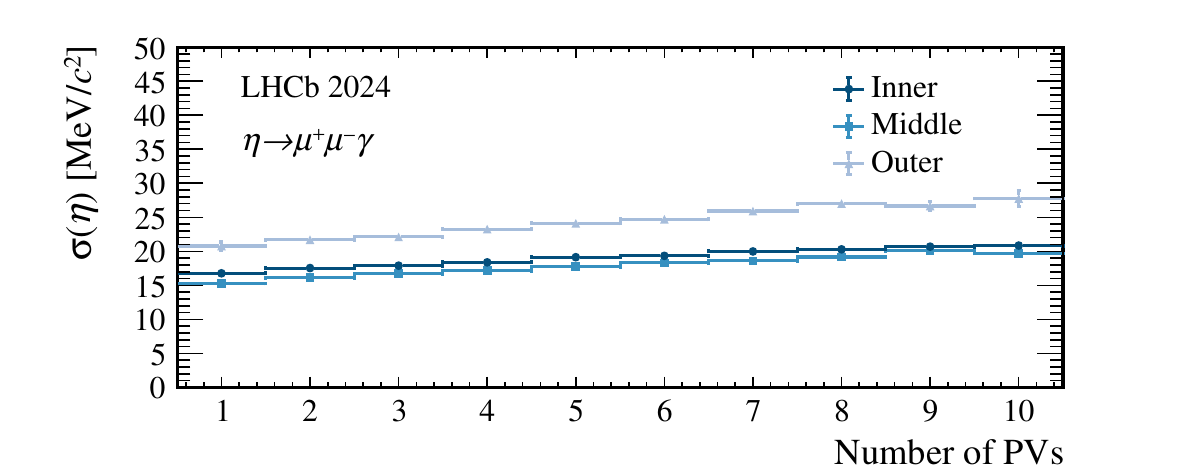}
    \includegraphics[scale=0.65]{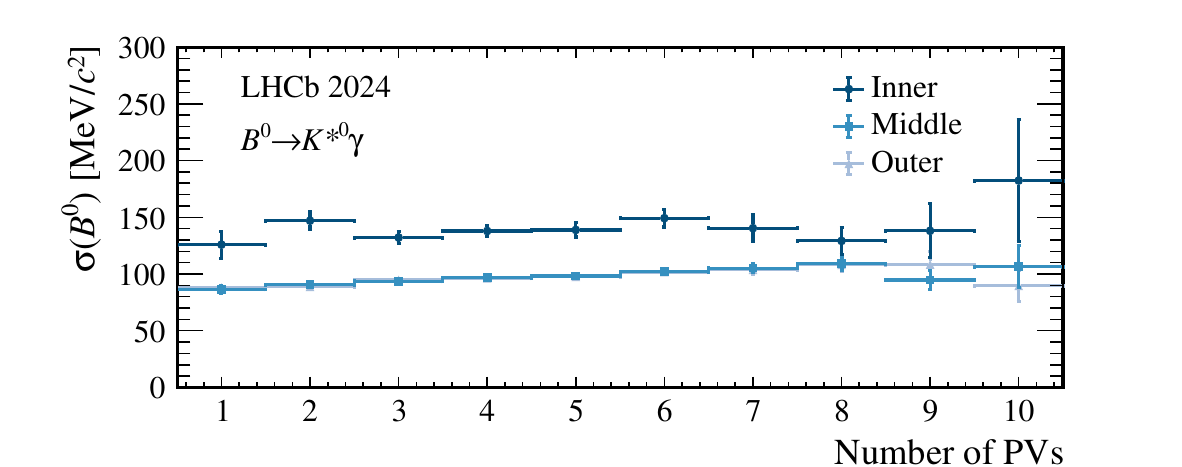}
  \caption{
  Resolution of the invariant-mass distribution of (top) $\eta\to\mup\mu^-\gamma$ and (bottom) $\Bz\to\Kstarz\gamma$ decays as a function of the number of PVs.}
  \label{fig:etaandkstargamma}
\end{figure}

After calibration, the ECAL performance for low-\pt photons is visible 
in the reconstruction of $\piz\to\gamma\gamma$ decays. Figure~\ref{fig:piz} shows the 
invariant-mass distribution of \piz candidates. 
The distribution is fitted with a Gaussian function for the signal component and a second-order polynomial for the background. 
The central value of the Gaussian function is equal to 
$134.29\pm0.11 \mevcc$ and the width equal to $11.37\pm0.14\mevcc$.

The presence of pile-up interactions affects the ECAL energy resolution due to overlap in the 
same cell of the energy deposits of particles coming from other interactions within 
the same bunch crossing. The energy resolution as a function of the number of PVs is shown in Fig.~\ref{fig:etaandkstargamma} for $\eta\to\mup\mu^- \gamma$ and $\Bz \to\Kstarz \gamma$ decays for different 
regions of the ECAL. It shows a deterioration of the energy resolution with increasing
pile-up due to the bias in the energy measurement.

The resolution depends on the ECAL region because the energy spectrum of the photon varies in the different regions. 
The spectra also differ between the $\eta\to\mup\mu^-\gamma$ and $\Bz\to\Kstarz\gamma$ decay modes. 
The higher photon energy in the inner region for $\Bz\to\Kstarz\gamma$ decays, and in the outer region for $\eta\to\mup\mu^-\gamma$ decays accounts for the poorer resolution.

The calorimeter system plays a crucial role in particle identification by providing electron identification and discrimination between electrons, photons and hadrons through measurements of electromagnetic and hadronic energy deposits, complementing the information from the tracking and RICH detectors. The electron identification efficiency and the pion-to-electron misidentification probability are further discussed in Sec.~\ref{sec:reco}.

\subsection{Muon system}
The real-time identification of muons is fundamental for the success of the LHCb physics programme. Muons are identified by the muon system~\cite{LHCb-DP-2025-007},  located behind the calorimeter and made of four rectangular stations (named M2, M3, M4 and M5) with projective geometry, placed along the beam line, as in Fig.~\ref{fig:LHCb}. 
As part of the Upgrade I, the first muon station (M1) was removed, as it was no longer required for the upgraded trigger system. 
Each station is equipped with four-gap multiwire proportional chambers operating with an Ar:CO$_2$:CF$_4$ gas mixture with 38:57:5 volume proportions. The stations are interleaved with $80\cm$-thick iron absorbers for a total thickness of 20 nuclear interaction lengths to filter penetrating tracks. The inner and outer angular acceptance of the muon system spans from $20\, (16)$\mrad to $306\, (258)$\mrad in the bending (non-bending) plane, matching the acceptance of the tracking system.
The stations are segmented into four regions (named R1 to R4) of decreasing readout granularity from the beam to ensure smooth occupancy and to ensure that the spatial resolution, determined by the size of the readout pads, approximately matches the average multiple scattering deviation experienced by muons traversing the iron absorbers. 
For Upgrade~I, extra shielding elements were installed around the beam pipe section downstream of the calorimeters. In addition, the readout granularities of the regions 
R2, R3, R4 in station M2 and R4 in station M5 were increased to reduce the dead-time-induced inefficiency expected at high luminosity~\cite{Anderlini_2016}. The readout electronics was also  upgraded, to collect data at the full \textit{pp} collision rate~\cite{LHCb-DP-2022-002}.

The hit detection efficiency is measured for each station and region of the detector using a data sample of $\jpsi\to \mu^+\mu^-$ decays in which one track is reconstructed without using information from the muon system. The hit efficiency is found to exceed the nominal value of 99\% in each region of the detector~\cite{LHCb-DP-2025-007}.

\begin{figure}[t]
\begin{center}
\includegraphics[width=0.38\textwidth]{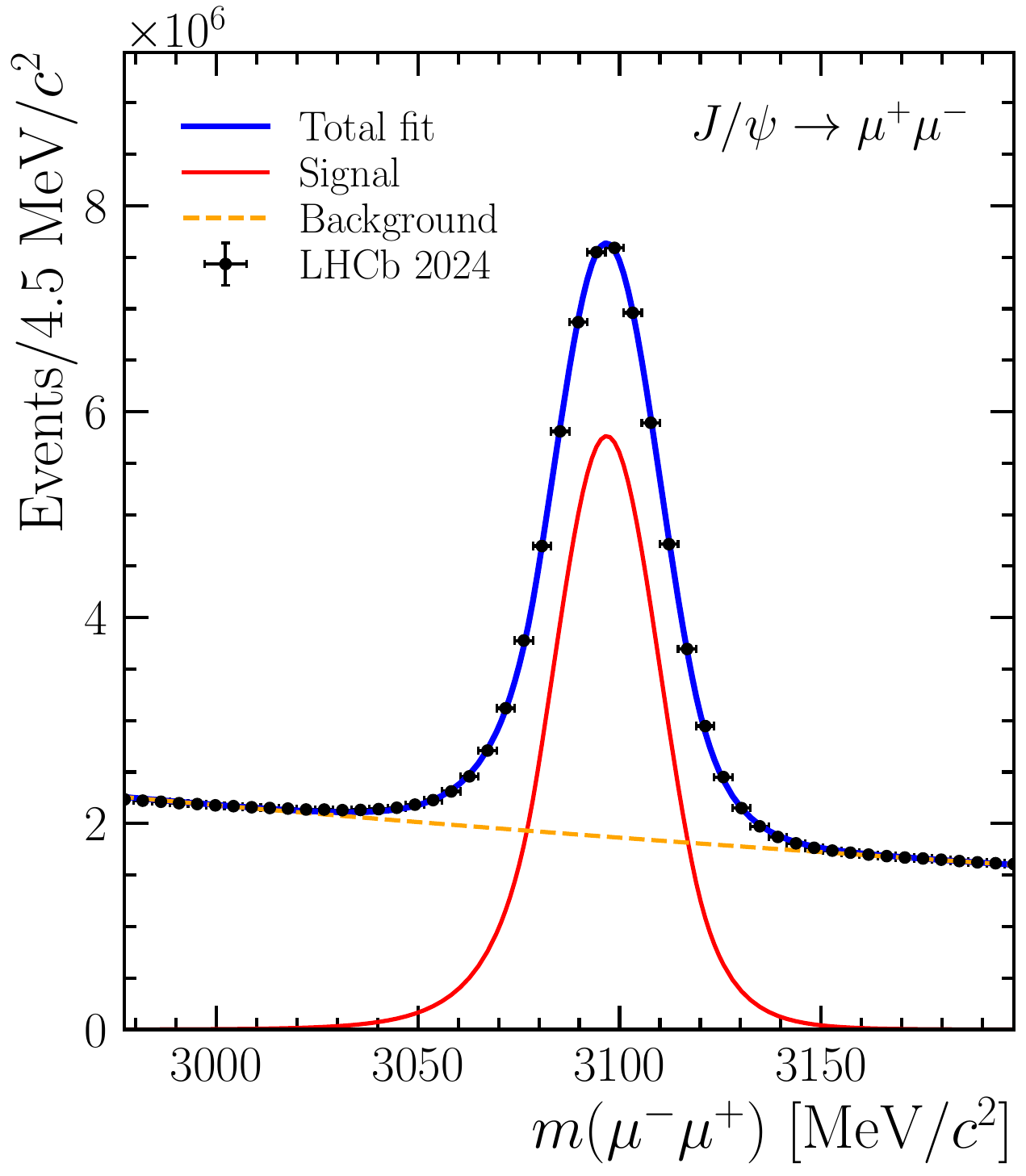}
\includegraphics[width=0.39\textwidth]{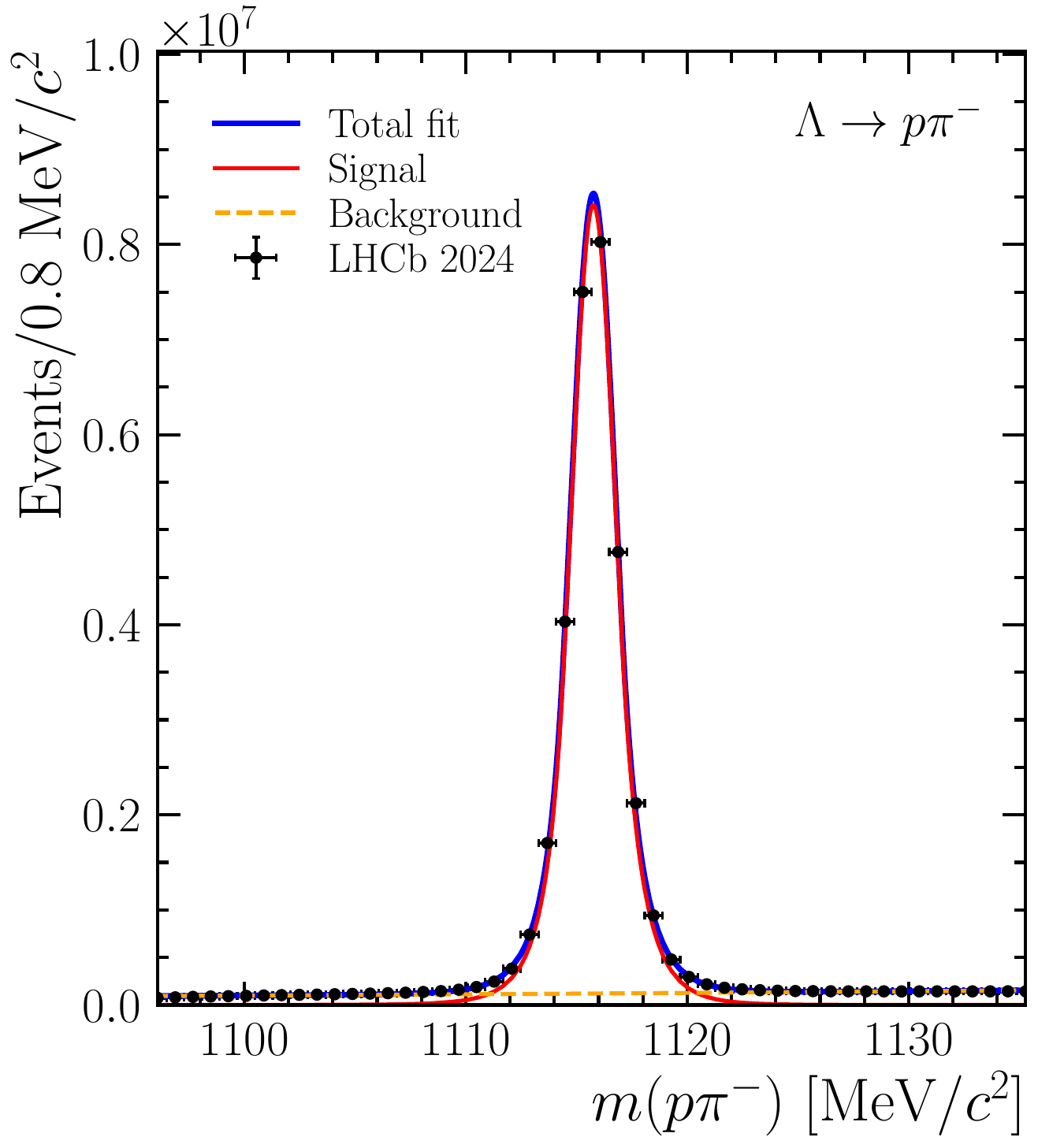}
\end{center}
\caption{
Invariant-mass distributions and fit functions for (left) the detached $\jpsi \to \mu^+\mu^-$ and (right) $\Lz \to p\pi^-$ samples. The size of these calibration samples correspond to an integrated luminosity of 1.2\invfb,
taken from Ref.~\cite{LHCb-DP-2025-007}.}
\label{fig:mass}
\end{figure}

The muon identification in both HLT1 and HLT2 trigger levels is performed with a loose selection called \texttt{IsMuon}~\cite{Lanfranchi:1202759} or with a $\chisq_{\rm corr}$ selection~\cite{Anderlini:2020ucv} for those trigger selections that need a tighter background rejection. 
The $\chi^2_{\rm corr}$ variable is converted into a likelihood value and added to the likelihood values provided by the calorimeters and RICH detectors to build the global variable named PID$_{\mu}$.

\begin{figure}[t]
\begin{center}
\includegraphics[width=0.5\textwidth]{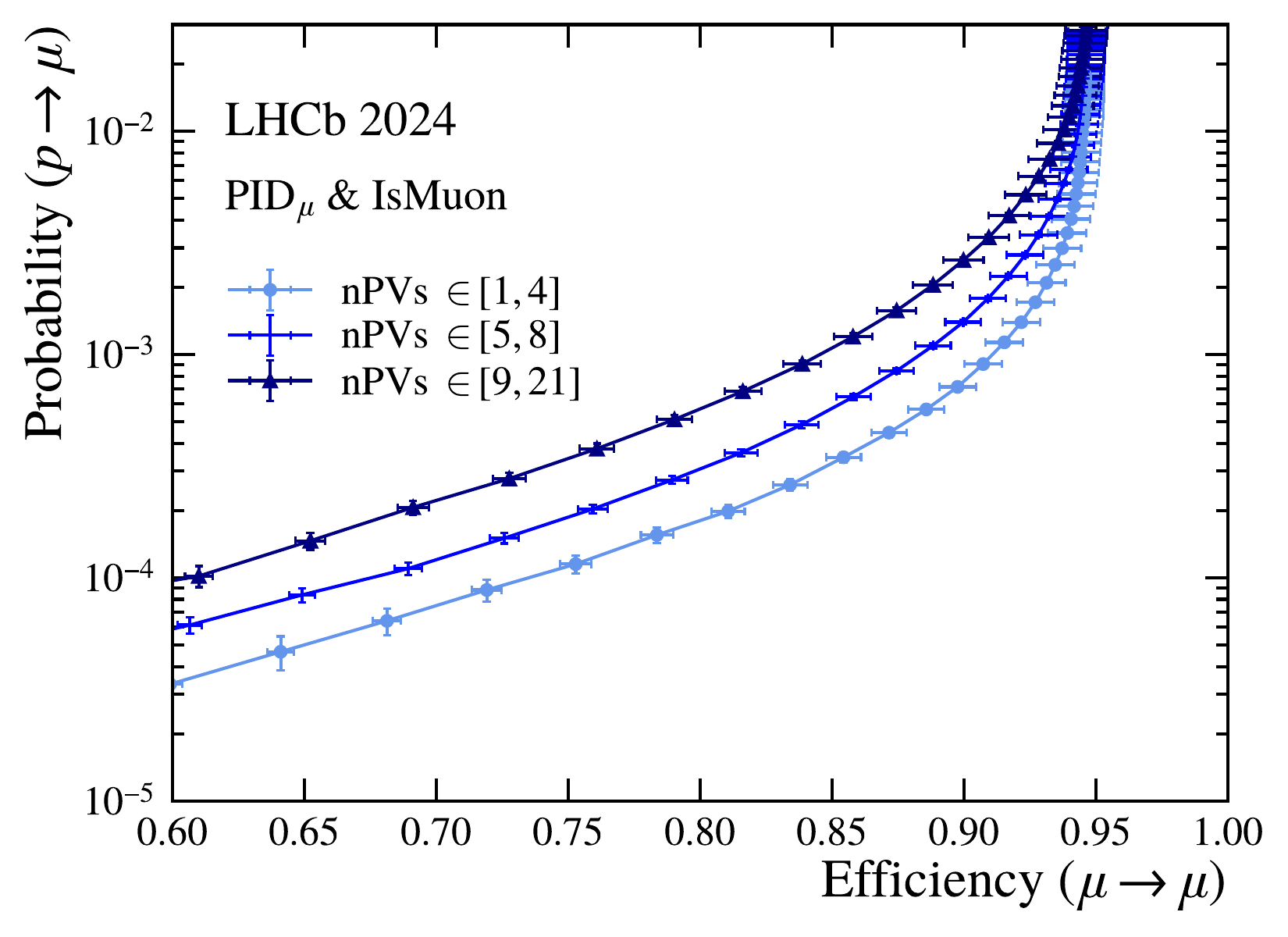}
    \end{center}
\caption{
Performance curve of the 
muon identification efficiency and proton-to-muon misidentification probability
for different intervals of the number
of PVs, using the $\jpsi \to \mu^+\mu^-$ and $\Lz \to p\pi^-$ calibration samples. The error bars include both the statistical contribution and the systematic uncertainty due to the mass fit model.}
\label{fig:roc}
\end{figure}
\begin{figure}[t]
\begin{center}
\includegraphics[width=.49\textwidth]{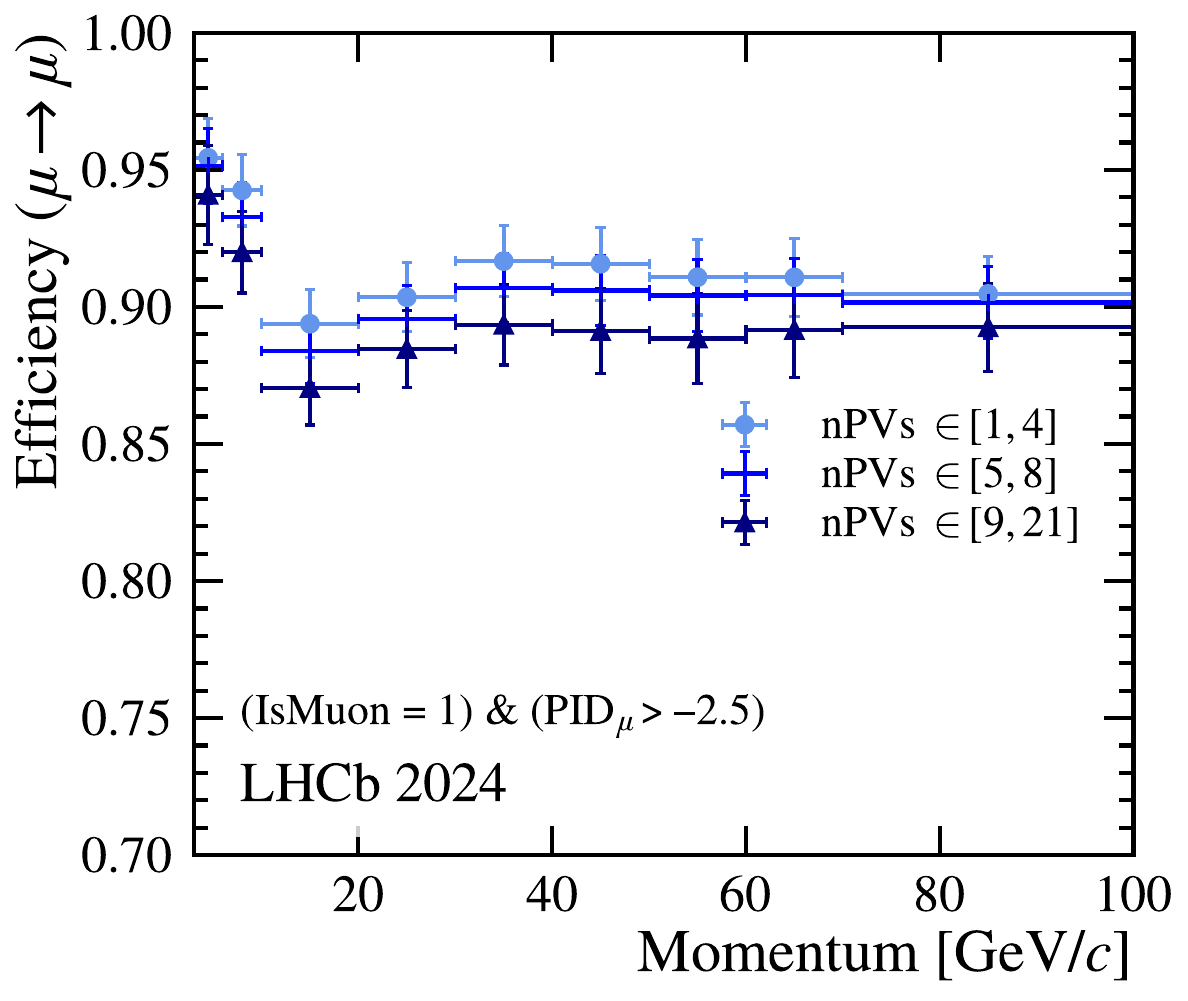}
\hfill
\includegraphics[width=.49\textwidth]{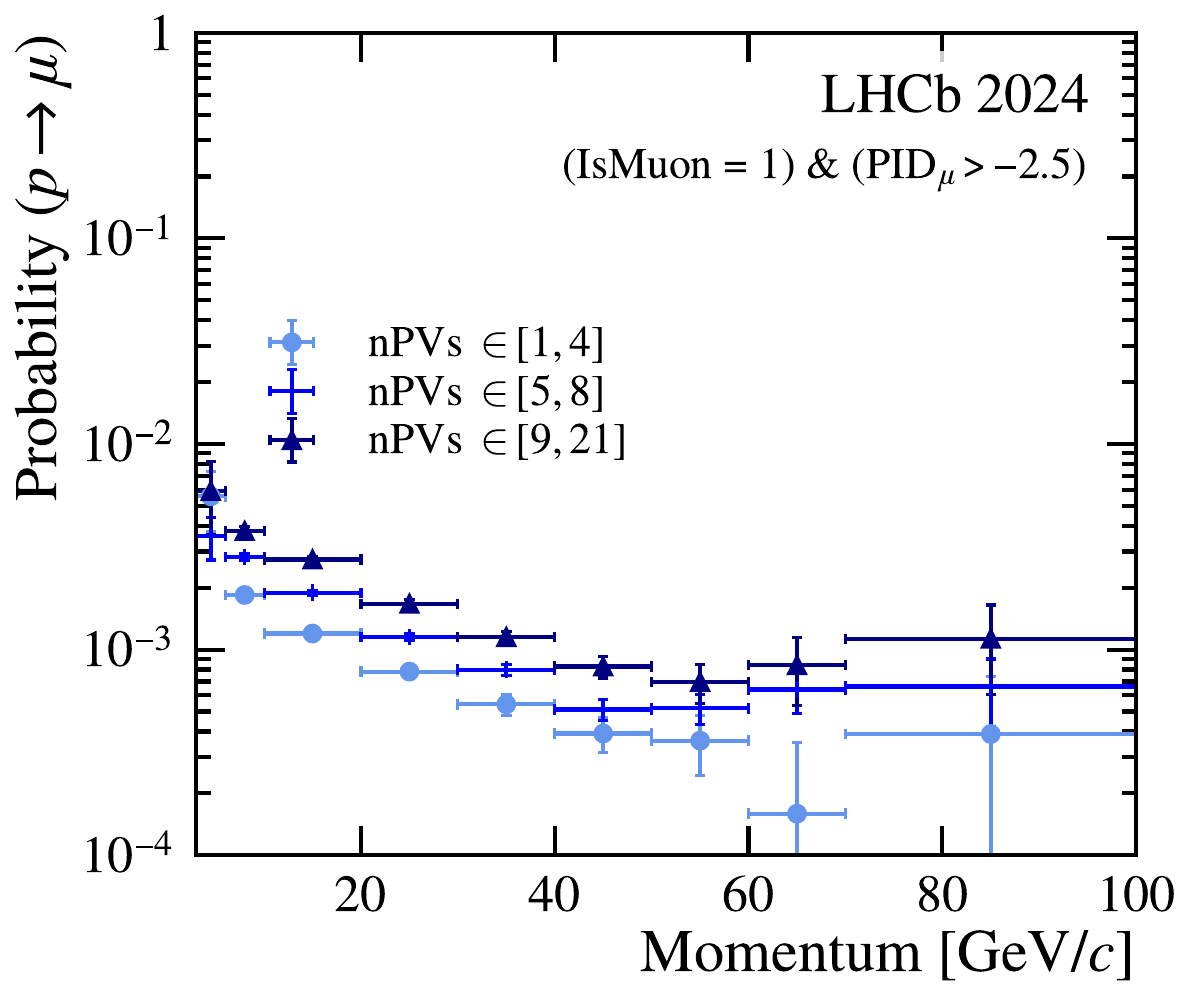}
\end{center}
\caption{
(Left) Efficiency of muon identification and (right) $p \to \mu$ misidentification for PID$_{\mu}>-2.5$, as a function of momentum in different number of PVs intervals.}
\label{fig:muon_effs}
\end{figure}

The performance of the identification based on PID$_{\mu}$ selection criteria is evaluated using a sample of muons for the signal and a sample of protons for the background. 
A clean and abundant sample of muons is provided by detached $\jpsi\to \mu^+\mu^-$ tag-and-probe candidates, originating from decay vertices significantly displaced from the primary $pp$ interaction vertex.
A charged hadron is misidentified as a muon when its track is matched to random hits in the muon detector that are aligned by chance. In the case of pions and kaons, a component of true muons from decays in flight is also present, especially at low momentum.
A high-purity sample of protons can be selected in $\Lz\to p\pi^-$ decays in which the proton is identified by its larger momentum with respect to the pion. 
For both samples, shown in Fig.~\ref{fig:mass}, two oppositely charged and well-reconstructed tracks are required to form a good-quality vertex which is significantly displaced with respect to the PV. For the detached $\jpsi$ signal sample, $B \to \jpsi X$ candidates with $\jpsi\to \mu^+\mu^-$ are considered.

The muon efficiency versus proton misidentification probability of the PID$_{\mu}$ variable is 
shown in Fig.~\ref{fig:roc}, and versus momentum in Fig.~\ref{fig:muon_effs}, for tracks having $p > 10\gevc$ and  $\pt > 800\mevc$.
At efficiencies greater than 90\%, a misidentification probability at the level of $10^{-3}$--$10^{-4}$ is measured, compatible with the values observed during Run~1 and 
Run~2~\cite{LHCB-DP-2013-001}. An increased misidentification probability is observed in events with a higher number of PVs, where the muon detector occupancy is higher.

\section{Real-time analysis}
\label{sec:real_time_analysis}
The introduction of the fully software-based trigger in Upgrade I represents the major innovation of 
Run~3~\cite{Hennequin:2019itm,Agapopoulou:2026qps,FernandezDeclara:2019ycx,Billoir:2026vnv,CamporaPerez:2021jhc,Kitouni:2021fkh,Canudas:2022lsf,Albrecht:2025une,Albrecht:2026kpd,Calvi:2025rme,CasaisVidal:2026rgg},
overcoming the limitations of the hardware trigger used during Runs 1--2.
The unprecedented scale of the Upgrade I trigger system, processing approximately 1.5 TB/s of collision data in real time, posed a formidable technological challenge. 
LHCb addressed this challenge through pioneering innovations, notably the deployment of GPUs for first-level event processing and the development of highly parallelised reconstruction algorithms across the full detector, enabling charged-particle reconstruction and physics-driven event selection at the full collision rate.

To select events of 
interest and reduce the data rate to storage, a two-stage software trigger, HLT,  is implemented. The first stage of the 
software trigger, HLT1,  reduces the 
event rate by a factor of 30 by selecting mainly inclusive one- and two-track signatures, compatible with originating from a displaced 
SV, complemented with electron, photon and muon identification capabilities. Specific selections are implemented for dedicated physics processes, such as $Z$ or $W$ production, not captured well by inclusive approaches using \eg displaced vertices. 

The alignment and calibration procedure consists of tasks
running periodically on samples collected by dedicated
HLT1 selections that have been saved to a disk buffer. 
Updated alignment or calibration constants are coherently propagated to both HLT1 and HLT2.
Thanks to this concept, dubbed ``real-time analysis"~\cite{LHCb-DP-2016-001,LHCb-DP-2019-001,LHCb-DP-2019-002,LHCb-DP-2026-007}, the HLT2 
output consists of analysis-level objects, which greatly reduces storage resources and offline computing needs.

\subsection{First stage of the high level trigger}
\label{sec:hlt1}
To satisfy the strict computational requirements of processing events at the full collision rate, HLT1 performs a partial real-time event reconstruction, including fast track reconstruction and fitting, PV and SV reconstruction, and calorimeter reconstruction and lepton identification. In particular the calorimeter reconstruction represents a major innovation of the Run~3 trigger system. 

Track segments reconstructed in the VELO detector are extrapolated to the beamline position and then used to reconstruct the PVs in both the nominal collision point and in the region where gas is injected with the SMOG2 system. 
Information from the three different tracking detectors, VELO, UT and SciFi, are combined to reconstruct long tracks. 
Tracks are fitted using a Kalman filter~\cite{Billoir:2021srr} introduced in 2025 with the magnetic field information being provided by a dedicated parametrisation. 

In addition, downstream tracks based on partial tracker signatures from only the UT and SciFi detectors are reconstructed and used to identify decays of long-lived particles such as \KS mesons and \Lz baryons outside of the VELO volume. 
A major advancement beyond the original trigger design requirements is the ability to perform SciFi track reconstruction at the full collision rate, enabled by innovations in parallelised tracking algorithms and their efficient implementation on GPUs. This capability substantially extends the sensitivity of the trigger to displaced decays and long-lived particles. 

The rate reduction achieved by HLT1~\cite{LHCb-DP-2026-007} allows for detailed reconstruction at the HLT2 stage, with optimal resolution and efficiency. 

\subsection{Analysis-quality event reconstruction}
\label{sec:reco}
\begin{figure}[!t]
  \begin{center}
    \includegraphics[width=0.48\linewidth]{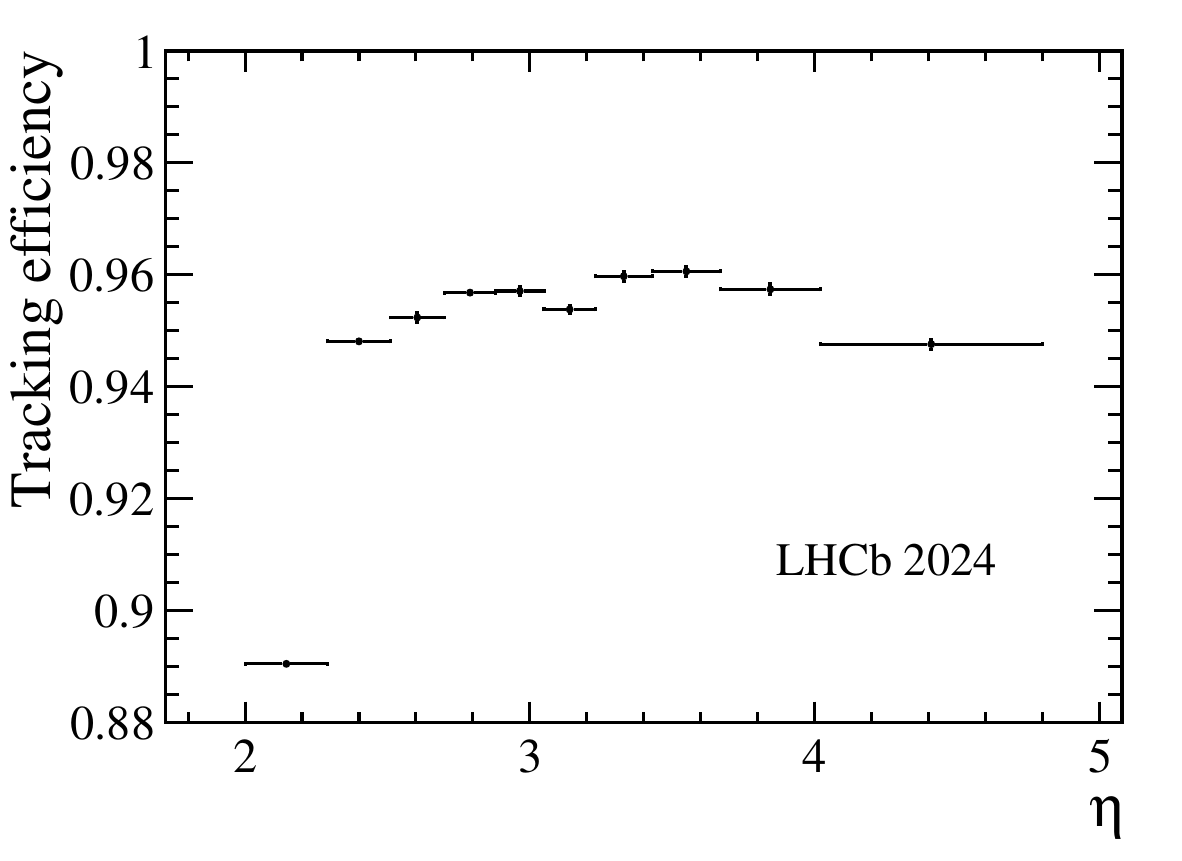}
    \includegraphics[width=0.48\linewidth]{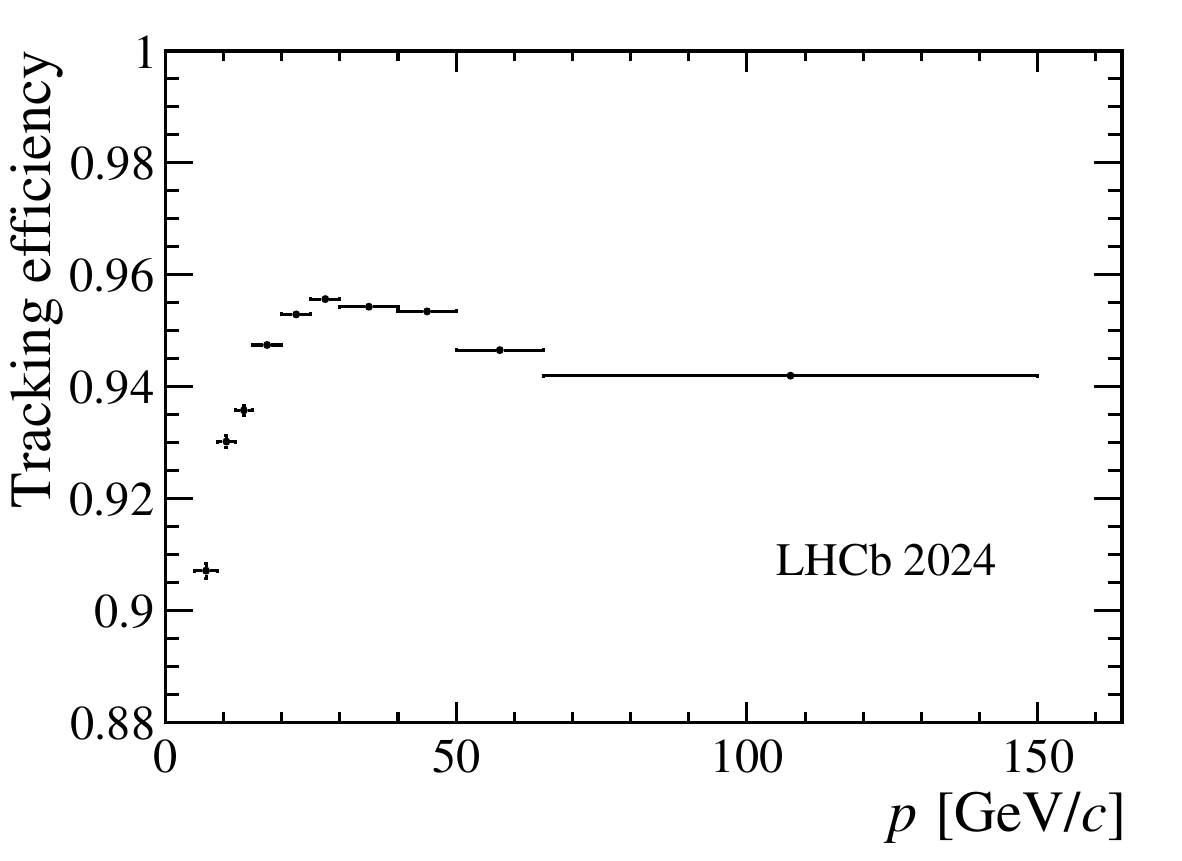}
  \end{center}
  \caption{
  Efficiency to reconstruct long tracks as measured with \decay{\jpsi}{\mup\mun} decays using data collected 
  at nominal instantaneous luminosity during $pp$ data taking in 2024. The efficiency is shown as a function of track (left) 
  pseudorapidity and (right) momentum. The uncertainties are statistical only.}
  \label{fig:hlt2_track_eff_muon}
\end{figure}
The computational performance required to sustain the full HLT2 reconstruction is achieved through an extensive parallelisation and optimisation of the reconstruction algorithms and processing framework. 
This effort was essential to enable the sophisticated reconstruction and selection capabilities of HLT2 within the available computing resources. 
In parallel, the HLT2 selection framework underwent a major redesign to support efficient execution, improved modularity, and the flexibility required by the diverse Run~3 physics programme. 
The configuration infrastructure was reworked to provide a scalable and maintainable system for managing the complex reconstruction and selection workflows, ensuring their consistent and reliable operation in the trigger environment.
\begin{figure}[b]
  \begin{center}
    \includegraphics[width=0.51\linewidth]{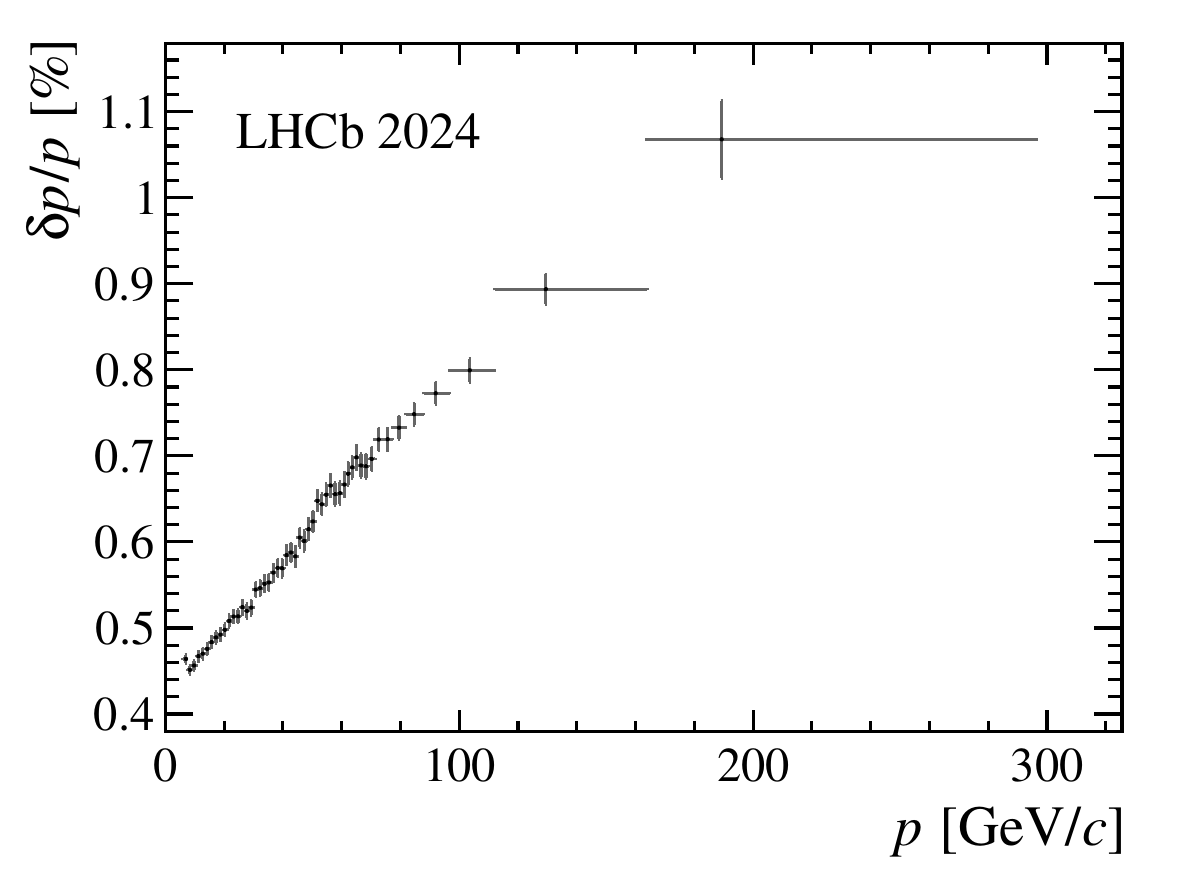}
    \includegraphics[width=0.47\linewidth]{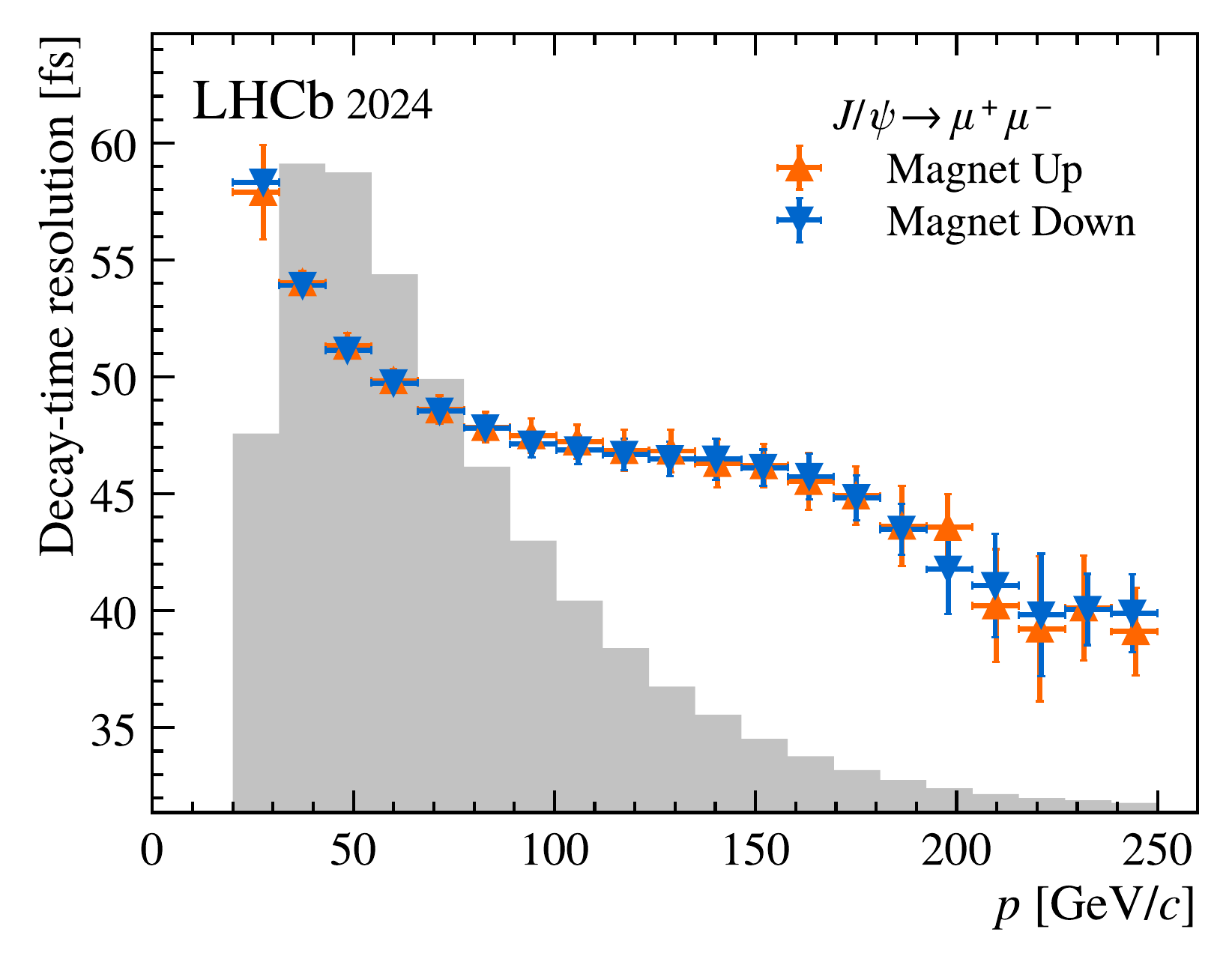}
\vspace*{-0.5cm}
  \end{center}
  \caption{
  (Left) Momentum resolution for long tracks as a function of the muon momentum from $\jpsi \to \mumu$ candidates. 
  (Right) Decay-time resolution as a function of the $\jpsi$ momentum measured using \decay{\jpsi}{\mup\mun} candidates, for the two magnet polarities. The shaded histogram shows the momentum distribution of the signal candidates.}
  \label{fig:hlt2_mom_res}
\end{figure} 

The efficiency of the charged-particle reconstruction is evaluated on data using a tag-and-probe method originally introduced in Ref.~\cite{LHCb-DP-2013-002}. A sample of $\jpsi\to\mu^+\mu^-$ candidates produced in the decays of beauty hadrons are used to create a clean and abundant sample for the method. 
The overall long-track efficiency is measured to be above 95\% (see Fig.~\ref{fig:hlt2_track_eff_muon}), about 2\% below the values in Run~1 due to the different track multiplicity.
The momentum resolution for long tracks, which is determined from \decay{\jpsi}{\mup\mun} decays, using a method described in 
Ref.~\cite{LHCb:2024stv},
reaches 0.45\% for low momentum tracks, as in Run 1, and is shown in Fig.~\ref{fig:hlt2_mom_res}.

Tracks are combined to form SVs in order to reconstruct the decay chain of particles. The distance between PVs and SVs is used to compute
the particle decay time, which must have an excellent resolution in order to perform
precise lifetime and time-dependent \CP- violation measurements. 
The decay-time resolution can be determined
from the width of the decay-time distribution of prompt $\jpsi \to \mu^+ \mu^-$ decays, combined with two random tracks that mimic $\Bs \to \jpsi \phi$, with $\phi\to\Kp\Km$, decays~\cite{LHCb-DP-2019-001}. 
A decay-time resolution of approximately 50~fs is obtained with 2024 data, as shown in  Fig.~\ref{fig:hlt2_mom_res},
whereas in Run 1 it was below 50~fs also at low momenta.

\begin{figure}[t]
  \begin{center}
\includegraphics[width=0.5\textwidth]{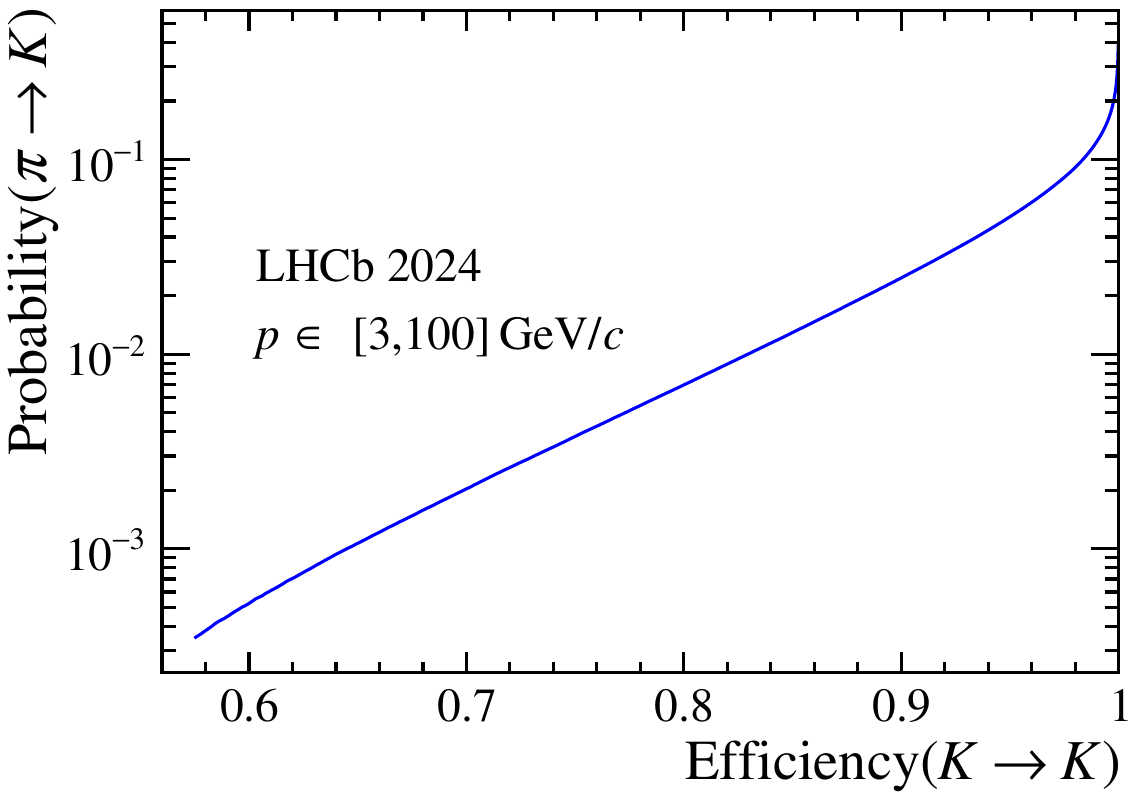}
    \end{center}
  \caption{
  Pion-to-kaon misidentification probability against the kaon identification efficiency for tracks in the momentum range between 3 and 100\gevc. 
  }
  \label{fig:global_pid}
\end{figure}

The particle hypothesis information from the individual PID detectors presented in Sec.~\ref{sec:pid} are combined in a global 
likelihood value to achieve the best PID for charged particles. 
The performance of the global PID for hadrons is shown in 
Fig.~\ref{fig:global_pid}. An efficiency to correctly identify kaons of more than 
95\% is achieved at a pion misidentification probability around 5\%, in the momentum range between 3 and 100\gevc.

\begin{figure}[b]
  \begin{center}
    \includegraphics[width=.49\textwidth]{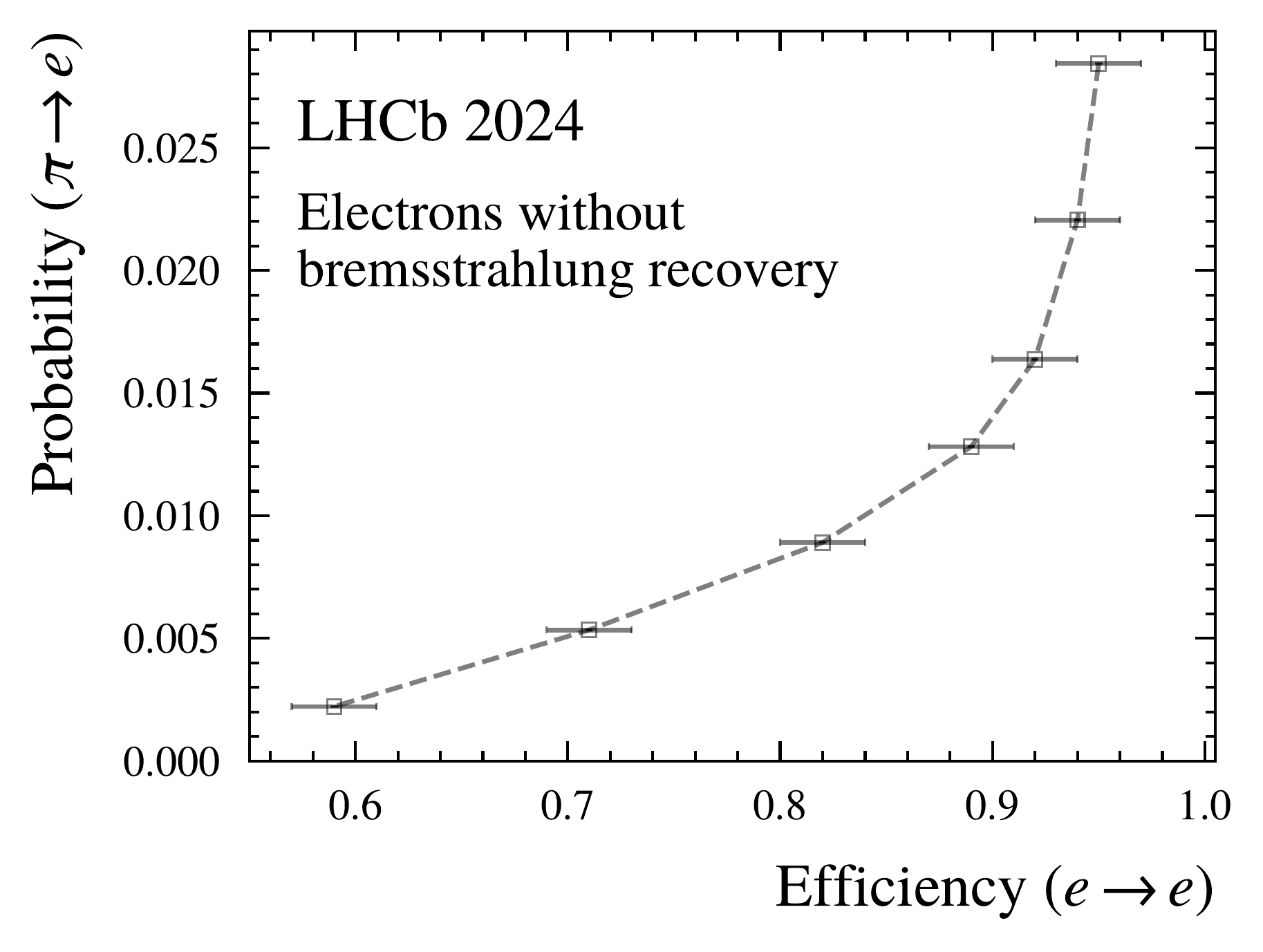}
    \includegraphics[width=.49\textwidth]{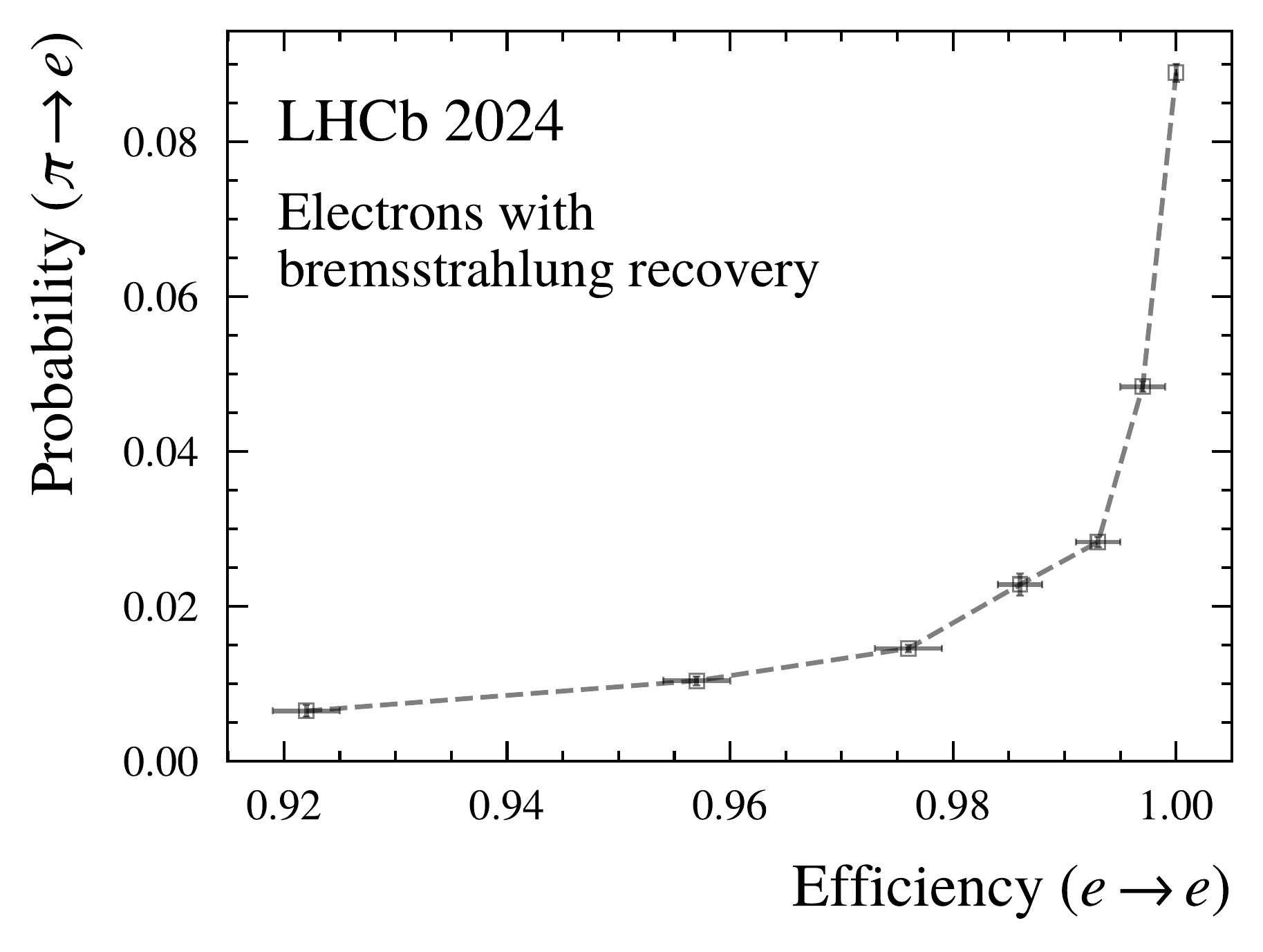}
  \end{center}
\vspace{-0.5cm}
  \caption{
    Pion-to-electron misidentification probability against the efficiency of electron identification for electrons (left)  without and (right) with bremsstrahlung recovery.}
  \label{fig:pidelectron}
\end{figure}
The pion-to-electron misidentification probability versus the global electron PID efficiency is shown in Fig.~\ref{fig:pidelectron}. 
The efficiency varies if the electron energy is corrected for the 
energy lost by the emission of bremsstrahlung photons. 
An efficiency of around 95\% (85\%) is obtained for a pion-to-electron misidentification probability of 1\% for 
electrons with (without) bremsstrahlung photons associated.  

\subsection{Real-time alignment \& calibration}
\label{sec:alignment}

Real-time alignment and calibration correct for variations in detector conditions that can impact the reconstruction, such as temperature variations, calorimeter ageing, the subdetector movements, change of magnet polarities or specific interventions. It is a crucial step to achieve the required quality of reconstruction performance for the LHCb physics programme. The Run~3 strategy is based on the Run~2 approach \cite{BORGHI2017560} and consists of several tasks to align and calibrate the full detector.

\begin{figure}[!b]
  \begin{center}
    \includegraphics[width=0.49\linewidth]{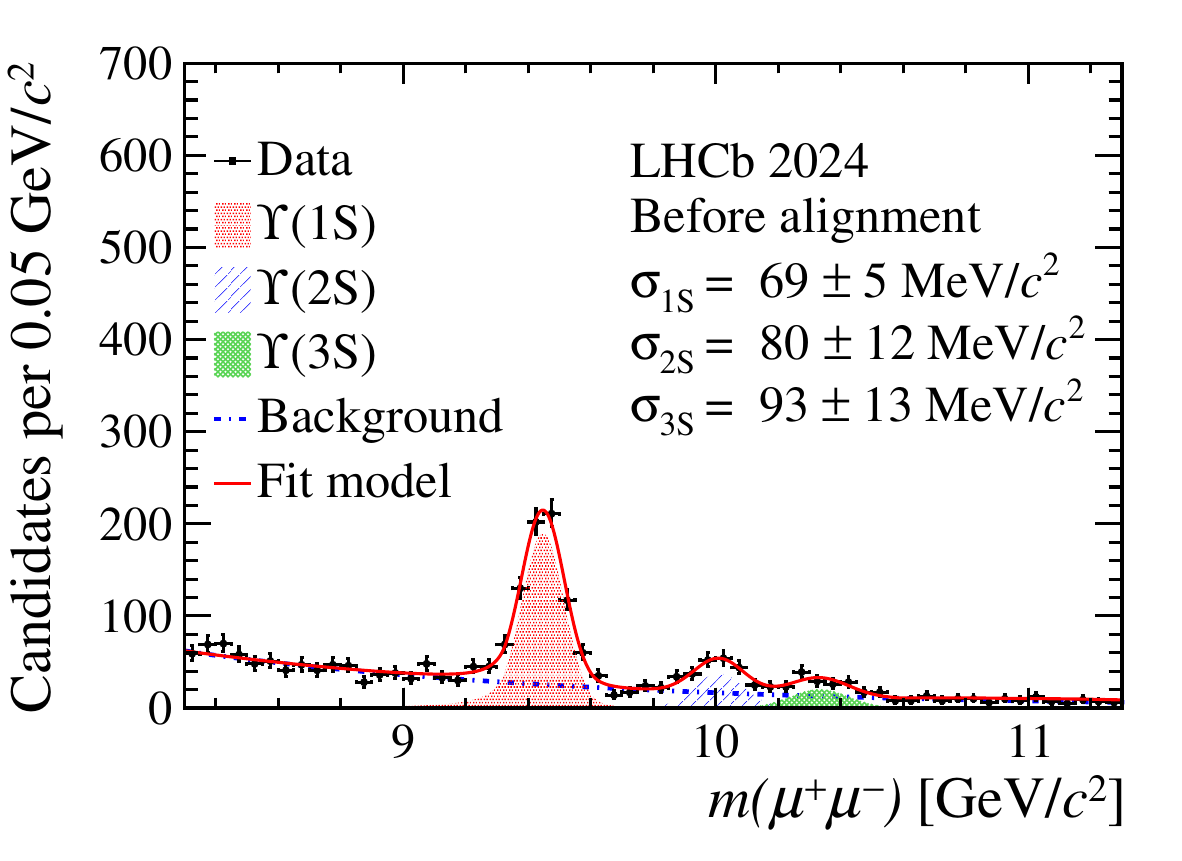}
    \includegraphics[width=0.49\linewidth]{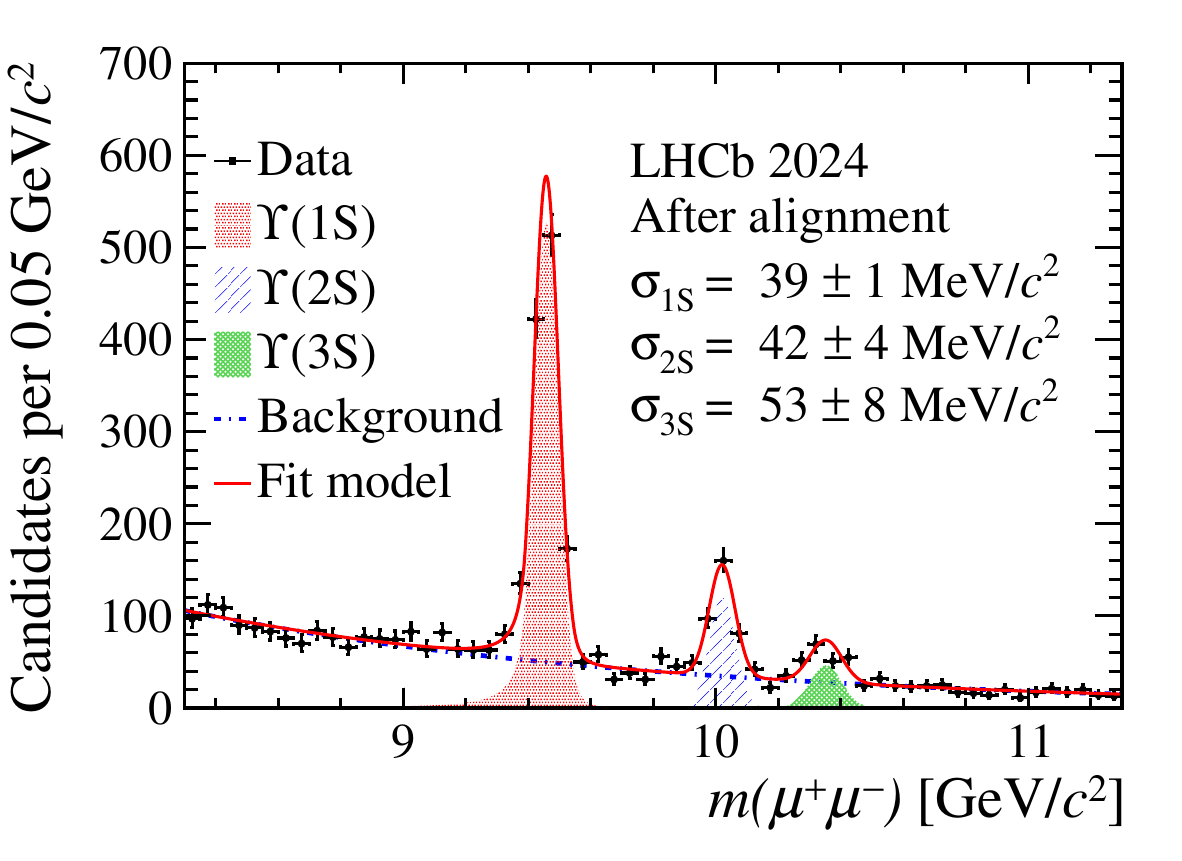}
    \vspace*{-0.65cm}
  \end{center}
  \caption{
  Dimuon invariant-mass spectrum between 8 and $11.5\gevcc$ (left) before and (right) after the full tracker alignment. Figure taken from Ref.~\cite{LHCb-DP-2026-007}. }
  \label{fig:ac_tracker_upsilon}
\end{figure}

The tracking detectors are aligned with 
an iterative procedure by minimizing the track \chisq, including residuals minimization, and mass and vertex constraints~\cite{Hulsbergen_2009,Amoraal:2012qn}.
All the subdetectors of the tracking system require metrology information as input to the alignment
and each subdetector is aligned internally before performing the alignment of the
full tracker system.
The real-time procedure foresaw aligning the VELO once at the beginning of each fill after the closing procedure,  
using PVs and tracks reconstructed in the VELO, as in Run~2~\cite{LHCb-DP-2019-001}.
Because of the drift of the VELO halves mentioned in Sec.~\ref{sec:operations}, the
procedure was improved to be able to run at the beginning of each run and every 10 minutes, 
with additional updates in real time when the observed variation is larger than 2.5\mum along $x$ or $y$, or with a rotation larger than 5\murad around the $x$ or $y$ axis. 
This alignment algorithm takes approximately 1.5 minutes to process, including the collection of the data sample. The
procedure was smoothly executed during data taking, reducing the misalignment by a factor of ten for the
translation along the $x$ axis and by a factor of five for the rotation around the $y$ axis, achieving the required precision.
The real-time alignment of the tracker system was performed after the update of the internal alignment 
using a more precise magnetic field parameterization. This alignment configuration includes the
VELO, UT, and SciFi main elements and the relative alignment of one subdetector with respect to the
others. It used a sample of two-body $D^0\to K^-\pi^+$ and $\jpsi\to \mu^+\mu^-$ decays as input in 2024, covering different momentum ranges
and detector acceptances.
The impact of the tracker alignment on the reconstructed mass of $\Upsilonres$ resonances is shown in Fig.~\ref{fig:ac_tracker_upsilon}.

The position of the interaction region is used by the HLT1 and HLT2 PV reconstruction algorithms to define a search region for the PV candidates, to achieve the challenging time constraint for the trigger. Since this position can change depending on accelerator conditions, it is continuously computed, and if needed, updated using a beamline-independent reconstruction algorithm.

The RICH detector undergoes a refractive-index calibration to correct for the impact of varying temperature and gas pressure on the Cherenkov angle. The reconstructed and expected angle of the Cherenkov radiation for charged particles are compared and 
the resulting correction factor is extracted. The algorithm runs continuously and the correction is updated on a per-run basis, where a run lasts at most one hour. The RICH detector is spatially aligned after the tracker alignment, using long tracks, to account for any potential movement of the panels and mirrors. The ECAL is calibrated as described in Sec.~\ref{sec:calo}.

Alignment and calibration conditions are calculated by dedicated tasks that are executed either automatically or on demand and are coherently propagated to both HLT1 and HLT2. 
The VELO half alignment is running each 10 minutes and at the beginning of each run, and the update frequency varies from a few minutes to a few hours from the beginning of the fill. 
The update frequency for the other tasks is typically on the order of weeks and is determined by the timescale of the variations to be corrected.

\subsection{Trigger performance}

Thanks to the excellent reconstruction performance, real-time alignment and calibration previously described, the LHCb trigger hosts an efficient inclusive trigger menu at the HLT1 level, and a large variety of inclusive and exclusive analysis-quality selections, covering the full LHCb physics programme at the HLT2 level. 

\begin{figure}[!b]
  \begin{center}
    \begin{picture}(450,155)(0,0)
        \put(0,-10){\includegraphics[width=0.47\linewidth]{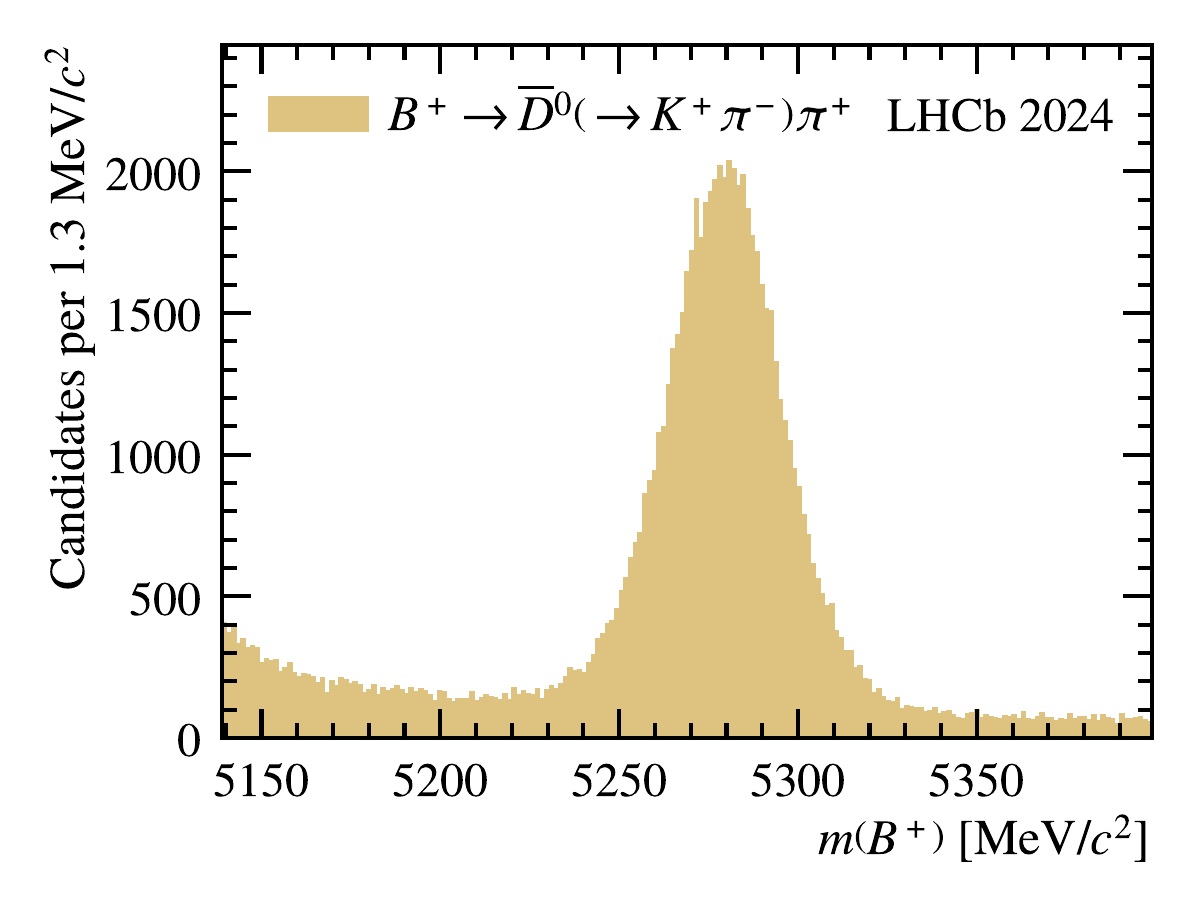}}
        \put(230,-10){\includegraphics[width=0.51\linewidth]{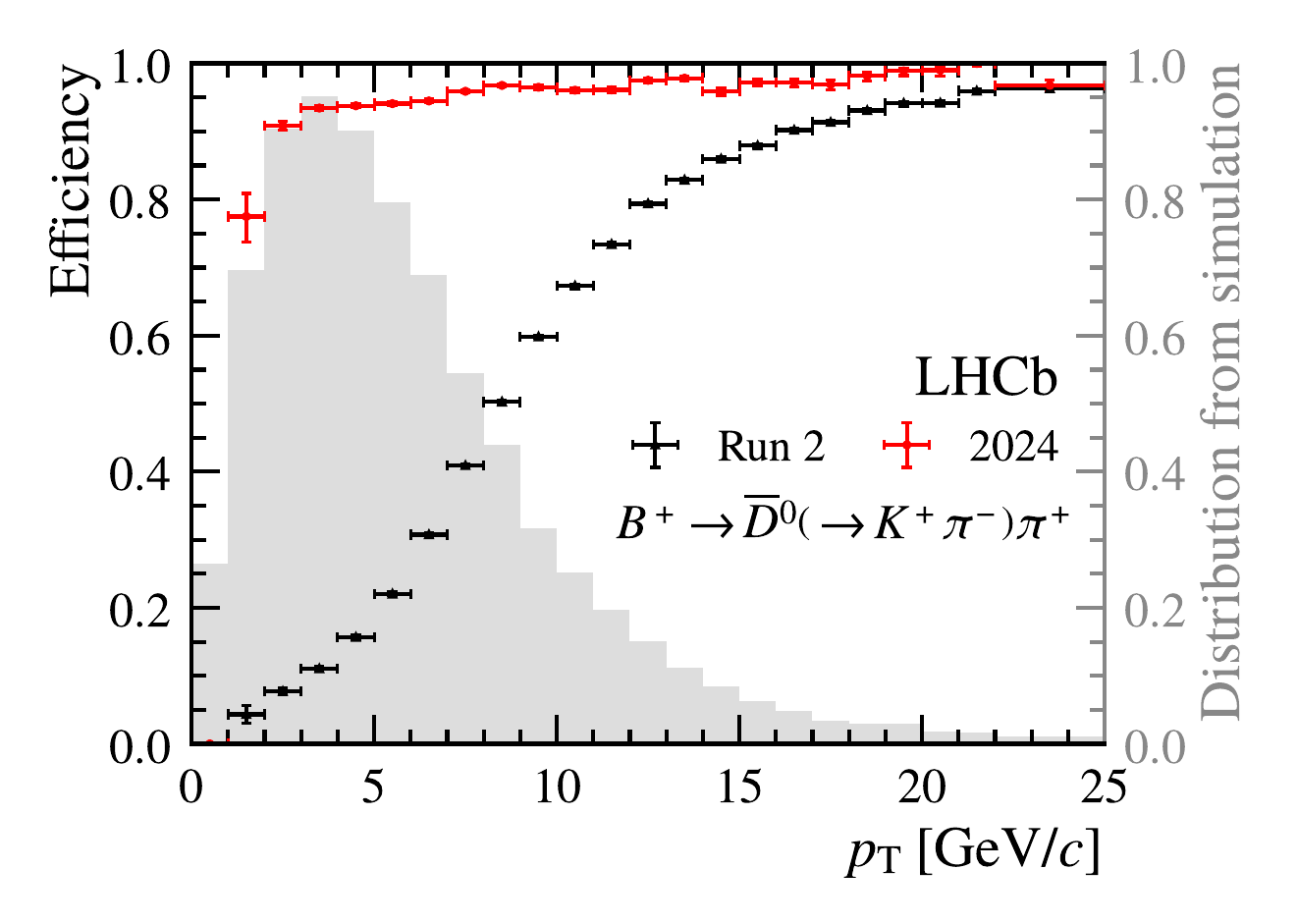}}
    \end{picture}
  \end{center}
  \caption{
  (Left) Reconstructed invariant mass of $\Bp\to\Dzb\pip$ candidates selected by the HLT2 trigger selections, taken from Ref.~\cite{LHCb-DP-2026-007}. (Right) Comparison of the Run~2~\cite{LHCb-DP-2019-001} and Run~3 HLT1 trigger efficiencies for selecting $\Bp\to\Dzb\pip$ decays. 
  The shaded histogram shows the \pt distribution of the signal candidates in the LHCb acceptance at generator-level in the simulation.}
  \label{fig:tistos_eff_beauty_had}
\end{figure} 

In the final period of nominal instantaneous luminosity for 2024 $pp$ data taking, the HLT1 application was processing the 27\mhz visible collision rate provided by the LHC with the available 500 GPUs. The HLT track reconstruction used for this period included both long and downstream tracking, as well as reconstruction for the fixed-target beam-gas collisions from the SMOG2 system running in parallel. The throughput of HLT2 was optimised throughout 2024 and finally reached 
more than 1 MHz, double the originally foreseen rate~\cite{LHCb-TDR-021}. 
This allowed to increase the HLT1 trigger efficiency in key channels by releasing the output bandwidth constraints accordingly.  Thanks to the high computational power of the new software trigger, it was also possible to remove occupancy-based rejection criteria (``global event cuts'') which were present during Run~2, further enhancing the trigger efficiency. An example of the HLT performance compared to Run~2 for beauty hadron signatures is shown in Fig.~\ref{fig:tistos_eff_beauty_had}. The gains from the removal of the \pt requirements at the hardware trigger 
are evident at low \pt.

\subsection{Data quality}
\begin{figure}[b] 
\centering 
\includegraphics[width=0.49\linewidth]{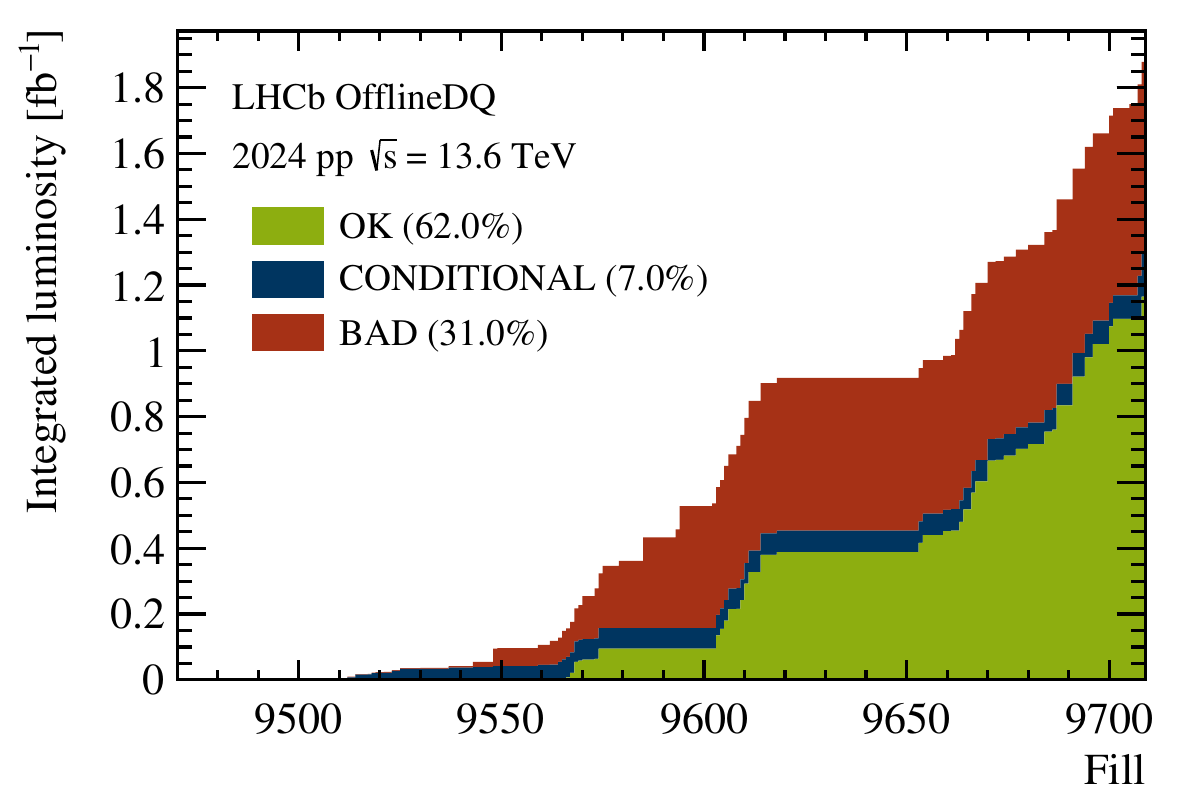} 
\includegraphics[width=0.49\linewidth]{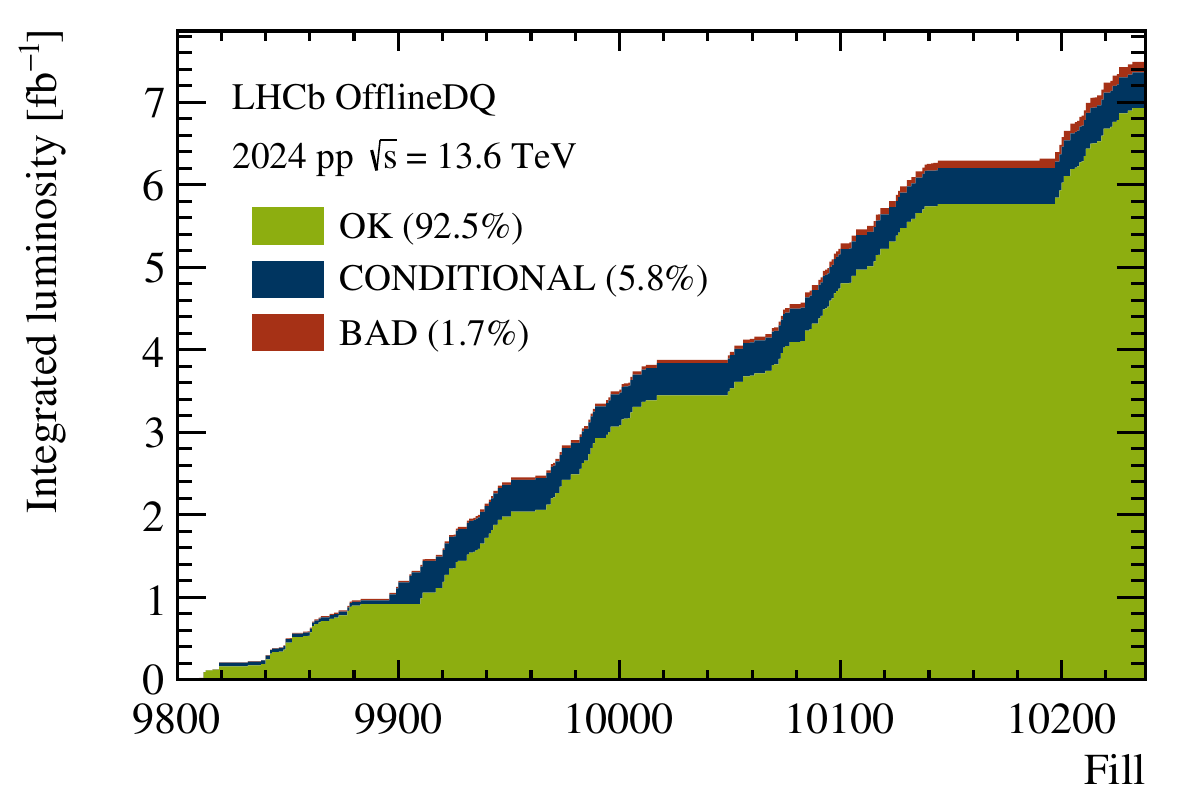} 
\caption{
Integrated luminosity corresponding to data flagged as 
good for analysis (OK), usuable for analysis with care (CONDITIONAL), and not suitable for analysis (BAD),
as a function of the LHC fill number.
The data collected before July 2024 correspond to LHC fill numbers smaller than 9800. In this period the data were mainly used for commissioning purposes.} \label{fig:offline_dq} 
\end{figure}

Data quality (DQ) is monitored constantly online during data taking, by a data manager shifter permanently
in the control room. A subset of the data recorded and selected by the HLT1 trigger
is sent with a rate up to $1\,{\rm kHz}$ to a monitoring computer farm, where detector-specific algorithms fill histograms from raw data. Monitoring histograms are also filled
by the HLT1 and HLT2 selection algorithms and provide validations based on higher-level quantities, including those from the reconstruction. 
A selection of the histograms are analysed 
by an automatic analysis~\cite{ref:theseGaelle} system that can raise an alarm to the shift 
crew in case of an anomaly. 
The data processed by HLT2 is offline re-examined by a DQ shifter evaluating a set of monitoring histograms. 
The DQ shifter classifies the data into three quality categories OK, CONDITIONAL, and BAD, using time intervals of at most one hour.
The integrated luminosity per fill flagged according to these categories during 
2024 is shown in Fig.~\ref{fig:offline_dq}. 
Excluding the data for commissioning, about 1.7\% of the recorded integrated luminosity was flagged as BAD
Data flagged as CONDITIONAL (5.8\%) is used by default in most analyses.

\clearpage
\section{Offline data processing, simulation and analysis}\label{sec:sprucing}

In Run~3, the volume of data collected by the LHCb experiment increased by more than a factor 30 compared to Run~2, composed of a factor three due to the increased average event size, a factor two due to higher trigger efficiencies~\cite{LHCb-TDR-018} and a factor five from the instantaneous luminosity. This not only posed online data collection challenges, but also significant offline data processing and analysis difficulties. Two developments are key to face these challenges: 

\begin{description}
\item[Sprucing:] Centralised offline data skimming, slimming and streaming to reduce the data size for tape and disk storage~\cite{Sprucing}.

\item[Analysis productions:] Centralised nTuple production using the 
LHCb{\dirac}~\cite{Tsaregorodtsev:2010zz,Aidala:2023dai}
transformation system with maximal automation and optimised user experience.
\end{description}

\begin{figure}[b]
    \centering   \includegraphics[width=0.85\textwidth]{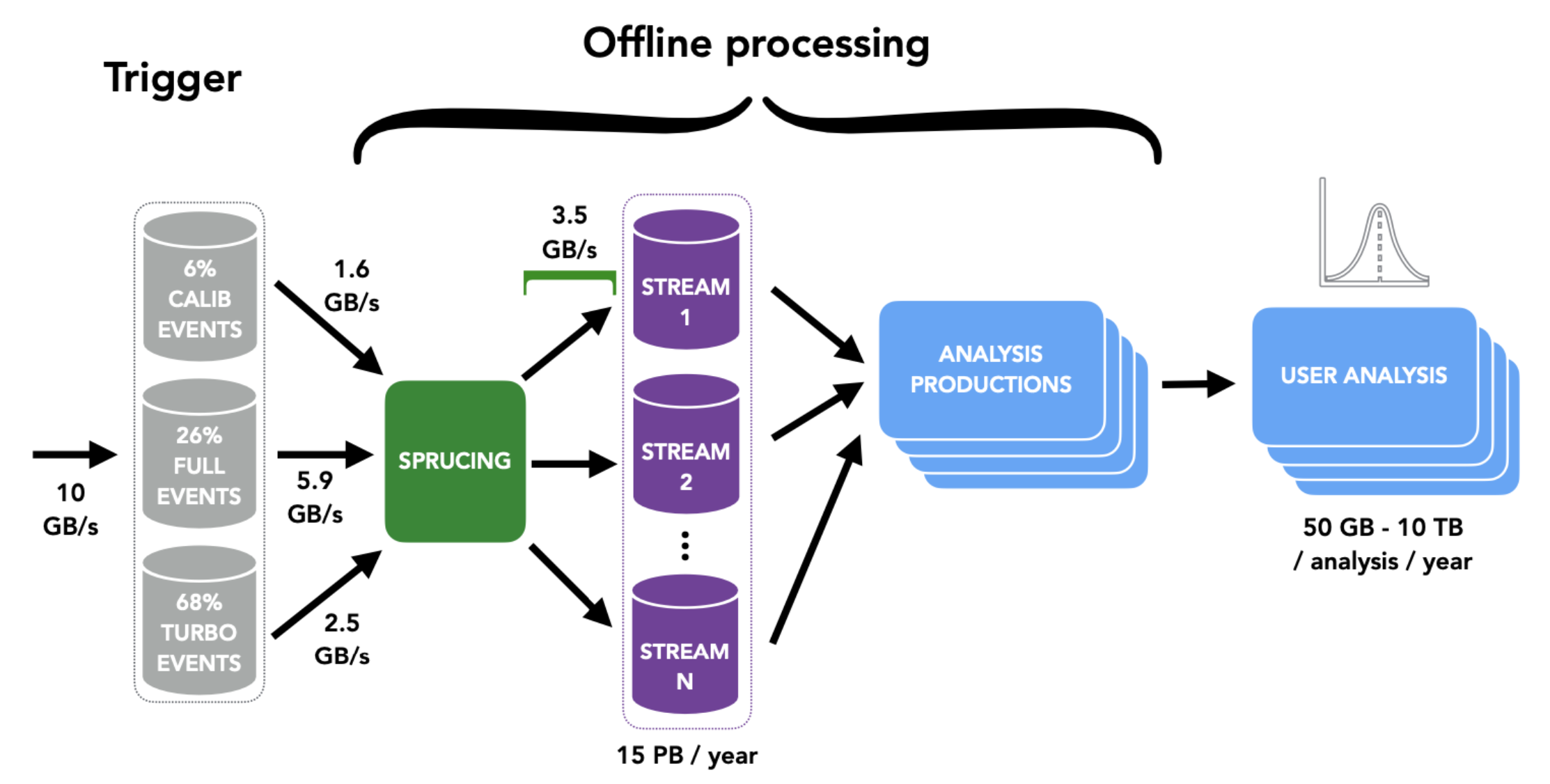}
    \caption{
    LHCb offline dataflow.}
    \label{fig:DPA:dataflow}
\end{figure}

\noindent The LHCb Upgrade I offline dataflow highlighting the role of the sprucing and analysis productions is shown in Fig.~\ref{fig:DPA:dataflow}.

\subsection{Simulation}
\label{sec:simulation}
Simulation studies are performed to understand, interpret and model the data recorded by the experiment allowing to separate detector effects and
reconstruction efficiencies from genuine physical phenomena. In order to determine the LHCb experimental performance, simulation samples are provided in a format
identical to the one defined in the firmware of the data acquisition.
The software to generate simulated events in \lhcb is conveniently encapsulated in two separate applications, reflecting their different scope and development cycles.
\gauss is responsible for the event generation and simulation of the radiation-matter interaction. Particles of interests are generated using \pythia with a
specific \lhcb configuration~\cite{LHCb-PROC-2010-056}; decays of unstable particles are described by \evtgen~\cite{Lange:2001uf,Abudinen:2024wpc}. The interaction of the generated particles with the detector, and its
response, are implemented using the \geant toolkit~\cite{Allison:2006ve, *Agostinelli:2002hh} as described in Ref.~\cite{LHCb-PROC-2011-006}.
\boole models the detector response by translating and encoding energy deposits into hits and clusters, and mimics physics events as they are
presented to the HLT1 by the full event readout. Specific technologies of the Run~3 detectors are emulated in this step and have been refined to better describe their observed behaviour during operation.
The processing of simulation samples then reflects the data-taking processing flow.

\subsection{Data sprucing}\label{sec:sprucing_intro}

\begin{figure}[b]
    \centering
    \includegraphics[width=0.85\textwidth]{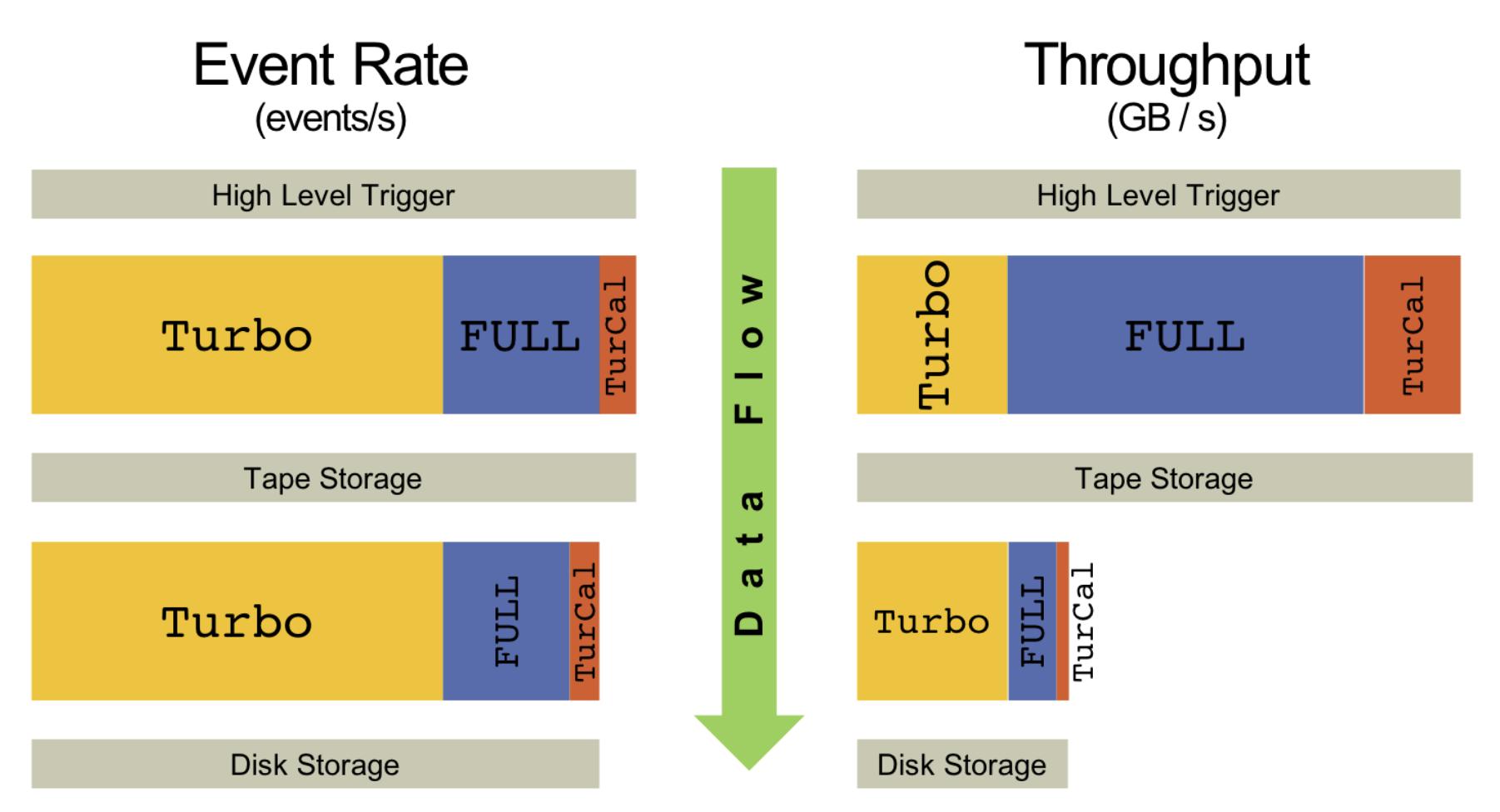}
    \caption{
    Indicative sprucing reductions in event rate and throughput for {\tt FULL}, {\tt TURBO} and {\tt TURCAL} streams. (Left) event rates; (right) throughput in \gbyps. Box widths are proportional to the corresponding quantities, taken from Ref.~\cite{LHCb-TDR-018}.}
    \label{fig:Sprucing_BW}
\end{figure}

The LHCb online system writes events to tape in three data streams for offline 
physics analyses: {\tt FULL}, {\tt TURBO} and {\tt TURCAL}. 
Data is written to tape storage at a rate of 10\gbyps. The 
primary purpose of the sprucing step is to reduce this data rate to 3.5\gbyps for disk storage. 
Figure~\ref{fig:Sprucing_BW} illustrates the relative reductions of the event rate and of the data size for the different streams. The sprucing application 
runs in centrally managed offline productions using the 
LHCb{\dirac}~\cite{LHCbDIRAC} software. 
Sprucing campaigns are performed both concurrently with data taking and during dedicated resprucing campaigns, typically scheduled during the end-of-year LHC technical stops. 
The latter allow previously recorded data to be reprocessed using updated detector calibrations and alignments, and revised selections, thereby benefiting from developments introduced after the initial processing.

In 2024, bandwidth reductions of a factor eight for the {\tt FULL} and {\tt TURCAL} 
streams were achieved. Due to the efficiency of the concurrent sprucing productions 
and subsequent analysis productions as described in Sec.~\ref{sec:AP}, analysts 
were able to analyse data within 2 to 3 days of the data taking, a first 
for any LHC experiment. 

In the {\tt TURBO} stream~\cite{LHCb-DP-2016-001}, HLT2 selections are exclusive 
and persist only a custom set of physics objects and their reconstruction, comprising minimally 
the triggering candidate and the PVs. The {\tt TURBO} stream became the 
Run~3 default model without which the HLT2 output rate in Run~3 would have amounted to 
17.4\gbyps. The {\tt TURBO} model is highly flexible and any object, 
including raw detector banks, can be selectively persisted. The {\tt TURBO} stream 
contains approximately 2\,500 selections.
As {\tt TURBO} events are exclusively selected for a dedicated decay channel with 
only the necessary event information persisted, no further slimming of this data is 
required by the sprucing step. 
Here the sprucing application
creates about 20 substreams based on physics case and line rate. The sprucing step 
also creates the file summary records (FSRs), which record luminosity information 
to allow the computation of the integrated luminosity. 

The {\tt FULL} stream contains events selected by HLT2 that are inclusive and the results of the full event reconstruction are persisted to tape.  
On top of these inclusively selected events, the sprucing step slims and skims events by executing exclusive selections (``sprucing"). 
The output of approximately 400 HLT2 selections that contribute to the {\tt FULL} stream is processed by around 1100 sprucing selections and their output is saved to disk.
The sprucing algorithms use the same \moore 
application~\cite{Moore} as the online trigger system and hence HLT2 selections and sprucing selections are identical software objects.  
Furthermore, the same algorithms and tools~\cite{Thor} are shared between HLT2, sprucing and the offline analysis 
software project \davinci~\cite{DaVinci}. 
Compared to HLT2, the sprucing selections benefit from 
less strict limits on the timing, which is particularly 
important for physics decay channels with numerous final-state particles, where many combinations
need to be considered.
The advantage of the {\tt FULL} stream model is that, due to the persistence of the full-event reconstruction, the sprucing step can be redone periodically, offering the opportunity to 
optimise selections or add new selections based on the need of physics analysts.

Finally, the {\tt TURCAL} stream contains events selected for calibration purposes and additionally saves raw detector information. The {\tt TURCAL} stream runs 
approximately 150 selections and again a factor eight 
reduction in throughput is required by the sprucing step. The {\tt TURCAL} sprucing allows a 
per-selection 
customisation of the persistency of reconstruction objects and detector raw banks to 
reduce the data size on disk. 
The {\tt TURCAL} stream maintains the option for repeating the sprucing campaigns by staging the input data from tape and repeating the reconstruction for those events that persisted the raw detector information.

\subsection{Analysis productions}
\label{sec:AP}
\begin{figure}[t]
    \centering
\includegraphics[trim={3cm 0  0 0},clip,width=0.45\textwidth,angle=-90]{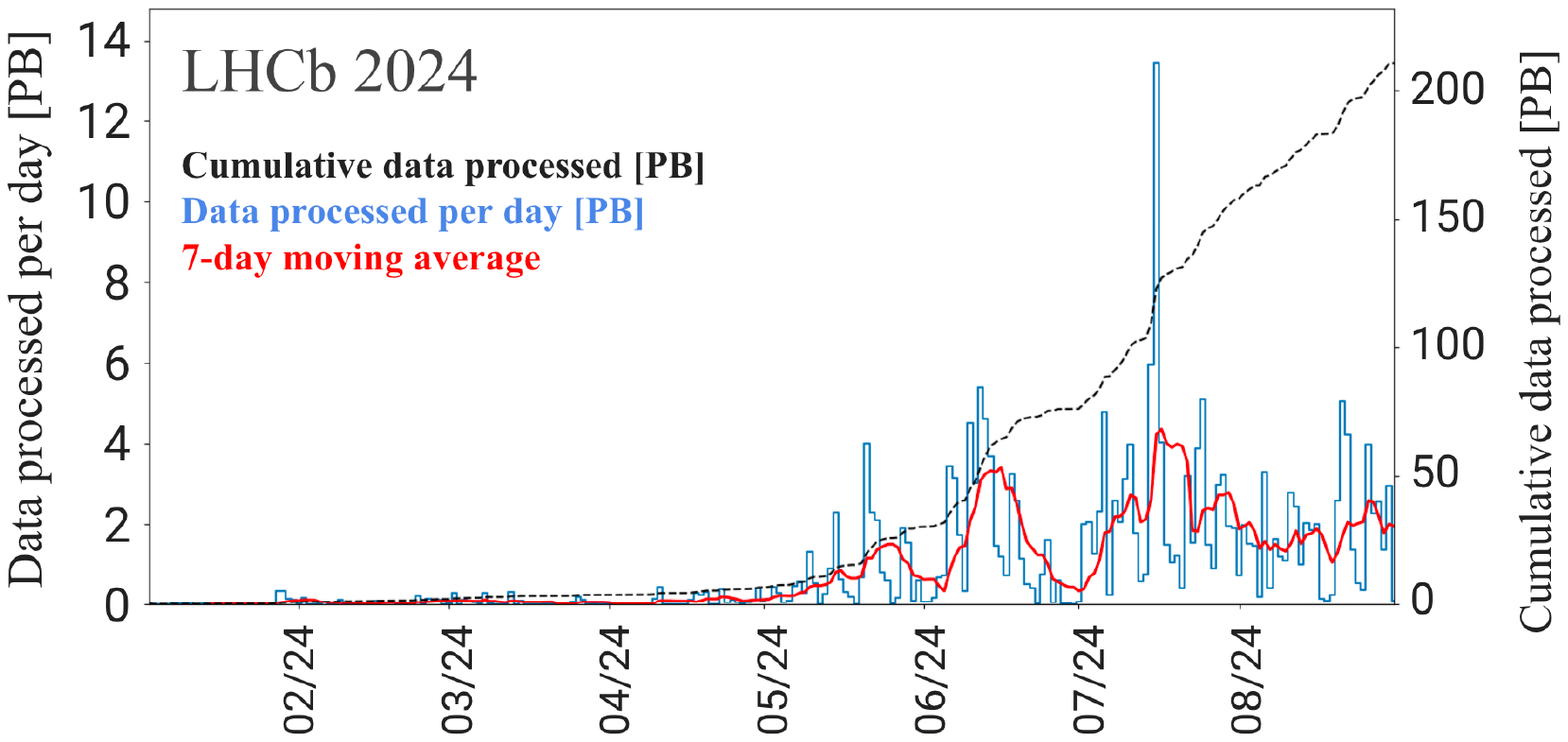}
    \vspace{-1.5cm}
    \caption{
    Data processed per day and cumulative data processed by analysis productions, as a function of the date in 2024.}
    \label{fig:APplot}
\end{figure}
The data after the sprucing steps are split into multiple streams which are 
distributed to the worldwide LHC computing grid (WLCG) sites and made directly 
accessible to analysts. In the Run~1--2 analysis model, 
individual analysts would submit user jobs to LHCb{\dirac} to create nTuples from 
these files. The analyst would have to monitor the jobs, handle issues in the 
workflow in case of failures, and manage the storing of the output.
While this pragmatic approach  was functional on the 
scale of the Run 1--2 dataset, it does not scale for Run~3.

Analysis productions are an extension of the LHCb{\dirac} transformation system enabling a declarative and simplified approach to the configuration of distributed computing workflows with LHCb applications. The majority use-case in Run~3 is the transformation of the \lhcb dataset into nTuples, datasets used for physics analysis, which are produced by the LHCb application \davinci. 
The same algorithms and tools are used as in the HLT
and sprucing~\cite{Thor}.
The \davinci application employs the {\tt FunTuple} tool to transform event 
data into the {\tt ROOT} trees, stored in the {\tt ROOT} file format, optimised for 
subsequent user analysis~\cite{Mathad:2023zky}.
This simplified interface to configuring and testing workflows on the WLCG's vast and complex resources constitutes an essential and transformative development for Run~3.

Analysis productions can be 
set up to remain active such that they automatically process the data as it arrives 
out of concurrent sprucing productions. Analysts can thus access their data 
nTuples within days of the data being recorded. 
The analysis productions follow the sprucing stage and at its peak in 2024, the system processed an unprecedented 14\pbytes of data in a single day as shown in Fig.~\ref{fig:APplot}, 
corresponding to an average processing throughput of about 160\gbyps. 
At this processing rate the system would require less than 16 days to process an
equivalent data volume of the 219\pbytes recorded in 2024 by all four LHC experiments combined.


\section{Summary and conclusion}

\begin{figure}[t]
  \begin{center}
  \includegraphics[width=0.4\linewidth]{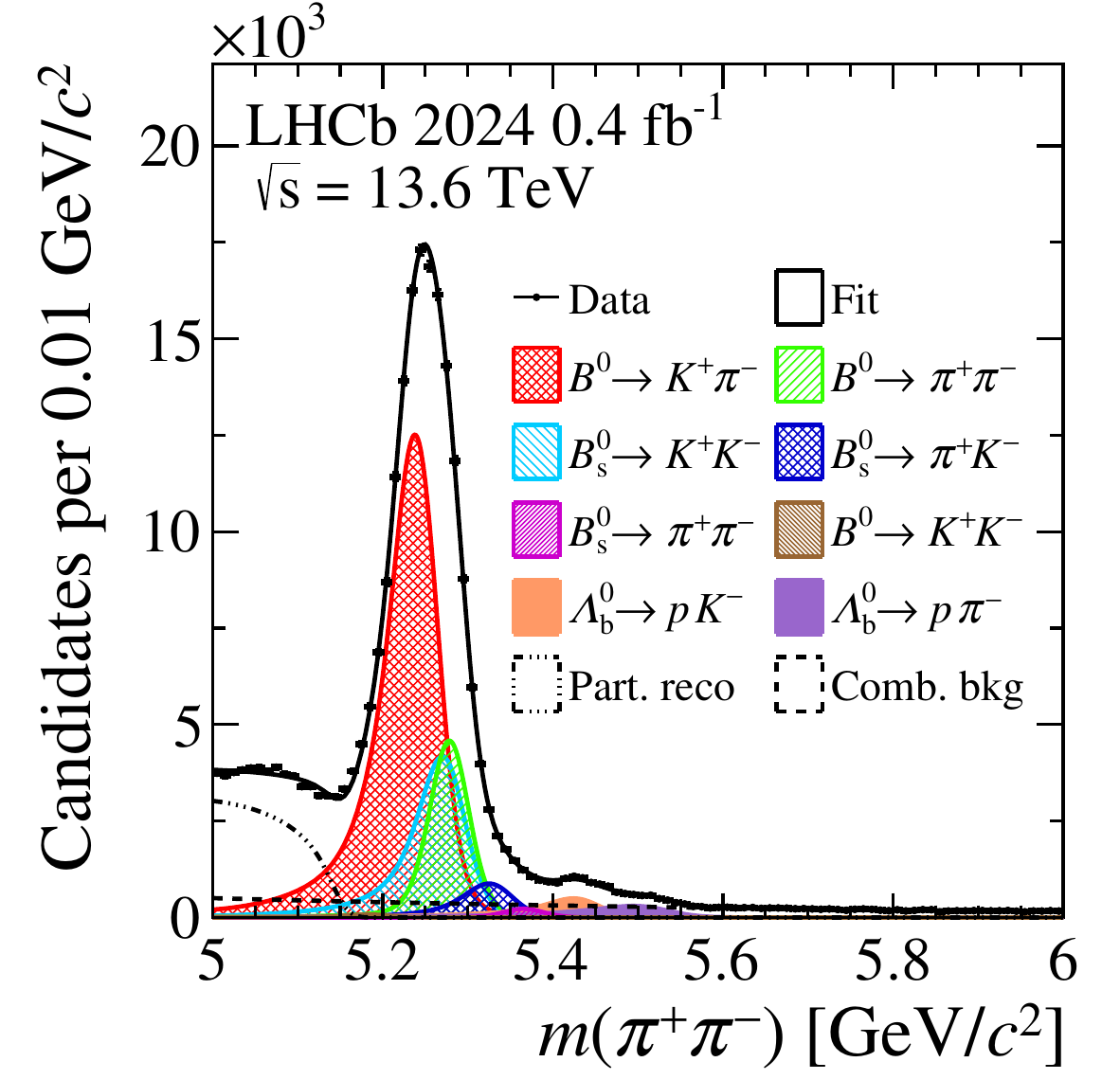}
  \includegraphics[width=0.4\linewidth]{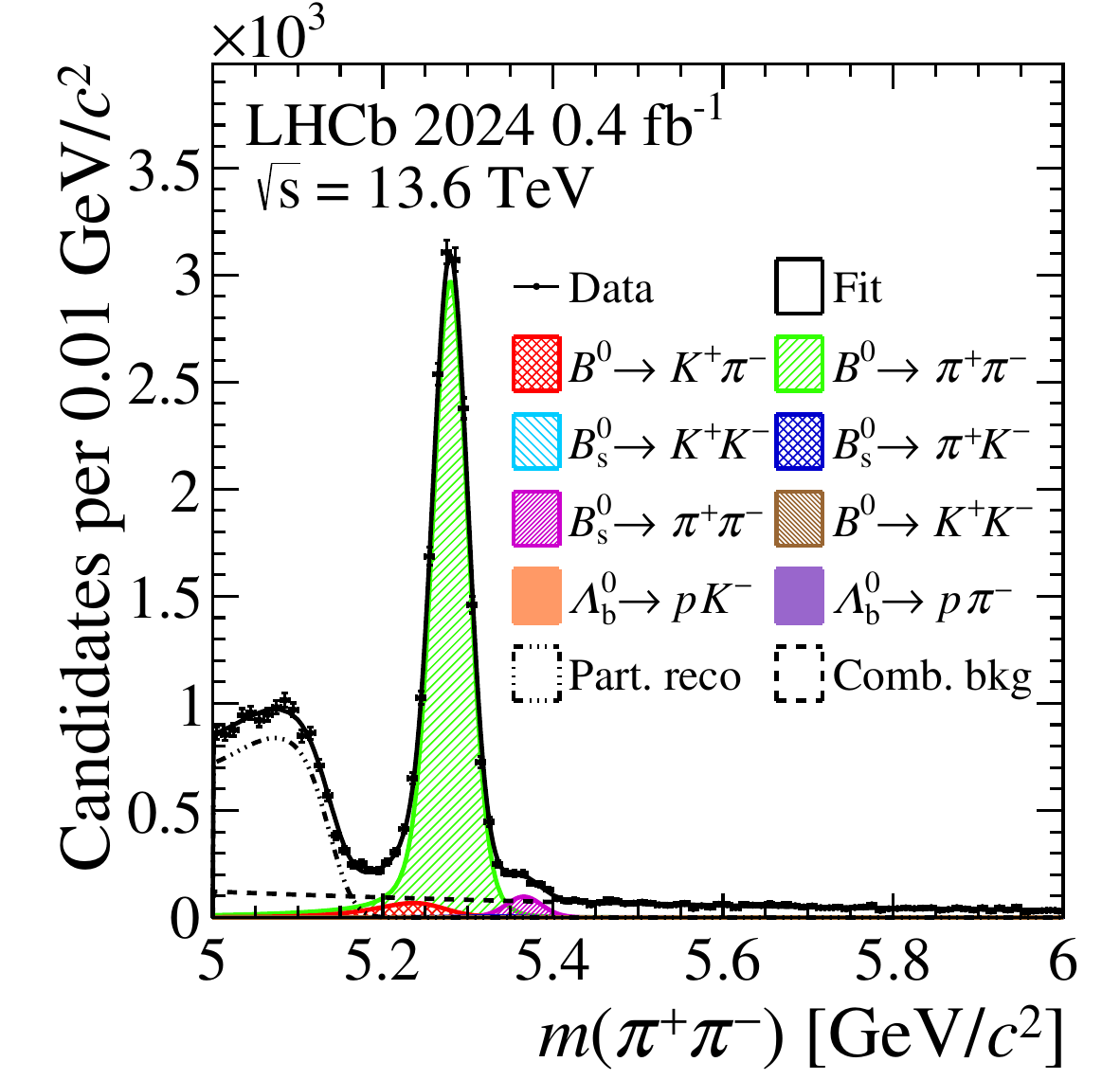}
\end{center}
  \caption{
  Invariant-mass distribution of reconstructed beauty-hadron decays to charged two-body final states (left) before the application of any RICH PID and (right) applying RICH PID requirements to select \pip\pim final states. 
  The data sample used was recorded at the end of 2024, at the LHCb Upgrade~I nominal luminosity.
  The results of best fits to data are overlaid to the data points.}
  \label{fig:b2hh}
\end{figure}

The LHCb experiment underwent a major upgrade between 2019 and 2021 to record $pp$ collisions at five times higher instantaneous luminosity with increased trigger efficiency, and an improved gas injection system for the fixed-target physics programme.
The tracking detectors were replaced and the online data acquisition of all subsystems 
were upgraded to allow for a flexible software-based trigger reconstructing the events at full interaction rate.
The performance of the individual detectors is presented, for data collected in 2024 at the design instantaneous luminosity of $\lum = 2\times 10^{33} \invcmas$,
corresponding to $\mu=5.3$.
The performance of each subsystem shows good agreement with expectations, whereas the
data throughput to the online storage exceeds the requirements.
High-level quantities such as impact parameter resolution, particle-identification efficiency and misidentification, tracking efficiency and momentum resolution, are at the level of the performance of the previous LHCb detector in 2010--2018, despite the challenging conditions at five times the instantaneous luminosity with corresponding detector occupancies. 
The reconstruction of $B$ decays is illustrated with 
charmless beauty-hadrons to the \pip\pim final state in Fig.~\ref{fig:b2hh}, 
as an example of the excellent global performance of the LHCb detector during 2024 
in terms of background suppression through impact parameter requirements,
invariant mass resolution from track reconstruction and
particle identification by reducing backgrounds with kaons in the final state.
Thanks to the increased trigger efficiency, the corresponding event yield per unit luminosity increased by about a factor 2--2.5.


\section*{Acknowledgements}
%
%
We express our gratitude to our colleagues in the CERN
accelerator departments for the excellent performance of the LHC. We
thank the technical and administrative staff at the LHCb
institutes.
We acknowledge support from CERN and from the national agencies:
ARC (Australia);
CAPES, CNPq, FAPERJ and FINEP (Brazil); 
MOST and NSFC (China); 
CNRS/IN2P3 and CEA (France);  
BMFTR, DFG and MPG (Germany);
NKFIH (Hungary);              
INFN (Italy); 
NWO (Netherlands); 
MNiSW and NCN (Poland); 
MEC/IFA (Romania); 
MICIU and AEI (Spain);
SNSF and SER (Switzerland); 
NASU (Ukraine); 
STFC (United Kingdom); 
DOE NP and NSF (USA).
We acknowledge the computing resources that are provided by ARDC (Australia), 
CBPF (Brazil),
CERN, 
IHEP and LZU (China),
IN2P3 (France), 
KIT and DESY (Germany), 
INFN (Italy), 
SURF (Netherlands),
Polish WLCG (Poland),
IFIN-HH (Romania), 
PIC (Spain), CSCS (Switzerland), 
GridPP (United Kingdom),
and NSF (USA).  
We are indebted to the communities behind the multiple open-source
software packages on which we depend.
Individual groups or members have received support from
RTP (Australia), 
FWO Odysseus grant G0ASD25N (Belgium), 
Key Research Program of Frontier Sciences of CAS, CAS PIFI, CAS CCEPP (China); 
Minciencias (Colombia);
EPLANET, Marie Sk\l{}odowska-Curie Actions, ERC and NextGenerationEU (European Union);
A*MIDEX, ANR, IPhU and Labex P2IO, and R\'{e}gion Auvergne-Rh\^{o}ne-Alpes (France);
Alexander-von-Humboldt Foundation (Germany);
Tempus Foundation (Hungary);
ICSC (Italy); 
Severo Ochoa and Mar\'ia de Maeztu Units of Excellence, GVA, XuntaGal, GENCAT, InTalent-Inditex and Prog.~Atracci\'on Talento CM (Spain);
Leverhulme Trust, Royal Society and UKRI (United Kingdom).


\appendix
\clearpage
\section{Terminology}
\begin{table}[htbp]
\centering
\caption{Detector and operating terminology.}
\label{tab:terminology}
\small
\begin{tabular}{ll}
\hline
\textbf{Term} & \textbf{Definition} \\
\hline
\multicolumn{2}{@{}l}{\textit{Operating conditions}} \\
Run 3               & LHC data-taking period (2022--2026)  \\
Fill                & LHC operating cycle with a given filling of beams  \\
Run                 & Data-taking interval with a unique identifier  \\
Bunch crossing      & Encounter of two nominal bunch slots  \\
Event               & Detector data associated with a bunch crossing  \\
Luminosity levelling & Adjustment of beam overlap to maintain luminosity  \\
$\mu$               & Mean number of visible interactions per bunch crossing  \\
\hline
\multicolumn{2}{@{}l}{\textit{Detector systems}} \\
VELO                & Vertex Locator  \\
UT                  & Upstream Tracker  \\
SciFi               & Scintillating Fibre Tracker  \\
RICH                & Ring-imaging Cherenkov detector  \\
ECAL                & Electromagnetic calorimeter  \\
HCAL                & Hadronic calorimeter  \\
SMOG2               & Gas-injection system for fixed-target collisions  \\
PLUME               & Dedicated luminosity monitor  \\
BCM                 & Beam Conditions Monitor  \\
RMS                 & Radiation Monitoring System  \\
\hline
\multicolumn{2}{@{}l}{\textit{Tracking and reconstruction}} \\
Long track          & Track with VELO and SciFi hits, optionally UT hits  \\
Downstream track    & Track with UT and SciFi hits, without VELO hits  \\
PV                  & Primary vertex  \\
SV                  & Secondary vertex  \\
IP                  & Impact parameter  \\
PID                 & Particle identification  \\
\hline
\end{tabular}
\end{table}

\begin{table}[htbp]
\centering
\caption{Trigger and data-processing terminology.}
\label{tab:computing-terminology}
\small
\begin{tabular}{ll}
\hline
\textbf{Term} & \textbf{Definition} \\
\hline
\multicolumn{2}{@{}l}{\textit{Online and trigger systems}} \\
HLT           & High Level Trigger  \\
HLT1          & First trigger stage: fast reconstruction and selection  \\
HLT2          & Second trigger stage: analysis-quality reconstruction  \\
HLT1 buffer   & Disk storage between HLT1 and HLT2  \\
Event builder & System assembling detector data into events  \\
GPU           & Graphics processing unit  \\
CPU           & Central processing unit  \\
FPGA          & Field-programmable gate array  \\
ASIC          & Application-specific integrated circuit  \\
DQ            & Data quality  \\
\hline
\multicolumn{2}{@{}l}{\textit{Offline data processing}} \\
FULL          & Stream retaining the full event reconstruction  \\
TURBO         & Stream retaining selected reconstructed objects  \\
TURCAL        & Stream dedicated to calibration  \\
Sprucing      & Centralised offline selection and data reduction  \\
Skimming      & Reduction of the number of stored events  \\
Slimming      & Reduction of the information stored per event  \\
Streaming     & Partitioning of data into output streams  \\
FSR           & File summary record  \\
WLCG          & Worldwide LHC Computing Grid  \\
\hline
\end{tabular}
\end{table}

\clearpage



\addcontentsline{toc}{section}{References}
\bibliographystyle{LHCb}
\bibliography{main,standard,LHCb-PAPER,LHCb-CONF,LHCb-DP,LHCb-TDR}

@article{LHCb-DP-2026-007,
    author = "Roel Aaij and others",
      title          = "{Performance of the LHCb real-time analysis system in Run 3 of the Large Hadron Collider}",
      report         = "LHCb-DP-2026-007",
      eprint         = "",
      archivePrefix  = "arXiv",
      primaryClass   = "hep-ex",
      year           = "2026",
      note           = "{in preparation}",
}

@article{LHCb-DP-2026-005,
    author = "Giovanni Cavallero and others",
      title          = "{Commissioning, operations and performance of the upgraded LHCb RICH detectors}",
      collaboration  = "LHCb",
      report         = "LHCb-DP-2026-004",
      year           = "2026",
      note           = "{in preparation}",
}

@article{LHCb-DP-2026-004,
    author = "L. Ahrens and others",
      title          = "{Performance of the LHCb Scintillating Fibre Tracker}",
      report         = "LHCb-DP-2026-004",
      year           = "2026",
      note           = "{in preparation}",
}

@article{LHCb-DP-2026-003,
      author         = "D. Andreou and others",
      title          = "{Commissioning and performance of the LHCb Upstream Tracker}",
      report         = "LHCb-DP-2026-003",
      year           = "2026",
      eprint         = "2611.08150"
}

@article{LHCb-DP-2026-001,
      author         = "Federico Alessio and others",
      title          = "{Operation and performance of the probe for luminosity measurement at LHCb}",
      report         = "LHCb-DP-2026-001",
      eprint         = "2609.10288",
      archivePrefix  = "arXiv",
      primaryClass   = "hep-ex",
      year           = "2026",
      journal        = "JINST",
      pages          = "P09003",
      volume         = "21",
      doi            = "10.1088/1748-0221/21/09/P09003"
}

@article{LHCb-DP-2025-007,
    author = "Albicocco, P. and others",
    title = "{Performance of the LHCb muon detector in Run 3}",
    report  = "LHCb-DP-2025-007",
    eprint = "2604.21075",
    archivePrefix = "arXiv",
    primaryClass = "hep-ex",
    doi = "10.1016/j.nima.2026.171588",
    journal = "Nucl. Instrum. Meth.",
    volume = "A1089",
    pages = "171588",
    year = "2026"
}

@article{LHCb-DP-2025-006,
      author         = "Roel Aaij and others",
      title          = "{A method for luminosity determination based on real-time hit
                         reconstruction with the LHCb silicon pixel detector}",
      collaboration  = "LHCb",			 
      report         = "LHCb-DP-2025-006, CERN-EP-2026-024",
      eprint         = "2602.14067",
      archivePrefix  = "arXiv",
      primaryClass   = "hep-ex",
      year           = "2026",
      journal        = "JINST",
      volume         = "21",
      pages          = "P04011",
      doi            = "10.1088/1748-0221/21/04/P04011",
}

@article{LHCb-DP-2025-005,
      author         = "Valerii Pugatch and others",
      title          = "{Metal Foil Detectors assembly for the beam and background monitoring in the LHCb experiment}",
      report         = "LHCb-DP-2025-005",
      eprint         = "2503.13629",
      archivePrefix  = "arXiv",
      primaryClass   = "physics.ins-det",
      journal        = "JINST",
      volume         = "20",
      pages          = "P07027",
      year           = "2025",
      doi            = "10.1088/1748-0221/20/07/P07027"
      }

@article{LHCb-DP-2024-003,
      author         = "Paula Alvarez Cartelle and others",
      title         = "{Luminosity measurement with the LHCb RICH detectors in Run 3}",
      report         = "LHCb-DP-2024-003",
      eprint         = "2503.05273",
      archivePrefix  = "arXiv",
      primaryClass   = "hep-ex",
      year           = "2025",
      journal        = "JINST",
      volume         = "20",
      pages          = "P08001",
      doi            = "10.1088/1748-0221/20/08/P08001"
      }

@article{LHCb-DP-2024-002,
      author       = "Oscar Boente Garcia and others",
      title        = "{High-density gas target at the LHCb experiment}",
      report       = "LHCb-DP-2024-002",
      eprint       = "2407.14200",
      archivePrefix= "arXiv",
      primaryClass = "hep-ex",
      year         = "2024",
      journal      = "Phys. Rev. Accel. Beams",
      volume       = "27",
      pages        = "111001",
      doi          = "10.1103/PhysRevAccelBeams.27.111001"
      }

@article{LHCb-DP-2024-001,
      author = "Kazu Akiba and others",
      title  = "{The LHCb VELO Upgrade module construction}",
      report  = "LHCb-DP-2024-001",
      eprint = "2404.13615",
      archivePrefix  = "arXiv",
      primaryClass   = "physics.ins-det",
      journal = {JINST},
      volume  = {19},
      number  = {06},
      pages   = {P06023},
      year    = {2024},
      doi     = "10.1088/1748-0221/19/06/P06023",
}

@article{LHCb-DP-2022-002,
      author         = "Roel Aaij and others",
      collaboration  = "LHCb",
      title         = "{The LHCb Upgrade I}",
      eprint         = "2305.10515",
      archivePrefix  = "arXiv",
      primaryClass   = "hep-ex",
      report         = "LHCb-DP-2022-002",
      year           = "2024",
      journal        = "{JINST}",      
      volume         = "19",
      pages          = "P05065",
      doi            = "10.1088/1748-0221/19/05/P05065",
}

@article{LHCb-DP-2021-002,
      author         = "Roel Aaij and others",
      collaboration  = "LHCb",
      title         = "{Centrality determination in heavy-ion collisions with the LHCb detector}",
      eprint         = "2111.01607",
      archivePrefix  = "arXiv",
      primaryClass   = "hep-ex",
      report         = "LHCb-DP-2021-002",
      year           = "2022",
      journal        = "JINST",
      volume         = "17",
      pages          = "P05009",
      doi            = "10.1088/1748-0221/17/05/P05009",      
}

@article{LHCb-DP-2020-001,
      author         = "Abell\'an Beteta, C. and others",
      title         = "{Calibration and performance of the LHCb calorimeters in Run 1 and 2 at the LHC}",
      eprint         = "2008.11556",
      archivePrefix  = "arXiv",
      primaryClass   = "hep-ex",
      report         = "LHCb-DP-2020-001",
      year           = "2020",
     }

@article{LHCb-DP-2019-002,
      author         = "Roel Aaij and others",
      title         = "{A comprehensive real-time analysis model at the LHCb experiment}",
      eprint         = "1903.01360",
      archivePrefix  = "arXiv",
      primaryClass   = "hep-ex",
      report         = "LHCb-DP-2019-002",
      year           = "2019",
      journal        = "JINST",
      volume         = "14",
      pages          = "P04006",
      doi            = "10.1088/1748-0221/14/04/P04006",
      }

@article{LHCb-DP-2019-001,
      author         = "Roel Aaij and others",
      title         = "{Design and performance of the LHCb trigger and full real-time  reconstruction in Run 2 of the LHC}",
      eprint         = "1812.10790",
      archivePrefix  = "arXiv",
      primaryClass   = "hep-ex",
      number         = "LHCb-DP-2019-001",
      year           = "2019",
      journal        = "JINST",
      volume         = "14",
      pages          = "P04013",
      doi            = "10.1088/1748-0221/14/04/P04013",
      }

@article{LHCb-DP-2016-001,
      author         = "Aaij, R. and others",
      title          = "{Tesla: an application for real-time data analysis in high energy physics}",
      eprint         = "1604.05596",
      archivePrefix  = "arXiv",
      primaryClass   = "physics.ins-det",
      report         = "LHCB-DP-2016-001",
      journal        = "Comput. Phys. Commun.", 
      volume         = "208",
      year           = "2016",
      pages          = "35-42",
      doi            = "10.1016/j.cpc.2016.07.022",
}

@article{LHCb-DP-2014-002,
      author         = "Aaij, R. and others",
      title          = "{LHCb detector performance}",
      collaboration  = "LHCb",
      journal        = "Int. J. Mod. Phys.",
      volume         = "A30",
      pages          = "1530022",
      doi            = "10.1142/S0217751X15300227",
      year           = "2015",
      eprint         = "1412.6352",
      archivePrefix  = "arXiv",
      primaryClass   = "hep-ex",
      report         = "LHCB-DP-2014-002, CERN-PH-EP-2014-290",
}

@article{LHCb-DP-2013-002,
      author         = "Aaij, R. and others",
      title          = "{Measurement of the track reconstruction efficiency at LHCb}",
      collaboration  = "LHCb",
      journal        = "JINST",
      volume         = "10",
      pages          = "P02007",
      doi            = "10.1088/1748-0221/10/02/P02007",
      year           = "2015",
      eprint         = "1408.1251",
      archivePrefix  = "arXiv",
      primaryClass   = "hep-ex",
      report         = "CERN-LHCB-DP-2013-002",
}

@article{LHCb-DP-2013-001,
      author         = "Archilli, F. and others",	
      title          = "{Performance of the muon identification at LHCb}",
      journal        = "JINST",
      volume         = "8",
      pages          = "P10020",
      doi            = "10.1088/1748-0221/8/10/P10020",
      year           = "2013",
      eprint         = "1306.0249",
      archivePrefix  = "arXiv",
      primaryClass   = "physics.ins-det",
      report         = "LHCb-DP-2013-001",
}

@article{LHCb-DP-2008-001,
      author         = "Alves~Jr., A. A. and others",
      title          = "{The \lhcb detector at the LHC}",
      collaboration  = "LHCb",
      journal        = "JINST",
      volume         = "3",
      pages          = "S08005",
      doi            = "10.1088/1748-0221/3/08/S08005",
      year           = "2008",
}

@article{LHCb-PAPER-2026-025,
      author         = "Aaij, Roel and others",
      title          = "{Absolute luminosity calibration of the LHCb detector in $pp$ collisions at $\sqs=13$\tev with beam-gas imaging}",
      collaboration  = "LHCb",
      report         = "LHCb-PAPER-2026-025 CERN-EP-2026-282",
      eprint         = "2611.23013",
      archivePrefix  = "arXiv",
      primaryClass   = "hep-ex",
      note           = "{Submitted to JINST}",
      year           = "2026"
}

@article{LHCb-PAPER-2024-052,
      author         = "Aaij, R. and others",
      title          = "{Measurements of charmed meson and antimeson production asymmetries at $\sqs = 13.6$\tev}",
      collaboration  = "LHCb",
      report         = "{LHCb-PAPER-2024-05 CERN-EP-2025-0872}",
      eprint         = "2505.14494",
      archivePrefix  = "arXiv",
      primaryClass   = "hep-ex",
      journal        = "{JHEP}",
      volume         = "10",
      year           = "2025",
      pages          = "50",
      doi            = "10.1007/JHEP10(2025)050"
}

@article{LHCb-PAPER-2014-047,
      author         = "Aaij, R. and others",
      title          = "{Precision luminosity measurements at LHCb}",
      collaboration  = "LHCb",
      journal        = "JINST",
      volume         = "9",
      pages          = "P12005",
      doi            = "10.1088/1748-0221/9/12/P12005",
      year           = "2014",
      eprint         = "1410.0149",
      archivePrefix  = "arXiv",
      primaryClass   = "hep-ex",
      report         = "LHCb-PAPER-2014-047 CERN-PH-EP-2014-221",
}

@lhcbreport{LHCb-TDR-022,
      collaboration = "LHCb",
      title         = "{LHCb PLUME: Probe for LUminosity MEasurement}",
      institution   = "CERN",
      address       = "Geneva",
      number        = "{CERN-LHCC-2021-002}",
      year          = "2021",
}

@lhcbreport{LHCb-TDR-021,
      collaboration = "LHCb",
      title         = "{LHCb Upgrade GPU High Level Trigger Technical Design Report}",
      institution   = "CERN",
      address       = "Geneva",
      number        = "{CERN-LHCC-2020-006}",
      year          = "2020",
}

@lhcbreport{LHCb-TDR-020,
      collaboration = "LHCb",
      title         = "{LHCb SMOG Upgrade}",
      institution   = "CERN",
      address       = "Geneva",
      number        = "{CERN-LHCC-2019-005}",
      year          = "2019",
}

@lhcbreport{LHCb-TDR-018,
      collaboration = "LHCb",
      title         = "{Computing Model of the Upgrade LHCb experiment}",
      institution   = "CERN",
      address       = "Geneva",
      number        = "{CERN-LHCC-2018-014}",
      year          = "2018",
}

@lhcbreport{LHCb-TDR-016,
      collaboration = "LHCb",
      title         = "{LHCb Trigger and Online Upgrade Technical Design Report}",
      institution   = "CERN",
      address       = "Geneva",
      number        = "{CERN-LHCC-2014-016}",
      year          = "2014",
}

@lhcbreport{LHCb-TDR-015,
      collaboration = "LHCb",
      title         = "{LHCb Tracker Upgrade Technical Design Report}",
      institution   = "CERN",
      address       = "Geneva",
      number        = "{CERN-LHCC-2014-001}",
      year          = "2014",
}

@lhcbreport{LHCb-TDR-014,
      collaboration = "LHCb",
      title         = "{LHCb PID Upgrade Technical Design Report}",
      institution   = "CERN",
      address       = "Geneva",
      number        = "{CERN-LHCC-2013-022}",
      year          = "2013",
}

@lhcbreport{LHCb-TDR-013,
      collaboration = "LHCb",
      title         = "{LHCb VELO Upgrade Technical Design Report}",
      institution   = "CERN",
      address       = "Geneva",
      number        = "{CERN-LHCC-2013-021}",
      year          = "2013",
}

@lhcbreport{LHCb-TDR-005,
      collaboration = "LHCb",
      title         = "{LHCb VELO (VErtex LOcator): Technical Design Report}",
      institution   = "CERN",
      address       = "Geneva",
      number        = "{CERN-LHCC-2001-011}",
      year          = "2001",
}

@lhcbreport{LHCb-TDR-002,
      collaboration = "LHCb",
      title         = "{LHCb calorimeters: Technical Design Report}",
      institution   = "CERN",
      address       = "Geneva",
      number        = "{CERN-LHCC-2000-036}",
      year          = "2000",
}

@article{Hennequin:2019itm,
    author = "Hennequin, Arthur and Couturier, Benjamin and Gligorov, Vladimir and Ponce, Sebastien and Quagliani, Renato and Lacassagne, Lionel",
    title = "{A fast and efficient SIMD track reconstruction algorithm for the LHCb Upgrade 1 VELO-PIX detector}",
    eprint = "1912.09901",
    archivePrefix = "arXiv",
    primaryClass = "physics.ins-det",
    doi = "10.1088/1748-0221/15/06/P06018",
    journal = "JINST",
    volume = "15",
    number = "06",
    pages = "P06018",
    year = "2020"
}

@article{Agapopoulou:2026qps,
    author = "Agapopoulou, Christina and others",
    title = "{Seeding and Matching algorithms for the first GPU-based High Level Trigger of the LHCb experiment}",
    eprint = "2606.14480",
    archivePrefix = "arXiv",
    primaryClass = "physics.ins-det",
    reportNumber = "CERN-LHCb-RD-2026-008",
    doi = "10.1140/epjc/s10052-026-16642-8",
    journal = "Eur. Phys. J.",
    volume = "C86",
    number = "12",
    pages = "1445",
    year = "2026"
}

@article{FernandezDeclara:2019ycx,
    author = "Fernandez Declara, Placido and Campora Perez, Daniel Hugo and Vom Bruch, Dorothea and Neufeld, Niko and Garcia-Blas, Javier and Daniel Garcia, J.",
    title = "{A Parallel-Computing Algorithm for High-Energy Physics Particle Tracking and Decoding Using GPU Architectures}",
    eprint = "2002.11529",
    archivePrefix = "arXiv",
    primaryClass = "physics.ins-det",
    doi = "10.1109/ACCESS.2019.2927261",
    journal = "IEEE Access",
    volume = "7",
    pages = "91612--91626",
    year = "2019"
}

@article{Billoir:2026vnv,
    author = "Billoir, Pierre and Boettcher, Thomas and De Cian, Michel and Uecker, Lennart H.",
    title = "{Track fitting at the full LHC collision rate}",
    eprint = "2607.14793",
    archivePrefix = "arXiv",
    primaryClass = "hep-ex",
    doi = "10.1140/epjc/s10052-026-16478-2",
    journal = "Eur. Phys. J.",
    volume = "C86",
    number = "10",
    pages = "1247",
    year = "2026"
}

@article{CamporaPerez:2021jhc,
    author = "C{\'a}mpora P{\'e}rez, Daniel Hugo and Neufeld, Niko and Riscos N{\'u}{\~n}ez, Agust{\'\i}n",
    title = "{Search by triplet: An efficient local track reconstruction algorithm for parallel architectures}",
    eprint = "2207.03936",
    archivePrefix = "arXiv",
    primaryClass = "hep-ex",
    doi = "10.1016/j.jocs.2021.101422",
    journal = "Journal of Computational Science",
    volume = "54",
    pages = "101422",
    year = "2021"
}

@article{Canudas:2022lsf,
    author = "Canudas, N{\'u}ria Valls and Calvo G{\'o}mez, M{\'\i}riam and Vilas{\'\i}s-Cardona, Xavier and Rib{\'e}, Elisabet Golobardes",
    title = "{Graph Clustering: a graph-based clustering algorithm for the electromagnetic calorimeter in LHCb}",
    eprint = "2212.11061",
    archivePrefix = "arXiv",
    primaryClass = "hep-ex",
    reportNumber = "LHCb-DP-2022-003",
    doi = "10.1140/epjc/s10052-023-11332-1",
    journal = "Eur. Phys. J.",
    volume = "C83",
    number = "2",
    pages = "179",
    year = "2023"
}

@article{Albrecht:2025une,
    author = "Albrecht, Johannes and Gooding, James Andrew and Lysenko, Maxim and Mathad, Abhijit and Scarabotto, Alessandro and Skwarnicki, Tomasz",
    title = "{A framework and implementation for data-driven trigger efficiency estimation at LHCb}",
    eprint = "2505.15951",
    archivePrefix = "arXiv",
    primaryClass = "hep-ex",
    doi = "10.1140/epjc/s10052-026-15966-9",
    journal = "Eur. Phys. J.",
    volume = "C86",
    number = "6",
    pages = "731",
    year = "2026"
}

@article{Albrecht:2026kpd,
    author = "Albrecht, Johannes and others",
    title = "{Decorrelation of neural networks from particle lifetimes in the LHCb topological b trigger}",
    eprint = "2607.22281",
    archivePrefix = "arXiv",
    primaryClass = "hep-ex",
    reportNumber = "CERN-LHCb-RD-2026-004",
    doi = "10.1140/epjc/s10052-026-16561-8",
    journal = "Eur. Phys. J.",
    volume = "C86",
    number = "11",
    pages = "1333",
    year = "2026"
}

@article{Calvi:2025rme,
    author = "Calvi, Marta and others",
    title = "{Minimising event size, maximising physics: inclusive particle isolation for LHCb{\textquoteright}s Run 3}",
    eprint = "2511.11487",
    archivePrefix = "arXiv",
    primaryClass = "hep-ex",
    reportNumber = "CERN-LHCb-RD-2025-001",
    doi = "10.1140/epjc/s10052-026-15398-5",
    journal = "Eur. Phys. J.",
    volume = "C86",
    number = "3",
    pages = "241",
    year = "2026"
}

@article{CasaisVidal:2026rgg,
    author = "Casais Vidal, Adrian and Richardson, Kate A. and Van Veghel, Maarten and Santimaria, Marco and Fontana, Marianna and Williams, Mike",
    title = "{Real-time lepton identification at LHCb in Run~3 using Lipschitz neural networks}",
    eprint = "2609.07903",
    archivePrefix = "arXiv",
    primaryClass = "hep-ex",
    reportNumber = "CERN-LHCb-RD-2026-006, CERN-LHCb-RD-2026-006",
    doi = "10.1088/1748-0221/21/11/P11037",
    journal = "JINST",
    volume = "21",
    number = "11",
    pages = "P11037",
    year = "2026"
}

@article{Aidala:2023dai,
    author = "Aidala, Christine A. and Burr, Christopher and Cattaneo, Marco and Fitzgerald, Dillon S. and Morris, Adam and Neubert, Sebastian and Tropmann, Donijor",
    title = "{Ntuple Wizard: An Application to Access Large-Scale Open Data from LHCb}",
    eprint = "2302.14235",
    archivePrefix = "arXiv",
    primaryClass = "hep-ex",
    doi = "10.1007/s41781-023-00099-5",
    journal = "Comput. Softw. Big Sci.",
    volume = "7",
    number = "1",
    pages = "6",
    year = "2023"
}

@article{Abudinen:2024wpc,
    author = "Abudin{\'e}n, Fernando and Back, John and Kreps, Michal and Latham, Thomas",
    title = "{EvtGen {\textemdash} recent developments and prospects}",
    doi = "10.1051/epjconf/202429503012",
    journal = "EPJ Web Conf.",
    volume = "295",
    pages = "03012",
    year = "2024"
}

@article{Belyaev:2014zga,
    author = "Belyaev, I. M. and Golubkov, D. Yu. and Egorychev, V. Yu. and Savrina, D. V.",
    title = "{Calibration of the LHCb electromagnetic calorimeter using the technique of neutral pion invariant mass reconstruction}",
    doi = "10.1134/S0020441213060171",
    journal = "Instrum. Exp. Tech.",
    volume = "57",
    number = "1",
    pages = "33--39",
    year = "2014"
}

@lhcbreport{CERN-LHCC-2011-001,
    collaboration = "LHCb",
    title = "{Letter of Intent for the LHCb Upgrade}",
    number = "CERN-LHCC-2011-001",
    month = "3",
    year = "2011"
}

@article{Dziurda:2024xpw,
    author = "Dziurda, Agnieszka and others",
    title = "{A parallel algorithm for fast reconstruction of primary vertices on heterogeneous architectures}",
    eprint = "2412.14966",
    archivePrefix = "arXiv",
    primaryClass = "hep-ex",
    doi = "10.1140/epjc/s10052-025-14225-7",
    journal = "Eur. Phys. J.",
    volume = "C85",
    number = "6",
    pages = "609",
    year = "2025"
}

@article{Billoir:2021srr,
    author = {Billoir, Pierre and De Cian, Michel and G{\"u}nther, Paul Andr{\'e} and Stemmle, Simon},
    title = "{A parametrized Kalman filter for fast track fitting at LHCb}",
    eprint = "2101.12040",
    archivePrefix = "arXiv",
    primaryClass = "physics.ins-det",
    reportNumber = "LHCb-DP-2021-001",
    doi = "10.1016/j.cpc.2021.108026",
    journal = "Comput. Phys. Commun.",
    volume = "265",
    pages = "108026",
    year = "2021"
}

@inproceedings{Alemany-Fernandez:2013bya,
    author = "Alemany-Fernandez, Reyes and Follin, Fabio and Jacobsson, Richard",
    title = "{The LHCb Online Luminosity Control and Monitoring}",
    booktitle = "{4th International Particle Accelerator Conference}",
    pages = "TUPFI010",
    year = "2013",
    note  = "\href{https://cds.cern.ch/record/1610623}{LHCb-PROC-2013-063}",
}

@article{Gaspar:2004bq,
    author = "Gaspar, C. and Jacobsson, R. and Jost, B. and Morlini, S. and Neufeld, N. and Vannerem, P. and Franek, B.",
    editor = "Dufey, J. P.",
    title = "{An integrated experiment control system, architecture, and benefits: the LHCb approach}",
    doi = "10.1109/TNS.2004.828878",
    journal = "IEEE Trans. Nucl. Sci.",
    volume = "51",
    pages = "513--520",
    year = "2004"
}

@article{Kholoimov:2025cqe,
    author = "Kholoimov, V. and Jashal, B. Kishor and Oyanguren, A. and Svintozelskyi, V. and Zhuo, J.",
    title = "{A downstream and vertexing algorithm for long lived particles (LLP) selection at the first high level trigger (HLT1) of LHCb}",
    eprint = "2503.13092",
    archivePrefix = "arXiv",
    primaryClass = "hep-ex",
    doi = "10.1007/s41781-025-00141-8",
    journal = "Comput. Softw. Big Sci.",
    volume = "9",
    number = "1",
    pages = "10",
    year = "2025"
}

@article{Evans:2025jiw,
    author = "Evans, T. and Fitzpatrick, C. and Horswill, J.",
    title = "{An automated bandwidth division for the LHCb upgrade trigger}",
    eprint = "2502.09557",
    archivePrefix = "arXiv",
    primaryClass = "hep-ex",
    doi = "10.1007/s41781-025-00139-2",
    journal = "Comput. Softw. Big Sci.",
    volume = "9",
    number = "1",
    pages = "7",
    year = "2025"
}

@article{Balagura:2011yw,
    author = "Balagura, Vladislav",
    title = "{Notes on van der Meer scan for absolute luminosity measurement}",
    eprint = "1103.1129",
    archivePrefix = "arXiv",
    primaryClass = "physics.ins-det",
    doi = "10.1016/j.nima.2011.06.007",
    journal = "Nucl. Instrum. Meth.",
    volume = "A654",
    pages = "634--638",
    year = "2011"
}

@Article{SaltAsic,
AUTHOR = {Abellan Beteta, Carlos and Andreou, Dimitra and Artuso, Marina and Beiter, Andy and Blusk, Steven and Bugiel, Roma and Bugiel, Szymon and Carbone, Antonio and Carli, Ina and Chen, Bo and Conti, Nadim and De Benedetti, Federico and Ding, Shuchong and Ely, Scott and Firlej, Miroslaw and Fiutowski, Tomasz and Gandini, Paolo and Germann, Danielle and Grieser, Nathan and Idzik, Marek and Jiang, Xiaojie and Krupa, Wojciech and Li, Yiming and Li, Zhuoming and Liang, Xixin and Liu, Shuaiyi and Lu, Yu and Mackey, Lauren and Moron, Jakub and Mountain, Ray and Petruzzo, Marco and Pham, Hang and Schmidt, Burkhard and Sheng, Shuqi and Spadaro Norella, Elisabetta and Swientek, Krzysztof and Szumlak, Tomasz and Tobin, Mark and Wang, Jianchun and Wilkinson, Michael and Wu, Hangyi and Zhang, Feihao and Zou, Quan},
TITLE = "{The SALT—readout ASIC for silicon strip sensors of Upstream Tracker in the upgraded LHCb experiment}",
JOURNAL = {Sensors},
volume = {22},
year = {2022},
number = {1},
pages = {107},
URL = {https://www.mdpi.com/1424-8220/22/1/107},
PubMedID = {35009648},
ISSN = {1424-8220},
DOI = {10.3390/s22010107}
}

@article{Anderlini_2016,
doi = {10.1088/1748-0221/11/04/P04010},
url = {https://dx.doi.org/10.1088/1748-0221/11/04/P04010},
year = {2016},
month = {apr},
publisher = {},
volume = {11},
number = {04},
pages = {P04010},
author = {Anderlini, L. and Anelli, M. and Archilli, F. and Auriemma, G. and Baldini, W. and Bencivenni, G. and Bizzeti, A. and Bocci, V. and Bondar, N. and Bonivento, W. and Bochin, B. and Bozzi, C. and Brundu, D. and Cadeddu, S. and Campana, P. and Carboni, G. and Cardini, A. and Carletti, M. and Casu, L. and Chubykin, A. and Ciambrone, P. and Dané, E. and Simone, P. De and Falabella, A. and Felici, G. and Fiore, M. and Fontana, M. and Fresch, P. and Furfaro, E. and Graziani, G. and Kashchuk, A. and Kotriakhova, S. and Lai, A. and Lanfranchi, G. and Loi, A. and Maev, O. and Manca, G. and Martellotti, G. and Neustroev, P. and Oldeman, R.G.C. and Palutan, M. and Passaleva, G. and Penso, G. and Pinci, D. and Polycarpo, E. and Saitta, B. and Santacesaria, R. and Santimaria, M. and Santovetti, E. and Saputi, A. and Sarti, A. and Satriano, C. and Satta, A. and Schmidt, B. and Schneider, T. and Sciascia, B. and Sciubba, A. and Siddi, B.G. and Tellarini, G. and Vacca, C. and Vazquez-Gomez, R. and Vecchi, S. and Veltri, M. and Vorobyev, A.},
title = "{Measurement of the front-end dead-time of the LHCb muon detector and evaluation of its contribution to the muon detection inefficiency}",
journal = {JINST}
}

@inproceedings{10.5555/1298455.1298485,
author = {Weil, Sage A. and Brandt, Scott A. and Miller, Ethan L. and Long, Darrell D. E. and Maltzahn, Carlos},
title = {Ceph: a scalable, high-performance distributed file system},
year = {2006},
isbn = {1931971471},
publisher = {USENIX Association},
address = {USA},
booktitle = {Proceedings of the 7th Symposium on Operating Systems Design and Implementation},
pages = {307},
numpages = {14},
location = {Seattle, Washington},
series = {OSDI '06},
doi = "10.5555/1298455.1298485"
}

@article{Anderlini:2020ucv,
    author = "Anderlini, Lucio and others",
    title = "{Muon identification for LHCb Run 3}",
    eprint = "2008.01579",
    archivePrefix = "arXiv",
    primaryClass = "hep-ex",
    reportNumber = "LHCb-DP-2020-002",
    doi = "10.1088/1748-0221/15/12/T12005",
    journal = "JINST",
    volume = "15",
    number = "12",
    pages = "T12005",
    year = "2020"
}

@techreport{Lanfranchi:1202759,
      author        = "Lanfranchi, G and Cid Vidal, X and Furcas, S and
                       Gandelman, M and Hernando, J A and Lopez, J H and
                       Polycarpo, E and Sarti, A",
      title         = "{The muon identification procedure of the LHCb experiment
                       for the first data}",
      institution   = "CERN",
      number  = "LHCb-PUB-2009-013",
      address       = "Geneva",
      year          = "2009",
      url           = "https://cds.cern.ch/record/1202759",
}

@article{Mathad:2023zky,
    author = "Mathad, Abhijit and Ferrillo, Martina and Barr\'e, Sacha and Koppenburg, Patrick and Owen, Patrick and Raven, Gerhard and Rodrigues, Eduardo and Serra, Nicola",
    title = "{FunTuple: A new n-tuple component for offline data processing at the LHCb experiment}",
    eprint = "2310.02433",
    archivePrefix = "arXiv",
    primaryClass = "physics.data-an",
    doi = "10.1007/s41781-024-00116-1",
    journal = "Comput. Softw. Big Sci.",
    volume = "8",
    number = "1",
    pages = "6",
    year = "2024"
}

@misc{Thor,
 author = {{LHCb collaboration}},
 title = "{ThOr functors}",
 note = {\url{https://lhcbdoc.web.cern.ch/lhcbdoc/moore/master/selection/thor_functors.html}}
}

@misc{DaVinci,
 author = {{LHCb collaboration}},
 title = "{DaVinci application GitLab repository}",
 note = {\url{https://gitlab.cern.ch/lhcb/DaVinci/}}
}

@misc{Moore,
 author = {{LHCb collaboration}},
 title = "{Moore application GitLab repository}",
 note = {\url{https://gitlab.cern.ch/lhcb/Moore}}
}

@misc{LHCb,
    title = "{LHCb project}",
    howpublished = {\url{https://gitlab.cern.ch/lhcb/LHCb}}
}

@PhdThesis{ref:theseGaelle,
      author        = "Khreich, Gaelle",
      title         = "{Angular analysis of $B_s^0 \to \phi e^+ e^-$ decays
and implementation of automated analyses to ensure data quality for Run 3 of the LHCb experiment}",
      school        = "U. Paris-Saclay",
      year          = "2024",
      note          = "{\href{https://cds.cern.ch/record/2920858}{CERN-THESIS-2024-289}}",
}

@article{Calabrese_2022,
doi = {10.1088/1748-0221/17/07/P07013},
url = {https://dx.doi.org/10.1088/1748-0221/17/07/P07013},
year = {2022},
month = {jul},
publisher = {IOP Publishing},
volume = {17},
number = {07},
pages = {P07013},
author = {Calabrese, R. and Fiorini, M. and Luppi, E. and Minzoni, L. and Slazyk, I. and Tomassetti, L. and Bartolini, M. and Cardinale, R. and Fontanelli, F. and Petrolini, A. and Pistone, A. and Calvi, M. and Matteuzzi, C. and Lupato, A. and Simi, G. and Kucharczyk, M. and Malecki, B. and Witek, M. and Benson, S. and Blago, M. and Cavallero, G. and Contu, A. and D'Ambrosio, C. and Frei, C. and Gys, T. and He, J. and Piedigrossi, D. and Wyllie, K. and Adinolfi, M. and Chapman, M.G. and Dalseno, J. and Harnew, S. and Maddrell-Mander, S. and Naik, P. and Prouve, C. and Rademacker, J. and Solomin, A. and Garra Ticó, J. and Gibson, V. and Jones, C.R. and Tolk, S. and Wotton, S.A. and Easo, S. and Papanestis, A. and Wilson, F. F. and Carson, L. and Eisenhardt, S. and Gambetta, S. and Gizdov, K. and Luo, H. and Morris, A. and Muheim, F. and Pappagallo, M. and Smith, I. and Webster, J. and Zonneveld, J. and Karodia, S. and Ogilvy, S. and Sail, P. and Soler, F.J.P. and Spradlin, P. and Traill, M. and Baker, S. and Clark, D. and Clark, I. and Ladhams, K. and McCann, M. and Moise, R.D. and Nardini, D. and Patel, M. and Savidge, T. and Smith, E. and Stefkova, S. and Websdale, D. and Bjorn, M. and Cheung, F. and Gao, R. and Harnew, N. and Hill, D. and Malde, S. and Nandi, A. and Topp-Jorgensen, S.},
title = "{Performance of the LHCb RICH detectors during LHC Run 2}",
journal = {JINST}
}

@article{BIS,
      author        = "Johnson, Roland and Martin, Christophe and Podzorny,
                       Tomasz and Romera, Iván and Secondo, Raffaello and
                       Uythoven, Jan",
      title         = "{The consolidation of the CERN beam interlock system}",
      journal       = "JACoW IPAC",
      volume        = "'21",
      pages         = "3309-3312",
      year          = "2021",
      url           = "https://cds.cern.ch/record/2810349",
      doi           = "10.18429/JACoW-IPAC2021-WEPAB282",
}

@phdthesis{MIBAD,
    author = "Martin S. Bieker",
    title = "MIBAD --- an FPGA-based readout system for the LHCb beam conditions monitor",
    school = "TU Dortmund University",
    year = "2024",
    doi  = "10.17877/DE290R-24517",
}

@article{BORGHI2017560,
title = {Novel real-time alignment and calibration of the {LHCb} detector and its performance},
journal = {Nucl. Instrum. Meth.},
volume = {A845},
pages = {560-564},
year = {2017},
note = {Proceedings of the Vienna Conference on Instrumentation 2016},
issn = {0168-9002},
doi = {https://doi.org/10.1016/j.nima.2016.06.050},
url = {https://www.sciencedirect.com/science/article/pii/S0168900216305927},
author = {S. Borghi},
}

@article{Amoraal:2012qn,
    author = "Amoraal, J. and others",
    title = "{Application of vertex and mass constraints in track-based alignment}",
    eprint = "1207.4756",
    archivePrefix = "arXiv",
    primaryClass = "physics.ins-det",
    doi = "10.1016/j.nima.2012.11.192",
    journal = "Nucl. Instrum. Meth.",
    volume = "A712",
    pages = "48--55",
    year = "2013"
}

@article{RODRIGUEZ2024169469,
title = "{The LHCb VELO detector: design, operation and first results}",
journal = {Nucl. Instrum. Meth.},
volume = {A1065},
pages = {169469},
year = {2024},
issn = {0168-9002},
doi = {https://doi.org/10.1016/j.nima.2024.169469},
url = {https://www.sciencedirect.com/science/article/pii/S0168900224003954},
author = "{E. Rodríguez Rodríguez}",
}

@article{Sternglass:1957,
    title = "{Theory of secondary electron emission by high-speed ions}",
    author = {Sternglass, E. J.},
    journal = {Phys. Rev.},
    volume = {108},
    issue = {1},
    pages = {1--12},
    numpages = {0},
    year = {1957},
    month = {Oct},
    publisher = {American Physical Society},
    doi = {10.1103/PhysRev.108.1},
    url = {https://link.aps.org/doi/10.1103/PhysRev.108.1}
}

@book{Bruining:2016,
    author = "{H. Bruining}",
    title = "{Physics and applications of secondary electron emission:
            Electronics and waves---a series of monographs}",
    publisher = {Elsevier},
    year = {2016},
}

@article{refTFC,
    author = "Feo, Mauricio and Alessio, Federico and Durante, Paolo and Granado Cardoso, Lu{\'\i}s and Vouters, Guillaume",
    title = "{The real-time system for distribution of clock, control and monitoring commands with fixed latency of the LHCb experiment at CERN}",
    doi = "10.1109/TNS.2023.3273086",
    journal = "IEEE Trans. Nucl. Sci.",
    volume = "70",
    number = "6",
    pages = "985--992",
    year = "2023"
}

@article{refGBT,
      author        = "Moreira, P and Marchioro, A and Kloukinas, K",
      title         = "{The GBT}",
      year          = "2007",
      url           = "https://cds.cern.ch/record/1091474",
      doi           = "10.5170/CERN-2007-007.332",
}

@article{refPCIe40,
doi = {10.1088/1748-0221/11/02/P02013},
url = {https://dx.doi.org/10.1088/1748-0221/11/02/P02013},
year = {2016},
month = {feb},
publisher = {},
volume = {11},
number = {02},
pages = {P02013},
author = {Cachemiche, J.P. and Duval, P.Y. and Hachon, F. and Gac, R. Le and Réthoré, F.},
title = "The {PCIe}-based readout system for the {LHCb} experiment",
journal = {JINST},
}

@article{refTriggerless,
doi = {10.1088/1748-0221/8/12/C12019},
url = {https://dx.doi.org/10.1088/1748-0221/8/12/C12019},
year = {2013},
month = {dec},
publisher = {},
volume = {8},
number = {12},
pages = {C12019},
author = {F Alessio},
title = "{Trigger-less readout architecture for the upgrade of the LHCb experiment at CERN}",
journal = {JINST},
}

@article{Poikela_2017,
doi = {10.1088/1748-0221/12/01/C01070},
url = {https://dx.doi.org/10.1088/1748-0221/12/01/C01070},
year = {2017},
month = {jan},
publisher = {},
volume = {12},
number = {01},
pages = {C01070},
author = {Poikela, T. and Ballabriga, R. and Buytaert, J. and Llopart, X. and Wong, W. and Campbell, M. and Wyllie, K. and Beuzekom, M. van and Schipper, J. and Miryala, S. and Gromov, V.},
title = "{The VeloPix ASIC}",
journal = {JINST}
}

@article{Bassi_2023,
title="{A FPGA-based architecture for real-time cluster finding in the LHCb silicon pixel detector}",
volume={70},
ISSN={1558-1578},
url={http://dx.doi.org/10.1109/TNS.2023.3273600},
DOI={10.1109/tns.2023.3273600},
number={6},
journal={IEEE T. Nucl. Sci.},
publisher={Institute of Electrical and Electronics Engineers (IEEE)},
author={Bassi, G. and Giambastiani, L. and Hennessy, K. and Lazzari, F. and Morello, M. J. and Pajero, T. and Prieto, A. Fernandez and Punzi, G.},
year={2023},
month=jun, pages={1189}
}

@article{Hulsbergen_2009,
   title="{The global covariance matrix of tracks fitted with a Kalman filter and an application in detector alignment}",
   volume={A600},
   DOI={10.1016/j.nima.2008.11.094},
   number={2},
   journal={Nucl. Instrum. Meth. },
   author={Hulsbergen, W.D.},
   year={2009},
pages={471},
eprint={0810.2241},
archivePrefix  = "arXiv",
      primaryClass   = "physics.ins-det",
}

@lhcbreport{LHCb:2024stv,
    collaboration   = "LHCb",
    title           = "{Track momentum resolution measurement for Run 3 at LHCb}",
    institution     = "CERN",    
    number          = "LHCb-PUB-2024-009, CERN-LHCb-PUB-2024-009",
    year            = "2024",
    url             = "https://cds.cern.ch/record/2920030"
}

@article{LHCb-PROC-2011-006,
  author="Clemencic, M and others",
  title="{The \lhcb simulation application, Gauss: Design, evolution and experience}",
  journal="J. Phys. Conf. Ser.",
  volume={331},
  pages={032023},
  doi={10.1088/1742-6596/331/3/032023},
  year={2011},
}

@article{LHCb-PROC-2010-056,
      author         = "Belyaev, I. and others",
      title          = "{Handling of the generation of primary events
                         in Gauss, the LHCb simulation framework}",
      journal="J. Phys. Conf. Ser.",
      volume={331},
      pages={032047},
      doi={10.1088/1742-6596/331/3/032047},
      year={2011},
}

@article{Kitouni:2021fkh,
    author = "Kitouni, Ouail and Nolte, Niklas and Williams, Mike",
    title = "{Robust and provably monotonic networks}",
    eprint = "2112.00038",
    archivePrefix = "arXiv",
    primaryClass = "cs.LG",
    doi = "10.1088/2632-2153/aced80",
    journal = "Mach. Learn. Sci. Tech.",
    volume = "4",
    number = "3",
    pages = "035020",
    year = "2023"
}

@Article{Agostinelli:2002hh,
     author    = "Agostinelli, S. and others",
 collaboration = "Geant4 collaboration",
     title     = "{Geant4: A simulation toolkit}",
     journal   = "Nucl. Instrum. Meth.",
     volume    = "A506",
     year      = "2003",
     pages     = "250",
     doi       = "10.1016/S0168-9002(03)01368-8",
}

@article{Allison:2006ve,
      author         = "Allison, John and Amako, K. and Apostolakis, J. and
                        Araujo, H. and Dubois, P.A. and others",
 collaboration = "Geant4 collaboration",
      title          = "{Geant4 developments and applications}",
      journal        = "IEEE Trans.Nucl.Sci.",
      volume         = "53",
      pages          = "270",
      doi            = "10.1109/TNS.2006.869826",
      year           = "2006",
      reportNumber   = "SLAC-PUB-11870",
}

@article{Tsaregorodtsev:2010zz,
      author         = "Tsaregorodtsev, A. and Brook, N. and Casajus Ramo, A. and
                        Charpentier, P. and Closier, J. and others",
      title          = "{DIRAC3: The new generation of the LHCb grid software}",
      journal        = "J. Phys. Conf. Ser.",
      volume         = "219",
      pages          = "062029",
      doi            = "10.1088/1742-6596/219/6/062029",
      year           = "2010",
}

@Article{Lange:2001uf,
     author    = "Lange, D. J.",
     title     = "{The EvtGen particle decay simulation package}",
     journal   = "Nucl. Instrum. Meth.",
     volume    = "A462",
     year      = "2001",
     pages     = "152-155",
     doi       = "10.1016/S0168-9002(01)00089-4",
}

@Misc{mciteplus,
  author = 	 {Shell, Michael},
  title = 	 {Mciteplus: Enhanced multicitations},
  howpublished = {\href{http://www.michaelshell.org/tex/mciteplus/} {http://www.michaelshell.org/tex/mciteplus/}},
}

@software{Dirac,
  author       = {Federico Stagni and
                  Andrei Tsaregorodtsev and
                  Mario Ubeda Garcia and
                  Philippe Charpentier and
                  Krzysztof Daniel Ciba and
                  Zoltan Mathe and
                  Andre Sailer and
                  Ricardo Graciani and
                  Christophe Haen and
                  Wojciech Krzemien and
                  Sergio Balbuena and
                  Marko Petric and
                  Mi{\l}osz Zdybal and
                  Joel Closier and
                  Simon Fayer and
                  Stephane Poss and
                  Adri{\'a} Casaj\'{u}s and
                  Cinzia Luzzi and
                  Yash Srivastava and
                  Daniela Remenska and
                  Andrew McNab and
                  Pierre Gay and
                  Marcelo Vilaca and
                  Luisa Arrabito},
  title        = {DIRACGrid/DIRAC: v6r20p15},
  year         = 2018,
  doi          = {10.5281/zenodo.1451647},
  url          = {https://doi.org/10.5281/zenodo.1451647}
}

@software{LHCbDIRAC,
  collaboration = "{LHCb collaboration}",
  title        = "{LHCbDIRAC}",
  year         = 2018,
  doi          = {10.5281/zenodo.1451768},
  url          = {https://doi.org/10.5281/zenodo.1451768}
}

@article{Sprucing,
      author        = "Abdelmotteleb, Ahmed and Bertolin, Alessandro and Burr, Chris and Couturier, Ben and Eckstein, Ellinor and Fazzini, Davide and Grieser, Nathan and Haen, Christophe and O'Niel, Ryunosuke
      and Rodrigues Eduardo and  Skidmore Nicole and  Smith Mark  and  Wiederhold Aidan R. and Zhang  Shunan",
      title         = "{The LHCb sprucing and analysis productions}",
      eprint         = "2506.20309v2",
      archivePrefix  = "arXiv",
      primaryClass   = "hep-ex",
      journal        = "Comput. Softw. Big Sci.",
      volume         = "9",
      year           = "2025",
      pages          = "15",
      doi            = "10.1007/s41781-025-00144-5",
}

\pagebreak
\centerline
{\large\bf LHCb collaboration}
\begin
{flushleft}
\small
R.~Aaij$^{41}$\lhcborcid{0000-0003-0533-1952},
M.~Abdelfatah$^{74}$,
A.S.W.~Abdelmotteleb$^{62}$\lhcborcid{0000-0001-7905-0542},
C.~Abellan~Beteta$^{56}$\lhcborcid{0009-0009-0869-6798},
F.~Abudin\'en$^{64}$\lhcborcid{0000-0002-6737-3528},
T.~Ackernley$^{66}$\lhcborcid{0000-0002-5951-3498},
A.A.~Adefisoye$^{74}$\lhcborcid{0000-0003-2448-1550},
B.~Adeva$^{52}$\lhcborcid{0000-0001-9756-3712},
M.~Adinolfi$^{60}$\lhcborcid{0000-0002-1326-1264},
P.~Adlarson$^{91,46}$\lhcborcid{0000-0001-6280-3851}
% ...

{\footnotesize \it

% ...
$^{41}$Nikhef National Institute for Subatomic Physics, Amsterdam, Netherlands\\
% ...
$^{46}$National Center for Nuclear Research (NCBJ), Warsaw, Poland\\
% ...
$^{52}$Instituto Galego de F{\'\i}sica de Altas Enerx{\'\i}as (IGFAE), Universidade de Santiago de Compostela, Santiago de Compostela, Spain\\
% ...
$^{56}$Physik-Institut, Universit{\"a}t Z{\"u}rich, Z{\"u}rich, Switzerland\\
% ...
$^{60}$H.H. Wills Physics Laboratory, University of Bristol, Bristol, United Kingdom\\
% ...
$^{62}$Department of Physics, University of Warwick, Coventry, United Kingdom\\
% ...
$^{64}$School of Physics and Astronomy, University of Edinburgh, Edinburgh, United Kingdom\\
$^{65}$School of Physics and Astronomy, University of Glasgow, Glasgow, United Kingdom\\
$^{66}$Oliver Lodge Laboratory, University of Liverpool, Liverpool, United Kingdom\\
% ...
$^{74}$Syracuse University, Syracuse, NY, United States\\
% ...
$^{91}$Department of Physics and Astronomy, Uppsala University, Uppsala, Sweden, associated to $^{65}$\\
% ...
}
\end{flushleft}
\end{document}